\documentclass[reqno,11pt]{amsart}
\ifdefined\pdfglyphtounicode
  \InputIfFileExists{glyphtounicode-cmex.tex}{}{}
\fi

\usepackage{geometry,pict2e}
\usepackage[numbers,sort&compress]{natbib}
\usepackage{mathtools,amssymb,amsthm,xcolor}
\usepackage[colorlinks,linkcolor=red,anchorcolor=green,citecolor=blue,
  urlcolor=black,hypertexnames=false,
  pdfauthor={Lingrui Ge and Svetlana Jitomirskaya},
  pdftitle={Supercritical Anderson localization for Diophantine frequencies}]{hyperref}
\usepackage[T1]{fontenc}
\usepackage[utf8]{inputenc}
\usepackage{etoolbox}
\usepackage{microtype}
\makeatletter
\patchcmd{\@settitle}{\bfseries}{\bfseries\parshape 1 .135\linewidth .73\linewidth}{}{}
\makeatother
\hypersetup{bookmarksdepth=2}
\AtBeginEnvironment{thebibliography}{\interlinepenalty=10000}
\definecolor{bleu1}{RGB}{0,57,128}
\patchcmd{\section}{\normalfont}{\normalfont\color{bleu1}}{}{}
\patchcmd{\subsection}{\normalfont}{\normalfont\color{bleu1}}{}{}
\patchcmd{\subsubsection}{\normalfont}{\normalfont\color{bleu1}}{}{}
\renewcommand{\proofname}{\itshape\color{bleu1}Proof}

\newtheorem{theorem}{Theorem}[section]
\newtheorem{proposition}{Proposition}[section]
\newtheorem{lemma}{Lemma}[section]
\newtheorem{corollary}{Corollary}[section]
\numberwithin{equation}{section}
\newcommand{\R}{\mathbb R}
\newcommand{\T}{\mathbb T}
\newcommand{\Z}{\mathbb Z}
\newcommand{\C}{\mathbb C}
\newcommand{\diag}{\operatorname{diag}}
\newcommand{\dd}{\,d}
\newcommand{\W}{\mathcal W}
\newcommand{\X}{\mathcal X}
\newcommand{\LL}{\mathcal L}
\newcommand{\Bh}{\mathcal B}
\newcommand{\wt}{\widetilde}
\newcommand{\ran}{\operatorname{ran}}
\newcommand{\wh}{\widehat}
\newcommand{\rank}{\operatorname{rank}}
\newcommand{\dimH}{\dim_{\mathrm H}}

\begin{document}

\title[]{Supercritical Anderson localization for Diophantine frequencies}
\author{Lingrui Ge}
\author{Svetlana Jitomirskaya}
\begin{abstract}
We prove Anderson localization with Lyapunov decay in the regime of positive Lyapunov exponents
for one-frequency analytic quasiperiodic Schr\"odinger operators for all
Diophantine frequencies and all phases outside a set of Hausdorff dimension zero.
The argument goes by showing that up to a set of energies of Hausdorff dimension zero and zero density of states measure, each supercritical energy \(E\) in the spectrum is an eigenvalue for precisely \(2k\) phases modulo \(\alpha\mathbb Z+\mathbb Z\), where \(k\) is the acceleration at \(E\). For such \(E\) we prove analytic reducibility of the \(2k\)-dimensional center cocycle of the dual operator.
  We also show that for
$\beta(\alpha)=0$ the integrated density of states is absolutely continuous on the set of positive Lyapunov exponents and that the set of phases admitting a generalized eigenvalue in
a set $B$ of supercritical energies of acceleration $k$ has Hausdorff
dimension at most $2k\dimH B$.

\end{abstract}
\maketitle
\begingroup
\hypersetup{linkcolor=bleu1}
\tableofcontents
\endgroup

\linespread{1}\selectfont
\setlength{\abovedisplayskip}{6pt plus 2pt minus 3pt}
\setlength{\belowdisplayskip}{6pt plus 2pt minus 3pt}
\section{Introduction}\label{sec:main}

Anderson localization for quasiperiodic operators is a classical
small denominator problem. Consider the one-dimensional
quasiperiodic Schr\"odinger operator on $\ell^2(\Z)$
\begin{equation}\label{eq:operator}
 (H_\theta u)_n=u_{n+1}+u_{n-1}+v(\theta+n\alpha)u_n,\qquad n\in\Z,
\end{equation}
where $v=\lambda f$, $\lambda\in\R$, $f:\T=\R/\Z\to\R$ is nonconstant and analytic,
$\alpha$ is irrational and $\theta\in\T$.
As $\lambda\to\infty$, $\lambda^{-1}H_\theta$ converges to a diagonal
operator with a complete set of eigenfunctions, each supported at
a single site. It is thus natural to expect localization for large
$\lambda$. The eigenvalues of the limiting operator, however, are
dense in an interval. This makes perturbation theory rather delicate.

That small denominators can actually destroy localization,
however large the coupling, was understood very early on.
Avron and Simon \cite{AS1}, using an argument of Gordon
\cite{Gor}, showed that for sufficiently Liouville $\alpha$
the almost Mathieu operator ($f(\theta)=2\cos 2\pi\theta$)
has no eigenvalues for any $\theta$. The argument applies
equally well to arbitrary Lipschitz $f$. Moreover, even for a Diophantine
frequency $\alpha$ one cannot in general expect localization for all
phases $\theta$. Indeed, for any even continuous $f$ and any irrational
$\alpha$ there are no eigenvalues for a dense $G_\delta$ set
of phases \cite{JS}.\footnote{In fact, the result of \cite{JS} holds
for arbitrary even almost periodic potentials, with the space
of phases replaced by the hull. For analytic $f$ in the one-frequency case
the evenness assumption can now be dropped altogether. Indeed,
for a fixed $E$ the set of phases for which $E$ is an eigenvalue
has measure zero. Thus, by a theorem of Gordon \cite[Theorem~3]{Go13}
it suffices to rule out a nondegenerate interval each point of
which is an eigenvalue for some phase. But by \cite{BJ,GJY}
the Lyapunov exponent vanishes on any interval contained in the
spectrum, so that by Kotani theory there are no eigenvalues
in its interior for \emph{any} phase (see \cite{AJ} and
\cite{GJYR}).}

The first proofs of Anderson localization for quasiperiodic
operators, due to Sinai \cite{Si} and Fr\"ohlich, Spencer and
Wittwer \cite{FSW}, were for cosine-type potentials and were
perturbative, based on rather intricate KAM-type schemes, with
the required largeness of the coupling depending on the
Diophantine properties of the frequency. In the same regime
Eliasson \cite{eli97} proved pure point spectrum for a.e.\ phase
for all nonconstant analytic potentials and even for Gevrey
potentials satisfying a transversality condition.

For the almost Mathieu operator the first nonperturbative
proof of localization \cite{J94} gave a coupling threshold
independent of the Diophantine frequency, but still required
large coupling. In \cite{J} localization was established
throughout the regime of positive Lyapunov exponents for every
Diophantine frequency and an arithmetically defined set of phases
of full measure, thus settling the Aubry--Andr\'e conjecture.

While the proof in \cite{J} made essential use of the specific
form of the potential, the assumption on the coupling entered
it only through positivity of the Lyapunov exponent. It was
essentially conjectured in \cite[Remark~3]{J} that positivity
of the Lyapunov exponent at all energies should suffice for
Anderson localization for every Diophantine frequency and
a.e.\ phase for rather general quasiperiodic potentials.
A measure-theoretic version of this conjecture for analytic
potentials was proved shortly thereafter in the celebrated
work of Bourgain and Goldstein \cite{BG}. For a fixed phase they
proved localization for a.e.\ frequency for which the Lyapunov
exponent is positive at all energies. See also \cite[pp.~5--6]{B}.

From the measure-theoretic point of view the conjecture
was thus settled. Why insist on an arithmetic result?
The importance of arithmetic results was already apparent from
Simon's lists of problems \cite{S1,S2}. The quasiperiodic problems
on these lists are, in a sense, number theory problems, with no
room for perturbation of the parameters.
For example, Puig \cite{Puig} proved the Ten Martini conjecture
for a full measure set of frequencies and all nonzero noncritical
couplings. The problem remained open until it was solved for
\emph{every} irrational frequency and \emph{every} nonzero coupling
in \cite{AJ}. Already in Puig's proof it was essential that
the result of \cite{J} was arithmetic also in the phase.
Localization was needed at specific phases, in particular at
$\theta=0$.

For localization there is yet another reason to be interested
in arithmetic. For the almost Mathieu operator with $\lambda>1$,
the Lyapunov exponent equals $\log\lambda$ throughout the spectrum
for every irrational $\alpha$ \cite{BJ}. Thus the Lyapunov exponent
is independent of the arithmetic of $\alpha$, whereas the spectral
type depends on it very delicately. What are the arithmetic obstructions
to localization? Does positivity of the Lyapunov exponent imply
localization for a.e.\ phase for, say, the golden mean?

For general analytic $v$, the Diophantine condition on $\alpha$
alone does not control the small denominators
\[
                    v(\theta)-v(\theta+n\alpha).
\]
Could these destroy localization even for a positive measure set of
phases? The conjecture in \cite{J} was that this does not happen.

For almost a quarter of a century \cite{J} remained essentially
the only result on arithmetic Anderson localization throughout
the regime of positive Lyapunov exponents for analytic
quasiperiodic Schr\"odinger operators.\footnote{\label{fn:even}The argument
of \cite{J} admits extensions, as noted already in \cite{J02}.
One example is that of even analytic cosine-type potentials at large
coupling. In fact, the argument extends to \emph{even} analytic
potentials at supercritical energies of acceleration one, in the
terminology of \cite{Av}. See \cite{D} for a short proof and
historical remarks, and \cite{HS} for another proof.}

The situation changed with the development of a duality
approach to Avila's global theory \cite{Av} in \cite{GJYZ}, motivated
in part by the Diophantine localization problem. In particular,
in \cite{GJ} we proved the sharp arithmetic transition in frequency
for arbitrary analytic potentials at supercritical energies of
acceleration one, without any symmetry assumption on the potential.
See also Section~\ref{sec:history}.

In this paper we give a complete solution of the Diophantine
localization problem for analytic one-frequency Schr\"odinger
operators.

In fact, we prove more than was conjectured in \cite{J}.
For every nonconstant analytic potential and every Diophantine
frequency we establish Anderson localization with Lyapunov decay
throughout the regime of positive Lyapunov exponents. The exceptional
set of phases has Hausdorff dimension zero.

It turns out that the ideas developed in the study of
Type~I operators, leading to the proof of the sharp arithmetic
transition in frequency \cite{GJ} and the solution of the
robust Ten Martini problem \cite{GJYR}, have implications
well beyond the Type~I regime.
In particular, the intrinsic symplectic structure of the infinite-range
dual operator \cite{GJ} is crucial for our argument.

Unless otherwise stated, $\alpha$ is Diophantine. Thus for some
$\gamma_0>0$ and $\tau\ge1$,
\[
 \|n\alpha\|_\T\ge\frac{\gamma_0}{|n|^\tau},\qquad 0\ne n\in\Z.
\]
Fix $v$ and $\alpha$. The spectrum $\Sigma$ of $H_\theta$ is
independent of $\theta$ \cite{as}. The integrated density of states is
\[
 N(E)=\int_\T\langle\delta_0,\mathbf1_{(-\infty,E]}(H_\theta)\delta_0\rangle\,d\theta .
\]
Denote by $L(E)$ the Lyapunov exponent of \eqref{eq:operator} at $E$
and let $\Sigma_+=\{E\in\Sigma:L(E)>0\}$.
A nonzero polynomially bounded solution of $H_\theta u=Eu$ is a
\emph{generalized eigenfunction}, and $E$ is a \emph{generalized eigenvalue}.
We say that $H_\theta$ has Anderson localization on a set if its
spectral measures restricted to this set are pure point and the
corresponding eigenfunctions decay exponentially.

\begin{theorem}\label{thm:phase}
There is a set $\Theta_*\subset\T$ of Hausdorff dimension zero such that for every
$\theta\notin\Theta_*$, $H_\theta$ has Anderson localization on $\Sigma_+$.
For every such $\theta$, every generalized eigenfunction $u$ of $H_\theta$ with
energy $E\in\Sigma_+$ satisfies
\[
 \lim_{|m|\to\infty}
 \frac{\log\big(|u_m|^2+|u_{m+1}|^2\big)}{2|m|}=-L(E).
 \tag{R}\label{eq:exact-rate}
\]
\end{theorem}

For the transfer matrices write
\[
 A_z(x)=\begin{pmatrix}z-v(x)&-1\\1&0\end{pmatrix},\qquad
 A_{z,n}(x)=A_z(x+(n-1)\alpha)\cdots A_z(x).
\]
Put
\[
 L_y(z)=\lim_{n\to\infty}\frac1n\int_\T\log\|A_{z,n}(x+iy)\|\,dx,\qquad L(E)=L_0(E).
\]
Recall that the acceleration is given by
\[
 \omega(E)=\lim_{y\downarrow0}\frac{L_y(E)-L(E)}{2\pi y}.
\]
Write $\Sigma_k=\{E\in\Sigma_+:\omega(E)=k\}$.

For real $E$ the map $y\mapsto L_y(E)$ is convex and even.
By Avila's global theory \cite{Av} it is locally piecewise affine
with slopes in $2\pi\Z$. If $L(E)>0$ and $\omega(E)=0$, the cocycle
is uniformly hyperbolic and $E\notin\Sigma$. Thus
\[
                      \Sigma_+=\bigsqcup_{k\ge1}\Sigma_k.
\]

Fix $E\in\Sigma_k$. For how many $\theta$ can $E$ be a generalized
eigenvalue of $H_\theta$? If this holds for one $\theta$, it holds
for every $\theta+n\alpha$, $n\in\Z$. Thus we count phases modulo
$\alpha\Z$ in $\T$. The following is the main step in the proof of
Theorem~\ref{thm:phase}. For the dual center cocycle see Proposition~\ref{prop:center}.

\begin{theorem}\label{thm:energy}
For every $k\ge1$ there exists a Borel set $\mathcal E_k\subset\Sigma_k$ of Hausdorff
dimension zero, with $dN(\mathcal E_k)=0$, such that for every
$E\in\Sigma_k\setminus\mathcal E_k$ there are phases
$\theta_1,\ldots,\theta_{2k}\in\T$ with the following properties.
The center cocycle of the dual operator is analytically reducible to
\[
 \diag\big(e^{2\pi i\theta_1},\ldots,e^{2\pi i\theta_{2k}}\big),
\]
where for some $c_E,b_E>0$
\[
 \|\theta_i-\theta_j-n\alpha\|_\T\ge c_E(1+|n|)^{-b_E},
       \qquad i\ne j,\quad n\in\Z.                         \tag{NR}\label{eq:NR}
\]
$E$ is a generalized eigenvalue of $H_\theta$ if and only if
$\theta\in\theta_j+\alpha\Z$ for some $1\le j\le 2k$. Every corresponding
generalized eigenfunction satisfies \eqref{eq:exact-rate}.
\end{theorem}

It remains to pass from exceptional energies to exceptional phases. For
$B\subset\Sigma_+$ let
\[
 \Theta(B)=\{\theta\in\T:\text{some }E\in B\text{ is a generalized
 eigenvalue of }H_\theta\}.
\]

Let $q_j$ be the denominators of the continued fraction approximants
to $\alpha$ and put
\[
              \beta(\alpha)=\limsup_{j\to\infty}\frac{\log q_{j+1}}{q_j}.
\]
For the next two results it suffices to assume $\beta(\alpha)=0$.
\begin{theorem}\label{thm:dimension}
Let $\beta(\alpha)=0$, $k\ge1$ and $B\subset\Sigma_k$. Then
\begin{equation}\label{eq:dimension}
                 \dimH\Theta(B)\le 2k\dimH B.
\end{equation}
\end{theorem}

\begin{theorem}\label{thm:ac}
Let $\beta(\alpha)=0$. Then the restriction of $dN$ to $\Sigma_+$ is
absolutely continuous. Moreover, for every $E\in\Sigma_+$ outside a set
of Hausdorff dimension zero,
\[
                 N(E+\varepsilon)-N(E-\varepsilon)
                   \le C(E)\varepsilon,\qquad 0<\varepsilon<1 .
\]
\end{theorem}

In fact, for $\beta(\alpha)=0$ we have $\dimH\Theta(B)=\dimH B$
for every $B\subset\Sigma_+$ (Corollary~\ref{cor:dimensions}).
For Diophantine $\alpha$, every $b_E>\tau$ works in \eqref{eq:NR}
for $dN$-almost every $E\in\Sigma_+$ (Corollary~\ref{cor:exponent}).

\subsection{Strategy of the proof}
Let us first see how Theorem~\ref{thm:phase} follows from
Theorems~\ref{thm:energy} and~\ref{thm:dimension}.  We have
\[
 \dimH\Theta(\mathcal E_k)\le 2k\dimH\mathcal E_k=0.
\]
Take $\Theta_*=\bigcup_{k\ge1}\Theta(\mathcal E_k)$. If
$\theta\notin\Theta_*$ and $E\in\Sigma_k$ is a generalized eigenvalue
of $H_\theta$, then $E\notin\mathcal E_k$. Thus every corresponding
generalized eigenfunction satisfies \eqref{eq:exact-rate}.
By Schnol's theorem \cite[Theorem~2.11(b)]{Dam}, the generalized
eigenvalues carry every spectral measure of $H_\theta$. This proves
Theorem~\ref{thm:phase}. In particular, we need no separate proof
of completeness and need not know in advance that $dN(\mathcal E_k)=0$.
Indeed, the spectral measures give zero weight to $\mathcal E_k$
for $\theta\notin\Theta_*$. Averaging in $\theta$ gives $dN(\mathcal E_k)=0$.

Theorem~\ref{thm:dimension} has a short proof. Let us first see where
the $2k$ in \eqref{eq:dimension} comes from. By \cite{D},
for $E\in\Sigma_k$ the Dirichlet determinant of order $n$ is, up to a
factor of absolute value $e^{nL(E)+o(n)}$, a monic polynomial of degree
$2kn+O(1)$ in the exponential of the phase at the midpoint.
As in \cite{J}, a generalized eigenfunction with $u_0=1$ gives,
by Cramer's rule, nearly $n$ exponentially small values of this
polynomial. Thus $2k+1$ phases give enough values to recover the
leading coefficient by Lagrange interpolation. Since this coefficient
is one, two phases must be exponentially close up to a translation
by $m\alpha$, $|m|\le n$.

We apply this argument to the trace of the transfer matrix. At the return lengths $n$ of
Section~\ref{subsec:arithmetic}, the corresponding monic polynomial
has degree exactly $2kn$ (Section~\ref{subsec:trace}).

There is, however, a difficulty. The generalized eigenfunctions may
have \emph{different} energies in a small interval $J$. For $J$ centered
at $E'\in\Sigma_k$ we use the polynomial at $E'$ throughout. Since
\[
                    (H_\theta-E')u=(E-E')u,
\]
the change of energy enters only through the error term in
Lemma~\ref{lem:green}. For a suitable $n\asymp_{E'}\log(1/|J|)$,
each generalized eigenfunction with a fixed normalization and
polynomial bound gives nearly $n$ small values of the \emph{same}
polynomial. For $2k+1$ such phases $\vartheta_i$ we obtain
\[
 \min_{i\ne j,\,|m|\le n}\|\vartheta_i-\vartheta_j-m\alpha\|_\T^{2k}
 \le |J|e^{o(n)}.
\]
For $0<\gamma<1/(2k)$ a maximal family separated by $|J|^\gamma$
modulo these translations has at most $2k$ members. Thus $O(n)$
arcs of radius $|J|^\gamma$ suffice (Lemma~\ref{lem:cover}).
This gives \eqref{eq:dimension}.

\subsection{The \texorpdfstring{$2k$}{2k} phases}
Fix $E\in\Sigma_k$. The solutions of
\[
 (\LL_{x,E}p)_j=\sum_l\wh v_l p_{j+l}+
       (2\cos2\pi(x+j\alpha)-E)p_j=0
\]
of subexponential growth at both ends form the $2k$-dimensional
intrinsic center \cite{GJ}. In a periodic analytic frame $Z_E$ write
\[
 SZ_E(x)=Z_E(x+\alpha)M_E(x),\qquad (Sp)_j=p_{j+1}
\]
(see Proposition~\ref{prop:center}).
The following is a standard consequence of Aubry duality.
\begin{lemma}\label{lem:orbits}
Let $\theta_1,\ldots,\theta_{2k}$ be distinct modulo $\alpha\Z$ in $\T$. The following
are equivalent.
\begin{enumerate}
\item[\rm (i)] $E$ is an eigenvalue of each $H_{\theta_j}$ with an
exponentially decaying eigenfunction.
\item[\rm (ii)] There is an analytic periodic invertible matrix $F$ such that
\[
 M_E(x)F(x)=F(x+\alpha)D_*,\qquad D_*=\diag(e^{2\pi i\theta_1},\ldots,e^{2\pi i\theta_{2k}}).
\]
\end{enumerate}
In either case $E$ is a generalized eigenvalue of $H_\theta$ precisely
for $\theta\in\bigcup_{j=1}^{2k}(\theta_j+\alpha\Z)$, and every corresponding
generalized eigenfunction decays exponentially.
\end{lemma}

Indeed, each eigenfunction in (i) gives us one analytic column in (ii).
Any dependence between the columns would imply
$\theta_i-\theta_j\in\alpha\Z$ for some $i\ne j$
(Section~\ref{sub:duality}). We need no quantitative condition
such as \eqref{eq:NR} here.

How do we get $2k$ eigenfunctions at the \emph{same} energy? We first
construct $2k$ approximate eigenfunctions. In the next three lemmas
we exclude a set $\mathcal E_k\subset\Sigma_k$ of Hausdorff dimension
zero, specified in Section~\ref{sec:end}. All constants may depend on
$E$. We denote by $\|\cdot\|_h$ the supremum on $|\Im x|\le h$.

Translating one approximate eigenfunction gives as many as we wish.
Their lifts to the center, however, are all proportional at each $x$.
We need independent columns. The following is part of
Proposition~\ref{prop:real}.

\begin{lemma}\label{lem:approx}
For every sufficiently large $R$ we can find $2k$ phases
$\vartheta_j=\vartheta_j(R)$ and corresponding normalized approximate
eigenfunctions $u_j$,
\[
 \operatorname{supp}u_j\subset[-CR,CR],\qquad
 \|(H_{\vartheta_j}-E)u_j\|_2\le e^{-cR},
\]
whose lifts $b_j$ to the center (see Section~\ref{sec:real})
form a basis at every $x$.

Moreover, letting $B_R=(b_1,\ldots,b_{2k})$ and
$D_R=\diag(e^{2\pi i\vartheta_1},\ldots,e^{2\pi i\vartheta_{2k}})$,
we have
\[
 \begin{gathered}
 \|M_E(x)B_R(x)-B_R(x+\alpha)D_R\|_0\le e^{-cR},\\
 \|B_R^{\pm1}\|_0\le R^C,\qquad \|B_R^{\pm1}\|_h\le e^{CR}
 \end{gathered}
\]
for some $h>0$ independent of $R$.
\end{lemma}

Suppose we have constructed $\ell<2k$ such columns. How do we
make sure that the next one is independent of them?
The dual equation has a conserved Hermitian form, the analogue
of the Wronskian \cite{GJY}. Its restriction to the center has
signature $(k,k)$ (Proposition~\ref{prop:center}).
Let $\chi$ be multiplication by $\mathbf1_{[0,\infty)}$ and put
\[
                  J=i[\LL_{x,E},\chi].
\]
For two solutions $p,q$ in the center, $\langle p,Jq\rangle$
is independent of the choice of the origin. Indeed, moving the
origin by one changes $\chi$ by a rank-one projection, whose
contribution vanishes by the equation. We call this form the
\emph{current}.

We take the orthogonal complement of the first $\ell$ columns
with respect to this form. There is, however, a difficulty.
Since the form is indefinite, a nonzero vector may very well
be orthogonal to itself. This is where the lower bound on the
current of an approximate eigenfunction comes in.
We compress the shift to this complement on the space of
distributions with bounded Fourier coefficients. An approximate
eigenvector gives a bounded scalar sequence at a possibly complex
phase. By polynomial interpolation we can cut the sequence on both
sides of a large entry (Lemma~\ref{lem:cuts}). The current estimates
of Section~\ref{sec:scalar} force the imaginary part of the phase
to be exponentially small. The new column has nonzero current,
and we continue (Proposition~\ref{prop:real}).

So far we have constructed our $2k$ approximate eigenfunctions
independently at each scale. What do the phases at one scale
have to do with those at the next one? Clearly, replacing $u(n)$
by $u(n+l)$ changes the phase by $l\alpha$ without changing the
error, and for $|l|=O(R)$ we still have the required bound on
the support. It turns out that, up to exponentially small errors,
this is {\it the only} freedom we have in the choice of the phases.

\begin{lemma}\label{lem:matching}
For the basis in Lemma~\ref{lem:approx} constructed in Proposition~\ref{prop:real},
we can order the columns at
each dyadic scale $R$ so that for some $\theta_j\in\T$ independent
of $R$ and integers $l_j(R)$,
\[
 \vartheta_j(R)=\theta_j+l_j(R)\alpha+O(e^{-cR})\pmod1,\qquad
 |l_j(R)|\le C_0 R.
\]
\end{lemma}

Indeed, for $U=B_R^{-1}B_{2R}$ we have
\[
                 D_R U(x)-U(x+\alpha)D_{2R}=O(e^{-cR}).
\]
Thus any sufficiently large Fourier coefficient of $U_{ij}$
gives the desired relation between $\vartheta_i(R)$ and
$\vartheta_j(2R)$. To match \emph{all} the phases at once, we
use the matrix of current pairings and expand its determinant at
$x=0$. Lemma~\ref{lem:phases} gives the matching and the convergence
of the currents.

The translations may grow with $R$. Thus we cannot simply pass to
the limit in the approximate eigenfunctions. We need the following
separation property.

\begin{lemma}\label{lem:separation}
The phases $\theta_1,\ldots,\theta_{2k}$ of Lemma~\ref{lem:matching}
satisfy \eqref{eq:NR}.
\end{lemma}

Let us see why it suffices to prove \eqref{eq:NR} just for the
nonzero divisors. For phases in the same orbit we choose the same
representative, changing the $l_j(R)$ accordingly. Multiply column $j$ of $B_R$ by
$e^{2\pi i l_j(R)x}$ and denote the resulting matrix by $F_R$. Now
the diagonal matrix is the same at all scales, up to an exponentially
small error. Thus for $U_R=F_R^{-1}F_{2R}$ we have
\[
                 D_*U_R-U_{R}(x+\alpha)D_*=O(e^{-cR}).
\]

Consequently $U_R$ is, up to an exponentially small error on a fixed
strip, a constant matrix, block diagonal with respect to the equal
phases. Indeed, for the nonzero divisors up to order $CR$ we use
the polynomial bound, and for the remaining Fourier coefficients
we use analyticity, taking $C$ sufficiently large.

Let $P_\lambda$ be the coordinate projection for a multiplier
$\lambda$ of $D_*$. To cancel the constant changes of basis we
pass to the limit in
\[
                        F_R(x)P_\lambda F_R(0)^{-1}
\]
(Section~\ref{sec:end}). At $x=0$ the limits sum to $I$.
Each has rank at most one there. Indeed, two independent columns
would give two independent exponentially decaying eigenfunctions
at the same phase and energy, contrary to the constancy of the
Wronskian. Thus there are $2k$ distinct multipliers. By our choice
of representatives the phases are distinct modulo $\alpha\Z$,
and we can apply Lemma~\ref{lem:orbits}.

\subsection{The separation of the phases}

Let
\[
 h_j(R)=\frac1{2\pi}\langle u_j,H'_{\vartheta_j(R)}u_j\rangle .
\]
Here $H'_\theta=\partial_\theta H_\theta$. Up to an exponentially
small error, $h_j(R)$ is the current of the column $b_j$,
see Lemma~\ref{lem:lift}.
The reciprocals of the currents $h_j(R)$ converge, after ordering, to
the angular velocities $\nu_j$ of the phases. There are $k$ of each
sign. If $\nu_i\ne\nu_j$, \eqref{eq:NR} follows quite easily. Indeed,
a violation would give us, after translating one of the approximate
eigenfunctions, two unit vectors at the same phase and energy with
residuals less than $R^{-b}$ for arbitrarily large $b$. By
\eqref{eq:current} their currents would have to be close, while their limits
are different, see Lemma~\ref{lem:distinct}.

We can already prove Theorem~\ref{thm:ac}, assuming only
$\beta(\alpha)=0$. By normalization, $\|B_R\|_{L^2}$ is bounded
independently of $R$. Since the current matrix is nearly diagonal
and the currents are bounded away from zero, so is $\|B_R^{-1}\|_{L^2}$.

For $I=[E-h,E+h]$ take a suitable dyadic $R\asymp_E\log(1/h)$.
Normalize $\mathbf1_I(H_\theta)\delta_0$ when it is nonzero and
write its lift as $B_Rg$. In each $g_j$ we keep only the Fourier mode $|n|\le CR$ for which $\theta+n\alpha$ is closest to
$\vartheta_j(R)$. All others in this range are at distance at
least $e^{-o(R)}$ by $\beta(\alpha)=0$. Averaging gives
\[
 dN(I)=\int_\T\langle\delta_0,\mathbf1_I(H_\theta)\delta_0\rangle
 \dd\theta\lesssim_E h
\]
(Section~\ref{sec:ids}).

Let us return to the separation of the phases. Can the velocities
coincide? Of course, if $v(\theta)=w(q\theta)$ with an integer $q>1$,
changing the phase by $1/q$ changes neither $H_\theta$ nor
$H'_\theta$.

How then do we separate two phases moving with the same velocity?
We vary the energy until one of them meets a translate of a third
phase moving in the opposite direction. We must control the gap
between the first two phases throughout. Moreover, several phases
may be involved in the resonance.

Suppose $\nu_i=\nu_{i'}$. For a small nonzero divisor choose a
dyadic $R$ so that
\[
 (2R)^{-Mb}<\delta=\|\theta_{i'}-\theta_i-n\alpha\|_\T\le R^{-Mb},
\]
where $b>\tau$ and $M$ is large. If $|n|>R^M$ we already have
the desired bound. Otherwise we follow the phases $\phi_i(w)$
at energy $E+w$ given by Lemma~\ref{lem:first}. At $w=0$ we have
$2\pi\phi_i'(0)=\nu_i+O(e^{-cR})$. Since the phases are roots of
one finite determinant, Lemma~\ref{lem:currents} gives on the disk of Lemma~\ref{lem:first}
\[
 |\phi_{i'}'(w)-\phi_i'(w)|\le 2|\phi_{i'}'(0)-\phi_i'(0)|=O(e^{-cR}).
\]
Thus the translated gap remains $\delta+O(e^{-cR})$ until $\phi_i$
meets a translate of a phase moving in the opposite direction.
All three phases then belong to the same resonant component.

The error in the reduction may exceed the multiplier gaps.
To compare derivatives we return to the zeros of the transfer trace.
Let $p$ be the number of ordered pairs $(i,j)$ with $\nu_i\ne\nu_j$.
At $E$ only these pairs contribute to \eqref{eq:test} among the
zeros assigned to translates of the phases. Allowing for the
remaining zeros gives the limiting upper bound
$(p+\tfrac12)(L(E)-\lambda)$ for some $\lambda<L(E)$. By subharmonicity it
persists near $E$ outside a polar set of base energies
(Proposition~\ref{prop:deficit}). If two multiplier derivatives
with the same limiting velocity differed appreciably, we would
gain two ordered pairs. Counting their translates contradicts the
bound. This gives \eqref{eq:real}.

In the component containing the three phases, velocities of both signs
occur. Fix the multiplier and order the roots in \emph{energy}. In the rescaled variables
the roots are $\xi/\nu_j+o(1)$, where $\xi$ is the rescaled change of argument
of the multiplier. Changing the sign of $\xi$ reverses their limiting
order. Yet the actual roots cannot cross, by the Wronskian argument
(Lemma~\ref{lem:crossings}).

What can we follow through the resonance? Suppose two consecutive
roots $t_j,t_{j+1}$ have the same limiting slope on the right.
We can translate one to the other on the \emph{whole} interval,
up to an error $\eta$ smaller than their gap. For some $\zeta=o(1)$,
\[
 |t_j(\xi+\zeta)-t_{j+1}(\xi)|\le\eta<t_{j+1}(\xi)-t_j(\xi),
 \qquad |\xi|\le c .
\]
We count the zeros of $t_j(\xi+v)-t_{j+1}(\xi)$ in a small disk about $\zeta$. By \eqref{eq:real} and the polynomial of multiplier
differences we keep zeros off the boundary along a detour in $\xi$
(Proposition~\ref{prop:translations}).

Thus $t_j(\xi+\zeta)>t_j(\xi)$. By iteration both limiting slopes
of rank $j$ have the sign of $\zeta$. Since the order reverses,
every repeated slope has the majority sign.

In the diagonal approximation a branch of opposite slope must
meet the midpoint of the two consecutive roots. The roots then
coincide, since no branch can lie strictly between them. Thus
the increment over the translation interval is exponentially small.
If one branch realizes both ranks after translation, the mean
value theorem gives $|\zeta|\lesssim e^{-\gamma R}$. Otherwise the slope has the majority
sign and is bounded away from zero off exponentially short intervals.
Integration gives the same exponential bound. Summing the gaps gives
$\delta\lesssim e^{-\gamma R}$ (Proposition~\ref{prop:diameter}),
a contradiction.

Interestingly, if one is content with Anderson localization
for a.e.\ phase, a shorter argument is possible. One can
then reverse the order of the two main steps of our proof,
establishing exponential decay of generalized eigenfunctions
for $dN$-a.e.\ $E\in\Sigma_k$ before even identifying the
$2k$ phases. We may report on this argument in a separate
paper.

\subsection{History and related results}\label{sec:history}

By \cite{GJ}, for any irrational $\alpha$ and a.e.\ $\theta$,
$H_\theta$ has pure point spectrum on
$\Sigma_1\cap\{E:L(E)>\beta(\alpha)\}$.

For general analytic potentials, without any restriction on the
acceleration, even the large coupling case of the Diophantine
localization problem was settled only recently \cite{CSZ,LWYZ}. See also
\cite{WYZ} for trigonometric polynomials.

Absolute continuity of the integrated density of states for all
irrational frequencies was proved in \cite{AD} for the noncritical
almost Mathieu operator and in \cite{GJ} for all noncritical Type~I
operators. See also \cite{GJZ} for perturbations of the almost Mathieu
operator under arithmetic assumptions on the frequency. For Diophantine
frequencies and large coupling it was proved in \cite{WXYZ} for
trigonometric polynomials and in \cite{LWYZ} for general analytic
potentials.

Our proof goes back in part to the argument of \cite{J}.
Where does one use the cosine in that argument? The Dirichlet
determinant on an interval of length $n$ is a polynomial of
degree $n$ in the cosine of the phase at the middle of the
interval. This allows one to use Lagrange interpolation to
prove separation of singular points. By the polynomial lemma
of \cite{D}, for a general analytic $v$ and $E\in\Sigma_k$
one can divide out a factor of absolute value $e^{nL(E)+o(n)}$
and be left with a trigonometric polynomial of degree
$kn+O(1)$. For $k>1$ two singular points no longer give us
enough values for interpolation. In Lemma~\ref{lem:cover}
we consider $2k+1$ points at a time.

The other ingredient is the intrinsic symplectic center of
\cite{GJ}. For a general analytic $v$ the dual operator has
infinite range and there is no finite dimensional transfer
matrix. One of the main results of \cite{GJ} is that the
$2k$-dimensional symplectic center dynamics nevertheless
persist, without any loss of analyticity. This was used for
arbitrary $k$ in the solution of the supercritical Ten
Martini problem \cite{GJY}.

We interpolate at real energies but allow complex phases, since the
multiplier obtained in Section~\ref{sec:quot} need not a priori have
absolute value one.

In the perturbative regime analytic reducibility of the
center outside a set of energies of Hausdorff dimension zero
was proved in \cite[Theorem~8.3]{LWYZ}, using the
nondegeneracy condition of \cite{WXYZ}. For the role of
transversality in the reducibility of cocycles with values
in compact groups see Krikorian \cite[\S\S6.4--6.5]{K},
and for renormalization and almost reducibility of symplectic
cocycles see Pan \cite[Theorem~A and Corollary~5.2.1]{P}.

As we saw above, separation of the phases is quite simple
if the angular velocities are distinct. See \cite{LWWZ}
for a class of examples where this is the case. Here we have
to prove \eqref{eq:NR} even when several of the angular
velocities coincide.

Interestingly, if one is content with Anderson localization
for a.e.\ phase, a shorter argument is possible. One can
then reverse the order of the two main steps of our proof,
establishing exponential decay of generalized eigenfunctions
for $dN$-a.e.\ $E\in\Sigma_k$ before even identifying the
$2k$ phases. We plan to report on this argument in a separate
paper

\par
\linespread{1.03}\normalsize
\section{Preliminaries}\label{sec:prelim}

We use the Euclidean norm and its operator norm. For periodic $F$ put
\[
 F_+(x)=F(x+\alpha),\qquad
 \|F\|_h=\sup_{|\Im x|\le h}\|F(x)\|,\qquad
 \|F\|_\W=\sum_{n\in\Z}\|\wh F(n)\|.
\]
For matrices of size at most $2k\times 2k$ we also use the submultiplicative norm
\[
 |F|_h=\sum_{i,j,n}|\wh F_{ij}(n)|e^{2\pi h|n|},\qquad
 \|F\|_h\le |F|_h,\qquad |F|_0\asymp_k\|F\|_\W .
\]
Constants $c,C>0$ may vary and depend on $v,\alpha,E$.

\subsection{Transfer matrices and finite intervals}\label{subsec:finite}

For a cocycle $(\alpha,A)$ and $n>0$ write
\[
 A^{(n)}(x)=A(x+(n-1)\alpha)\cdots A(x),\qquad
 A^{(0)}=I,\qquad A^{(-n)}(x)=A^{(n)}(x-n\alpha)^{-1}.
\]
Thus $A_z^{(N)}=A_{z,N}$. We choose boundary conditions so that the
characteristic polynomial is the transfer trace. Let $A_N(w)$ be the
restriction of $H_w$ to $[0,N-1]$ with
\[
                       u_N=iu_0,\qquad u_{-1}=-iu_{N-1}.
\]
Then it is easily seen that
\[
 T_N(w,z):=\det(z-A_N(w))=\operatorname{tr} A_{z,N}(w).
\]

On $[a,a+N-1]$ the matrix is $A_N(w+a\alpha)$, so for odd $N$ the
interval centered at zero gives
\[
                   A_N\big(w-(N-1)\alpha/2\big).
\]

\begin{lemma}\label{lem:uniform}
Let $\alpha$ be irrational and $E\in\R$. As $N\to\infty$,
$z\to E$ and $\Im w\to0$, uniformly in $\Re w$,
\[
 \begin{aligned}
 \|A_z^{(n)}(w)\|&\le e^{|n|L(E)+o(N)} &&(|n|\le N),\\
 |\partial_w^i\partial_z^j T_N(w,z)|&\le e^{NL(E)+o(N)}
                                      &&(0\le i+j\le2).
 \end{aligned}
\]
\end{lemma}

\begin{proof}
Given $\epsilon>0$, take $q$ with
\[
              \frac1q\int_\T\log\|A_{E,q}(x)\|\dd x<L(E)+\epsilon .
\]
For $n=mq+r\ge0$, $0\le r<q$, continuity for fixed $q$ and
unique ergodicity of $q\alpha$ give
\[
 \begin{aligned}
 \log\|A_z^{(n)}(w)\|
 &\le\sum_{l=0}^{m-1}\log\|A_{z,q}(w+lq\alpha)\|+O_q(1)\\
 &\le n(L(E)+2\epsilon)+O_\epsilon(1).
 \end{aligned}
\]
Use unimodularity for $n<0$, let $\epsilon\downarrow0$ and apply
Cauchy's estimate on polydisks of radius $1/N$.
\end{proof}

\subsection{Continued fractions and products of sines}\label{subsec:arithmetic}

For each $n\ge1$ choose an odd $N\ge n$ minimizing
\[
                   \frac{N-n}{n}+\|N\alpha\|_\T .
\]
We call $N$ a \emph{return length}. Odd multiples of $\alpha$ visit
every neighborhood of zero with bounded gaps, so
\[
                   N\sim n,\qquad \|N\alpha\|_\T=o(1).
\]

Let $p_s/q_s$ be the convergents of $\alpha$. By best approximation, for $s\ge1$,
\[
 \frac1{2q_{s+1}}<\|q_s\alpha\|_\T
   =\min_{0<|j|<q_{s+1}}\|j\alpha\|_\T<\frac1{q_{s+1}} .
\]
Thus for Diophantine $\alpha$,
\[
                 q_{s+1}<\gamma_0^{-1}q_s^\tau,\qquad \beta(\alpha)=0 .
\]

For interpolation we use the following form of the sine product estimate (cf.~\cite{AJ}).

\begin{lemma}\label{lem:sine}
Let $\beta(\alpha)=0$ and let $J$ consist of $M$ consecutive integers.
Choose $j_0\in J$ minimizing $|\sin\pi(x+j\alpha)|$.
Then uniformly in $x\in\T$,
\[
 \min_{0<|j|\le M}\|j\alpha\|_\T=e^{-o(M)},\qquad
 \prod_{j\in J\setminus\{j_0\}}|2\sin\pi(x+j\alpha)|=e^{o(M)} .
\]
\end{lemma}

\begin{proof}
For $q_s\le M<q_{s+1}$ use $\log q_{s+1}=o(q_s)$.
Lemma~4 in \cite{D} gives the product lower bound.
By unique ergodicity, uniformly in $x$ for fixed $0<\delta<1$,
\[
 \frac1M\sum_{j\in J\setminus\{j_0\}}\log|2\sin\pi(x+j\alpha)|
 \le\int_\T\log\max\{|2\sin\pi t|,\delta\}\dd t+o(1).
\]
The integral tends to zero as $\delta\downarrow0$.
\end{proof}

\section{Polynomial interpolation and decay}\label{sec:interp}

Assume $\beta(\alpha)=0$ and fix $E\in\Sigma_k$.

\subsection{Zeros of the transfer trace}\label{subsec:trace}

We adapt the polynomial lemma for Dirichlet determinants
\cite{D} to $T_N$. For all large return lengths $N$, the trace
has winding numbers $kN$ below and $-kN$ above on the two fixed boundary circles.
This gives exactly $2kN$ zeros throughout a fixed complex energy disk,
as needed in Section~\ref{sec:freeze}.

\emph{Growth off the real axis.}
Fix $E_*\in\Sigma_k$ and take $h$ inside the first affine interval
of $L_y(E_*)$ to the right of zero.
By regularity and openness of uniform hyperbolicity \cite{Av,AJS},
for some $0<\epsilon<h$ and disk $D$ about $E_*$ we have
\[
 (\alpha,A_z(\cdot+iy))\ \text{uniformly hyperbolic},\qquad
 |y\mp h|\le\epsilon,\quad z\in\overline D .
\]
Take a countable cover of $\Sigma_k$ by such disks.

The unstable and stable lines are complex line bundles over $\T$,
hence trivial. Locally in $(y,z)$ choose a continuous periodic frame $B$ with
\[
 A_z(x+iy)B(x)=B(x+\alpha)\diag(a(x),s(x)).
\]
For return lengths $N\to\infty$, locally uniformly in the parameters,
\[
 B(x)^{-1}B(x+N\alpha)=I+o(1),\qquad
 s^{(N)}(x)/a^{(N)}(x)=O(e^{-cN}).
\]
Taking the trace after iteration gives
\[
                   T_N(x+iy,z)=(1+o(1))a^{(N)}(x).
\]
By unique ergodicity, uniformly on compact families of $\log|a|$,
\begin{equation}\label{eq:tracegrowth}
 \frac1N\log|T_N(x+iy,z)|=\int_\T\log|a(t)|\dd t+o(1)=L_y(z)+o(1).
\end{equation}

\emph{Counting the zeros.}
For $|y\mp h|\le\epsilon$ and $z\in\overline D$, $T_N$ has no zeros
for all large return lengths. Shrinking $\epsilon$ if necessary, interior estimates in
\eqref{eq:tracegrowth} give uniformly
\[
 \frac{\partial_\theta T_N(\theta,z)}{NT_N(\theta,z)}
 =(\partial_x-i\partial_y)\frac{\log|T_N(x+iy,z)|}{N}
 \longrightarrow-i\partial_y L_y(z),\qquad \theta=x+iy .
\]
Since $T_N/a^{(N)}=1+o(1)$, taking winding numbers with $x$ increasing gives
\[
 \frac1N\operatorname{wind}T_N(\cdot+iy,z)
 =\frac1N\operatorname{wind}a^{(N)}=\operatorname{wind}a
 =-\frac1{2\pi}\partial_y L_y(z).
\]
The last equality follows by integrating in $x$ and letting $N\to\infty$.
This integer is constant in $(y,z)$ on each of the two regions,
hence equals $\mp k$ by taking $z=E_*$.

The two boundary windings are $kN$ below and $-kN$ above.
Thus for all large return lengths and all $z\in D$ the argument
principle gives, counting multiplicity,
\[
 \mathcal Z_N(z)=\{u\in\C/\Z:T_N(u,z)=0,\ |\Im u|<h\},\qquad
 \#\mathcal Z_N(z)=2kN .
\]
More generally, as in \cite{WWYZ}, for each $l\in\Z$,
\[
 \frac1N\sum_{u\in\mathcal Z_N(z)}e^{2\pi ilu}
 =\frac1{2\pi iN}\int_{\partial\{|\Im\theta|<h\}}
 e^{2\pi il\theta}\frac{\partial_\theta T_N}{T_N}\dd\theta
 \longrightarrow 2k\mathbf1_{l=0}.
\]

\emph{Factorization.}
For $E\in D\cap\Sigma_k$, the slopes at $0^\pm$ are also $\pm2\pi k$.
By convexity,
\[
                 L_y(E)=L(E)+2\pi k|y|,\qquad |y|<h+\epsilon .
\]
By regularity we have uniform hyperbolicity at $E$ for $0<|y|<h+\epsilon$.
Let $N\to\infty$ through return lengths and $z\to E$ independently.
On any closed substrip away from $\T$, the same argument as in
\eqref{eq:tracegrowth} excludes zeros for large $N$. Thus the zeros
approach $\T$, and the Fourier limits give
\[
 \max_{u\in\mathcal Z_N(z)}|\Im u|=o(1),\qquad
 \frac1N\sum_{u\in\mathcal Z_N(z)}\delta_u\longrightarrow 2k\,d\theta .
\]
Thus uniformly on $|\Im\theta|=h$,
\[
 \frac1N\sum_{u\in\mathcal Z_N(z)}\log|2\sin\pi(\theta-u)|
 \longrightarrow 2k\int_\T\log|2\sin\pi(\theta-t)|\dd t=2\pi kh .
\]
Dividing $T_N$ by the $2kN$ sine factors gives a periodic nonvanishing
holomorphic function with log modulus $NL(E)+o(N)$ on both circles
by \eqref{eq:tracegrowth}. By harmonicity,
\begin{equation}\label{eq:traceproduct}
 |T_N(\theta,z)|=e^{NL(E)+o(N)}
 \prod_{u\in\mathcal Z_N(z)}|2\sin\pi(\theta-u)|,\qquad |\Im\theta|\le h .
\end{equation}

\emph{The polynomial at a fixed energy.}
We now fix $z=E$ and center the interval at zero.
For $w=\theta+iy$, $\theta\in\T$, $y=o(1)$, set
\[
 Q_N(\zeta)=\prod_{u\in\mathcal Z_N(E)}
       \big(\zeta-e^{2\pi i(u-iy+(N-1)\alpha/2)}\big).
\]
For an $N$-site interval $I=[a,b]\cap\Z$, evaluate at its center,
$\zeta_I=e^{2\pi i(\theta+(a+b)\alpha/2)}$. Then
\[
 \prod_{u\in\mathcal Z_N(E)}|2\sin\pi(w+a\alpha-u)|
 =e^{\pi\sum_u(\Im u-y)}|Q_N(\zeta_I)|=e^{o(N)}|Q_N(\zeta_I)|.
\]
By \eqref{eq:traceproduct},
\begin{equation}\label{eq:det}
 |T_N(w+a\alpha,E)|=e^{NL(E)+o(N)}|Q_N(\zeta_I)|.
\end{equation}
For fixed $E,N,y$ the same monic polynomial of degree $2kN$ works
for every $I$ and $\theta$.

\subsection{The trace on an interval}

\begin{lemma}\label{lem:green}
Let $I=[a,b]\cap\Z$ have length $N$. Put $U_p=(u_p,u_{p-1})^\top$
and $f=(H_w-z)u$. As $N\to\infty$, $z\to E$ and $\Im w\to0$,
uniformly in $p\in I$,
\begin{equation}\label{eq:inhomogeneous}
 e^{-NL(E)}|T_N(w+a\alpha,z)|\,\|U_p\|
 \le e^{o(N)}\Big(\sum_{l\in\{a,b+1\}}e^{-L(E)|p-l|}\|U_l\|
          +\sum_{j=a}^b e^{-L(E)|p-j|}|f_j|\Big).
\end{equation}
For $z=E$ and return lengths $N$, the left side can be replaced by
$|Q_N(\zeta_I)|\,\|U_p\|$.
\end{lemma}

\begin{proof}
Write
\[
 T_{l\to j}=A_z^{(j-l)}(w+l\alpha),\quad
 A=T_{p\to b+1},\quad B=T_{a\to p},\quad e=(1,0)^\top.
\]
Since $BA+(BA)^{-1}=\operatorname{tr}(AB)I$, iterating
$U_{j+1}=T_{j\to j+1}U_j+ef_j$ in both directions gives
\[
 \begin{aligned}
 &T_N(w+a\alpha,z)U_p=B(AU_p)+A^{-1}(B^{-1}U_p)\\
 &\quad=B\Big(U_{b+1}-\sum_{j=p}^b T_{j+1\to b+1}ef_j\Big)
   +A^{-1}\Big(U_a+\sum_{j=a}^{p-1}T_{j+1\to a}ef_j\Big).
 \end{aligned}
\]
The transfer lengths sum to $N-|p-l|$ for $U_l$ and
$N-|p-j-1|\le N+1-|p-j|$ for $f_j$.
Apply Lemma~\ref{lem:uniform} and, at return lengths for $E$, \eqref{eq:det}.
\end{proof}

\subsection{Lagrange interpolation}

\begin{lemma}\label{lem:lagrange}
Let $x_0,\ldots,x_d$ be the points of $r+1$ disjoint orbit segments
$y_i+J_i\alpha\subset\T$, where the $J_i$ are integer intervals,
$r$ is fixed and $d=O(n)$. Denote by $\delta$ the least distance
between segments and set $\delta=1$ if $r=0$. For
$w_a=e^{2\pi i x_a}$ and any monic polynomial $Q$ of degree at most $d$,
\begin{equation}\label{eq:leading}
                   \max_a |Q(w_a)|\ge e^{-o(n)}\delta^r .
\end{equation}
\end{lemma}

\begin{proof}
As in the proof of Lemma~5 in \cite{D}, omit from each segment a point
$x_{b_i}$ nearest to $x_a$. By Lemma~\ref{lem:sine},
\[
 \prod_{x_b\in y_i+J_i\alpha,\ b\ne b_i}|w_a-w_b|=e^{o(n)} .
\]
For bounded lengths use separation within the segment.
The $r$ omitted points other than $x_a$ give
\[
 \prod_{b\ne a}|w_a-w_b|\ge e^{-o(n)}(4\delta)^r,
 \qquad |2\sin\pi x|\ge4\|x\|_\T.
\]
Comparing leading coefficients in Lagrange interpolation for $z^{d-\deg Q}Q(z)$ gives
\[
 1=\left|\sum_{a=0}^d\frac{w_a^{d-\deg Q}Q(w_a)}{\prod_{b\ne a}(w_a-w_b)}\right|
 \le e^{o(n)}(4\delta)^{-r}\max_a |Q(w_a)|.\qedhere
\]
\end{proof}

\subsection{Two cuts for an approximate solution}

\begin{lemma}\label{lem:cuts}
Fix an integer $A\ge1$. Let $w=\theta+iy$, $\theta\in\T$,
$y=o(1)$ as $s\to\infty$ through integers. For all large $s$
there are $a_-<0<a_+$ with $s\le|a_\pm|\le Cs$ such that
for every $u$ and $f=(H_w-E)u$,
\[
 \max_{|m-a_\pm|\le As+1}|u_m|
 \le e^{o(s)}\max_{|j|\le Cs}\big(e^{-2AsL(E)}|u_j|+|f_j|\big).
\]
Here $C$ may also depend on $A$.
\end{lemma}

\begin{proof}
Take a return length $n\sim8As$. Applying Lemma~\ref{lem:lagrange} separately
to $\theta\pm(5As+j)\alpha$, $0\le j\le2kn$, gives
\[
  |Q_n(e^{2\pi i(\theta+a_\pm\alpha)})|\ge e^{-o(n)}
  \quad\text{for some } a_\pm\in\pm[5As,5As+2kn]\cap\Z.
\]
On the $n$-site interval $I=[a,b]\cap\Z$ centered at $a_\pm$,
\[
 \min\{m-a,b-m\}\ge(n-1)/2-As-1\ge2As\qquad(|m-a_\pm|\le As+1).
\]
Thus \eqref{eq:inhomogeneous} at $m$ gives
\[
 |u_m|\le e^{o(s)}\left(e^{-2AsL(E)}\max_{a-1\le j\le b+1}|u_j|
                             +\max_{j\in I}|f_j|\right).
\]
Choose $C$ so both enlarged intervals lie in $[-Cs,Cs]$.
\end{proof}

\subsection{The Lyapunov rate}\label{sec:decay}

Allow the energy to vary. For $C,p\ge1$ and $J\subset\R$ let $\Theta_{C,p}(J)$ consist of the phases
$\theta$ admitting a solution of
\begin{equation}\label{eq:normalized}
 H_\theta u=Eu,\qquad E\in J,\qquad u_0=1,\qquad |u_l|\le C(1+|l|)^p .
\end{equation}
Fix $E_0\in\Sigma_k$, $J=[E_0-h/2,E_0+h/2]$, $h\ge0$.
For a return length $n$ put
\[
 J_n=\{j\in\Z:|j|\le(n-1)/2-\sigma n\},\qquad 0<\sigma<1/(4k+2).
\]
For large $n$,
\[
 (2k+1)|J_n|=(2k+1)(1-2\sigma)n+O(1)>2kn=\deg Q_n .
\]

As in the proof of Theorem~2 in \cite{D}, we put the error in the
energy into the residual. This lets us use $Q_n$ at $E_0$ for every
$E\in J$. For $u$ as in \eqref{eq:normalized} put
$f=(H_\theta-E_0)u=(E-E_0)u$. Then
\[
 \sum_{l=a}^b e^{-L(E_0)|l|}|f_l|
 \le\tfrac{Ch}2\sum_l e^{-L(E_0)|l|}(1+|l|)^p=O(h).
\]
Center $[a,b]$ of length $n$ at $j\in J_n$.
Since $\min\{-a,b+1\}\ge\sigma n$ and $\|U_a\|+\|U_{b+1}\|=O(n^p)$,
Lemma~\ref{lem:green} at zero and $u_0=1$ give
\begin{equation}\label{eq:onepoly}
 \max_{j\in J_n}|Q_n(e^{2\pi i(\theta+j\alpha)})|
 \le e^{o(n)}\big(h+e^{-\sigma nL(E_0)}\big),
 \qquad \theta\in\Theta_{C,p}(J).
\end{equation}

\begin{proposition}\label{prop:decay}
Let $\beta(\alpha)=0$ and $E\in\Sigma_k$. Suppose $E$ is a
generalized eigenvalue at $2k$ phases $\theta_i$ satisfying
\eqref{eq:NR}. Then every generalized eigenfunction at $E$ on
these orbits satisfies \eqref{eq:exact-rate}.
\end{proposition}

\begin{proof}
Normalize an arbitrary generalized eigenfunction on each orbit as in
\eqref{eq:normalized}, with common $C,p$. Translation changes only $c_E$ in \eqref{eq:NR}.

For the first solution, as in the proof of Theorem~1 in \cite{D}, take
\[
 j\in\operatorname*{arg\,max}_{p\in\Z}
       e^{-s|m-p|}\|U_p\|,\qquad m\in\Z,\qquad 0<s<L(E).
\]
Polynomial growth gives a maximum. We show that $j$ stays bounded
as $m$ varies. By maximality and the triangle inequality,
\[
 \|U_l\|\le e^{s|j-l|}\|U_j\|,\qquad l\in\Z .
\]
Suppose $|j|$ is large. Take a return length $n\sim |j|/2$
and interpolate as in \cite{J} on the segments
\[
 \theta_i+J_n\alpha\quad(1\le i\le2k),\qquad
 \theta_1+(j+J_n)\alpha .
\]
For the first $2k$ segments apply \eqref{eq:onepoly} with $E_0=E$, $h=0$.
Center $[a,b]$ of length $n$ at $j+l$, $l\in J_n$.
Since $\min\{j-a,b+1-j\}\ge\sigma n$, \eqref{eq:inhomogeneous} gives
\[
 |Q_n(e^{2\pi i(\theta_1+(j+l)\alpha)})|
 \le e^{o(n)}\!\sum_{p\in\{a,b+1\}} e^{-L(E)|j-p|}
                      \frac{\|U_p\|}{\|U_j\|}
 \le e^{-(L(E)-s)\sigma n+o(n)} .
\]
By \eqref{eq:NR}, points on segments from distinct orbits are at least
$c_E(1+4n)^{-b_E}$ apart.
On the first orbit, for $l,l'\in J_n$,
\[
 n/2\le |j+l-l'|\le4n,\qquad
 \|(j+l-l')\alpha\|_\T\ge e^{-o(n)}
\]
by Lemma~\ref{lem:sine}. Thus the segments are disjoint.
Since $(2k+1)|J_n|>2kn$, \eqref{eq:leading} gives
\[
              e^{-o(n)}\le e^{-(L(E)-s)\sigma n+o(n)},
\]
a contradiction.

Hence $|j|\le C_s$ independently of $m$. By maximality,
\[
 \|U_m\|\le e^{-s|m-j|}\|U_j\|\lesssim_s e^{-s|m|}.
\]
Conversely, Lemma~\ref{lem:uniform} gives
\[
 1\le\|U_0\|\le\|A_E^{(-m)}(\theta_1+m\alpha)\|\,\|U_m\|
                   \le e^{|m|L(E)+o(|m|)}\|U_m\|.
\]
Apply both bounds at $m+1$ and let $s\uparrow L(E)$.
Translation and normalization preserve \eqref{eq:exact-rate}.
\end{proof}

\subsection{From energies to phases}\label{sec:cover}

\begin{lemma}\label{lem:cover}
Fix $0<\gamma<1/(2k)$. For all small $h>0$,
$\Theta_{C,p}(J)$ is covered by $O_{E_0}(\log(1/h))$ arcs of radius $h^\gamma$.
\end{lemma}

\begin{proof}
Take $\sigma=1/(8k+4)$ and a return length
\[
      n\ge\frac{\log(1/h)}{\sigma L(E_0)},\qquad n\asymp_{E_0}\log(1/h).
\]
Choose a maximal family $\theta_1,\ldots,\theta_l\in\Theta_{C,p}(J)$ with
\[
 \|\theta_i-\theta_j-m\alpha\|_\T\ge h^\gamma,
                  \qquad j<i,\quad |m|\le n .
\]
Since $J_n-J_n\subset[-n,n]$, Lemma~\ref{lem:lagrange} and
\eqref{eq:onepoly} would give for $l>2k$
\[
 h^{2k\gamma}e^{-o(n)}
 \le\max_{1\le i\le 2k+1}\max_{j\in J_n}
 |Q_n(e^{2\pi i(\theta_i+j\alpha)})|\le he^{o(n)} ,
\]
impossible since $2k\gamma<1$. Thus $l\le2k$ and by maximality
\[
 \Theta_{C,p}(J)\subset
 \bigcup_{i=1}^l\bigcup_{|m|\le n} B(\theta_i+m\alpha,h^\gamma).\qedhere
\]
\end{proof}

\begin{proof}[\proofname\ of Theorem~\ref{thm:dimension}]
Fix $0<\gamma<1/(2k)$ and $B\subset\Sigma_k$.
Choose $\dimH B<t<\gamma s$. Take intervals $J_j$ of lengths $h_j$
with $B\subset\limsup_j J_j$ and $\sum_j h_j^t<\infty$.
Retain $J_j$ if $\Theta_{C,p}(J_j)$ has a finite cover by arcs $I$
with $\sum_I |I|^s\le h_j^t$.
For each $E\in B$ we retain every sufficiently short $J_j$ containing
$E$. Indeed, by Lemma~\ref{lem:cover} applied to $[E-h_j,E+h_j]$,
\[
             \sum_I |I|^s\lesssim_E \log(1/h_j)\,h_j^{\gamma s}
                         =o(h_j^t).
\]
Thus every point of $\Theta_{C,p}(B)$ lies in infinitely many
of these arcs. By the Hausdorff--Cantelli lemma \cite[Lemma~4.8]{KS},
\[
 \dimH\Theta_{C,p}(B)\le s.
\]
Letting $s\downarrow\dimH B/\gamma$ gives
$\gamma\dimH\Theta_{C,p}(B)\le\dimH B$.
Translating a nonzero entry to the origin and normalizing gives
\[
 \Theta(B)=\bigcup_{C,p\in\Z_{\ge1}}\ \bigcup_{m\in\Z}
                  (\Theta_{C,p}(B)+m\alpha).
\]
Countable stability and $\gamma\uparrow1/(2k)$ give \eqref{eq:dimension}.
For $B\subset\Sigma_+$ of dimension zero apply it to each $B\cap\Sigma_k$.
\end{proof}

\begin{corollary}\label{cor:transfer}
For Borel $B\subset\Sigma_+$, $\dimH B=0$ implies
$\dimH\Theta(B)=dN(B)=0$.
\end{corollary}

\begin{proof}
By \cite[Theorem~2.11(b)]{Dam}, the integrand below vanishes outside
$\Theta(B)$, a null set by Theorem~\ref{thm:dimension}. Thus
\[
 dN(B)=\int_\T\langle\delta_0,\mathbf1_B(H_\theta)\delta_0\rangle
                      \dd\theta=0 .\qedhere
\]
\end{proof}

\section{Currents and the intrinsic center}\label{sec:scalar}

Let $\alpha$ be irrational and $A_N=A_N(\theta)$ as in Section~\ref{subsec:finite}.
For a unit vector $u$ put
\[
 r(u)=\|(A_N-E)u\|,\qquad
 d(u)=\langle u,A_N'u\rangle
     =\sum_{n=0}^{N-1}v'(\theta+n\alpha)|u_n|^2 .
\]
We call $d(u)/(2\pi)$ the current. If $A_Nu=\lambda u$, then $\lambda'(\theta)=d(u)$.

\subsection{Finite eigenvalue branches}

We may assume $v$ is nonconstant, since otherwise $\Sigma_+=\varnothing$.
Let $\wt A_N$ retain the modes $|l|\le N^2$ of $v$ in $A_N$.
On a smaller fixed strip,
\[
 \|\wt A_N-A_N\|_{C^1}\le Ce^{-cN^2}.
\]
By simplicity on $\T$, write
\[
 \wt A_N(x)=\sum_i\lambda_i(x)P_i(x),\qquad
 \lambda_1(x)<\cdots<\lambda_N(x).
\]
Let $\xi_i(F)$ be local lifts of the roots $x\in\C/\Z$ of
$\det(F-\wt A_N(x))=0$.

\begin{lemma}\label{lem:currents}
For every $E\in\R$ outside a set of Hausdorff dimension zero,
there exists $b=b(E)>2$ such that for all sufficiently large $N$
the following hold.
\begin{enumerate}
\item On $|F-E|<2N^{-b}$ the phase roots are simple and holomorphic.
Moreover, $|\xi_i'|\le N^{2b}$ and $|g'|\le N^{2b}|g|$ for $g=\xi_i'-\xi_j'$.
\item Let $\theta\in\T$ satisfy
$\operatorname{dist}(E,\sigma(\wt A_N(\theta)))<N^{-b}$. On
$|x-\theta|<2N^{-b}$ the eigenvalues are simple and
$\lambda_i,P_i$ are holomorphic. We have $|g'|\le N^{2b}|g|$ for
$g=\lambda_i-\lambda_j$ and for each entry of $P_i$.
\end{enumerate}
\end{lemma}

For the application of B\'ezout's theorem \cite[Theorem~1.1]{Sot}, put
$Z=e^{2\pi ix}$ and $P=Z^{Nd}\det(F-\wt A_N(x))$, where $d$ is the
degree of the truncation. The extreme coefficients in $Z$ are nonzero
constants. Since $[F^N]P=Z^{Nd}$ and $P(F,0)\ne0$, no nonconstant
factor depends on $Z$ alone. Simplicity on $|Z|=1$ thus makes $P$ square-free.
Off the respective discriminants, implicit differentiation and the
adjugate formula express $f=e^{2\pi i\xi_i}$ and each $g$ above as
rational functions of degree $O(N^3)$ in the parameter and at most
two roots. Hence each value has at most $N^C$ preimages on nonconstant
branches. Indeed, these are isolated solutions of the root and value
equations in at most three variables.

In each parameter plane mark the discriminant zeros and the zeros of
these nonconstant branches. For integers $b>C+2$ exclude intervals
of radius $C_0N^{-b}$ about $\Re F$ for marked $F$ and about all
$\lambda_l(\arg Z/(2\pi))$ for marked $Z\ne0$. By the Lipschitz bound
on $\lambda_l$, for large fixed $C_0$ the disks of radius $3N^{-b}$
avoid the marks. The branches thus extend there and $x\mapsto Z$ is
injective on the phase disk. Apply Hayman's inequality \cite[Theorem~5.1]{Hay}
to the nonconstant branches, now zero-free, on disks of radius $N^{-b}$.
At their centers,
\[
 2\pi|\xi_i'|=|f'/f|\le4N^{C+b},\qquad |g'|\le4N^{C+b}|g|.
\]
The latter holds also for constant $g$, including $g\equiv0$.
With $C$ large enough there are at most $N^C$ intervals per $N$. Their limsup has dimension at most $(C+1)/b$
by \cite[Lemma~4.8]{KS}. Intersect over $b$.

For $0<h<N^{-b}$ we obtain
\begin{equation}\label{eq:inversecover}
 \{\theta\in\T:\operatorname{dist}(E,\sigma(\wt A_N(\theta)))\le h\}
 \subset\bigcup_i\Re\xi_i([E-h,E+h])\pmod1 .
\end{equation}
Clearing negative powers of $e^{2\pi ix}$ gives degree at most $2N^3$.
Thus there are at most $2N^3$ arcs of length $\le 2hN^{2b}$.
On $[a,a+N-1]$ the roots shift by $-a\alpha$, hence by $(N-1)\alpha/2$
on the centered odd interval.

\subsection{A common current for a cluster of eigenvalues}

When eigenvalues cluster near $E$, a small residual need not single
out one eigenvector. We show that all unit vectors with small residual
have nearly the same current.

\begin{corollary}\label{cor:tolerances}
For $E$ as in Lemma~\ref{lem:currents} there exists $q=q(E)>2$
such that the following holds for all large $N$ and all $\theta\in\T$.
Choose any $\lambda_j(\theta)$ nearest $E$. If $u,x,y$ are unit
vectors with $r(u),r(x),r(y)\le\epsilon\le N^{-4q}$, then
\begin{equation}\label{eq:current}
 |d(u)|>N^{-q},\qquad
 |\langle x,(A_N'-\lambda_j'I)y\rangle|
       \le N^q(\epsilon+e^{-cN^2}) .
\end{equation}
\end{corollary}

\begin{proof}
Take $q>2b+5$ and put $K=\wt A_N-\lambda_j I$. By the choice of $j$,
for $w=u,x,y$ we have
\[
 \max\{|\lambda_j-E|,\tfrac12\|Kw\|\}
 \le\|(\wt A_N-E)w\|\le\epsilon+Ce^{-cN^2}<N^{-b}.
\]
Put $g_i=\lambda_i-\lambda_j$. Differentiate $K=\sum_i g_iP_i^2$
using $g_iP_i=P_iK=KP_i$ to get
\[
 K'=\sum_i(g_i'P_i+P_i'P_iK+KP_iP_i').
\]
By Lemma~\ref{lem:currents}(2) and $|(P_i)_{ab}|\le1$,
\[
 \|P_i'\|\le N^{2b+1},\qquad
 |g_i'|\|P_iy\|\le N^{2b}\|P_iKy\|.
\]
Summing and using $K=K^*$ at $\theta$, we obtain
\[
 |\langle x,K'y\rangle|
 \lesssim N^{2b+2}(\|Kx\|+\|Ky\|)
 \lesssim N^{2b+2}(\epsilon+e^{-cN^2}) .
\]
This proves the mixed estimate after adding the Fourier tail.
For a local inverse, Lemma~\ref{lem:currents}(1) gives
\[
 1=\xi_i'(\lambda_j(\theta))\lambda_j'(\theta),\qquad
 |\lambda_j'(\theta)|\ge N^{-2b}.
\]
Taking $x=y=u$ gives
\[
 |d(u)|\ge|\lambda_j'(\theta)|-N^q(\epsilon+e^{-cN^2})
      \ge N^{-2b}-2N^{-3q}>N^{-q}.\qedhere
\]
\end{proof}

\subsection{The center projection}\label{sec:center}

Fix $E\in\Sigma_k$. For $z$ near $E$ put
\[
 (\LL_{x,z}u)_j=\sum_l\wh v_lu_{j+l}+
 (2\cos2\pi(x+j\alpha)-z)u_j,\qquad (Su)_j=u_{j+1}.
\]
Then $S\LL=\LL_+S$. By analyticity and $\omega(E)=k$, choose $\varrho>0$ with
\[
 \sum_l|\wh v_l|e^{2\varrho|l|}<\infty,\qquad
 L_{s/(2\pi)}(E)=L(E)+k|s|\quad (|s|\le2\varrho).
\]

\emph{Two Green functions.}
Following the rank-two construction of \cite{GJYR}, put for $s=\pm\varrho$
\[
 X_s=\ell^2(e^{-2s|j|}),\qquad Y_s=\ell^2(e^{-2sj}),\qquad
 (D_su)_j=e^{-sj}u_j .
\]
On all four spaces $\|S^l\|\le e^{\varrho|l|}$, so $\LL$ is bounded.
Define the unitary Aubry transform on $L^2(\T,\ell^2)$ by
\[
 \wh{(\mathcal U f)_j}(n)=e^{2\pi inj\alpha}\wh f_n(-j).
\]
It takes the shifts $f_{n\pm1}$ to multiplication by $e^{\mp2\pi i(x+j\alpha)}$
and multiplication by $e^{2\pi il(\theta+n\alpha)}$ to $S^l$.
Since $D_s S^lD_s^{-1}=e^{sl}S^l$, on the direct integrals we have
\[
 \mathcal U(H_{\theta-is/(2\pi)}-E)\mathcal U^{-1}
              =D_s\LL_{x,E}D_s^{-1}.
\]
Near $-s/(2\pi)$, $L_y(E)$ is positive and affine. Hence by uniform
hyperbolicity \cite{Av,AJS} and \cite[Theorem~4.4]{GJYZ},
\[
 \sup_{\theta\in\T}\|(H_{\theta-is/(2\pi)}-E)^{-1}\|<\infty .
\]
Thus $D_s\LL_{x,E}D_s^{-1}$ and its adjoint are uniformly bounded below,
first for a.e.\ $x$, then by continuity for every $x\in\T$.
As $D_s:Y_s\to\ell^2$ is unitary, $\LL_{x,E}$ is invertible on $Y_s$.
For $x$ in a strip and $z$ near $E$ we obtain holomorphic inverses
\[
             G_\pm=(\LL_{x,z}|_{Y_{\pm\varrho}})^{-1}.
\]

\emph{The projection.}
Put $\chi=\mathbf1_{[0,\infty)}$ and $K=[\LL,\chi]$.
For each $l$, exactly $|l|$ pairs $(i,i+l)$ cross the cut. Thus
\[
 K_{i,i+l}=\wh v_l(\chi_{i+l}-\chi_i),\qquad
 \sum_{i,j}e^{\varrho(|i|+|j|)}|K_{ij}|
       =\sum_l|l\wh v_l|e^{\varrho|l|}<\infty .
\]
Hence $K:X_\varrho\to X_{-\varrho}=Y_\varrho\cap Y_{-\varrho}$ is compact.
For $u\in X_\varrho$, $\chi u\in Y_\varrho$ and $(1-\chi)u\in Y_{-\varrho}$.
Commuting $\LL$ past the cut in $u=G_+\LL\chi u+G_-\LL(1-\chi)u$ gives
\begin{equation}\label{eq:K1}
 \mathcal R=G_+\chi+G_-(1-\chi),\qquad
 \LL\mathcal R=I,\qquad
 \mathcal P=I-\mathcal R\LL=(G_+-G_-)K .
\end{equation}
Thus $\mathcal P$ is a compact projection onto $\ker_{X_\varrho}\LL$, hence of finite rank.

\emph{The current.}
We use the unweighted pairing, conjugate linear in the first argument,
and the reflected adjoint
\[
 X_s^*=X_{-s},\qquad Y_s^*=Y_{-s},\qquad
 F^*(x,z)=F(\bar x,\bar z)^* .
\]
Since $\LL^*=\LL$, we have $K^*=-K$ and $G_+^*=G_-$.
By \eqref{eq:K1} the current form \cite{N,LXZ,LWYZ,GJY,LWWZ,WXZ} satisfies
\[
 J=iK=J^*,\qquad
 \mathcal P^*J=iK(G_+-G_-)K=J\mathcal P.
\]
Here $J$ is independent of $x,z$. Write $e_j=\delta_j$.
Since $S^*\chi S=\chi-e_0e_0^*$ and $S^*\LL_+S=\LL$, we have
\[
 S^*JS-J=-i[\LL,e_0e_0^*].
\]
Thus for real $x,z$ and $u,w\in\ker_{X_\varrho}\LL$,
\[
 \langle Su,JSw\rangle-\langle u,Jw\rangle
 =i\big(\bar u_0(\LL w)_0-\overline{(\LL u)_0}w_0\big)=0.
\]
For real $x,z$ the restriction of $J$ to the kernel is nondegenerate.
Indeed, if $u=\mathcal Pu$ is $J$-orthogonal to the kernel, then
\[
 iKu=J\mathcal Pu=\mathcal P^*Ju=0,\qquad
 u=(G_+-G_-)Ku=0 .
\]

\subsection{Rank and signature}

At $z=E$ let $v^{[n]}$ retain the modes $|l|\le n$.
By exponential decay, continuity of inversion and \eqref{eq:K1},
uniformly in $x\in\T$ we have
\[
 \|\LL^{[n]}-\LL\|_{Y_{\pm\varrho}\to Y_{\pm\varrho}}
 +\|J^{[n]}-J\|_{X_\varrho\to X_{-\varrho}}
 +\|\mathcal P^{[n]}-\mathcal P\|_{X_\varrho\to X_\varrho}\longrightarrow0 .
\]
Nearby projections restrict to isomorphisms between their ranges.
By nondegeneracy, the rank of
$\mathcal P$ and the signature of $J|_{\ran\mathcal P}$ are constant on $\T$
and unchanged for large $n$.

Let $d=\deg v^{[n]}$ and $\pm\gamma_j$, $\gamma_j\ge0$, $1\le j\le d$,
be the one-step dual exponents with multiplicity.
By \cite[Theorem~1.1]{GJYZ}, for $s>0$,
\[
 L^{[n]}_{s/(2\pi)}(E)-L^{[n]}_0(E)=\sum_{j=1}^d\max\{s-\gamma_j,0\}.
\]
For large $n$, uniform hyperbolicity persists on
$[a,b]=[\varrho/2,3\varrho/2]$, so the left side is affine there.
By continuity at the endpoints the two slopes at $\varrho$ satisfy
\[
 \#\{j:\gamma_j<\varrho\}=\#\{j:\gamma_j\le\varrho\}
 =\frac{L^{[n]}_{b/(2\pi)}(E)-L^{[n]}_{a/(2\pi)}(E)}{b-a}
 \longrightarrow k .
\]
Thus both counts equal $k$ for large $n$.

Fix such an $n$ and omit $[n]$ on $\LL,J,K$.
Since $\wh v_{\pm d}\ne0$, the data $(u_{-d},\ldots,u_{d-1})\in\C^{2d}$
parametrize all solutions. Shifting the weights gives
\[
 \sum_m e^{-2\varrho|m|}\sum_{j=-d}^{d-1}|u_{m+j}|^2
 \asymp_{d,\varrho}\|u\|_{X_\varrho}^2 .
\]
At a two-sided regular phase let $V_\lambda$ be the Oseledets spaces.
Since $\pm\varrho$ are not exponents, summability at $\pm\infty$
selects precisely the components with $\pm\lambda<\varrho$. Hence
\[
 \ker_{X_\varrho}\LL=\bigoplus_{|\lambda|<\varrho}V_\lambda,\qquad
 \dim\ker_{X_\varrho}\LL=2\#\{j:\gamma_j<\varrho\}=2k .
\]
On the full solution space $J=iK$ has matrix
\[
 \begin{pmatrix}0&B\\ B^*&0\end{pmatrix},\qquad
 B_{ab}=i\wh v^{[n]}_{d+b-a}\quad(0\le a,b<d).
\]
Since $B$ is lower triangular with diagonal $i\wh v_d\ne0$, the signature is $(d,d)$.

Let $U=\bigoplus_{\lambda<-\varrho}V_\lambda$.
As $K$ has finite support, the current is invariant for all solutions.
For $u\in U$ and $w\in U+\ker_{X_\varrho}\LL$ the forward growth rates
have negative sum. Hence
\[
 \langle u,Jw\rangle=\langle S^m u,JS^m w\rangle\longrightarrow0
 \qquad(m\to+\infty).
\]
The nondegenerate $J$-orthogonal complement of the kernel has dimension
$2(d-k)$ and contains the isotropic space $U$ of dimension $d-k$.
Its signature is therefore $(d-k,d-k)$, leaving $(k,k)$ on the kernel.
This proves the same for $v$.

\begin{proposition}\label{prop:center}
There exist $h>0$ and a disk about $E$ such that for $|\Im x|\le h$
and $z$ in this disk, the kernels $\ker_{X_\varrho}\LL_{x,z}$ admit
a periodic frame $Z_z(x)$ of $2k$ columns, holomorphic in $(x,z)$.
Write $SZ_z=Z_{z,+}M_z$. Then
\[
 H=Z_z^*JZ_z=M_z^*H_+M_z,\qquad
 \mathcal P=Z_z Z_z^\sharp,\qquad Z_z^\sharp=H^{-1}Z_z^*J .
\]
Here $H$ is independent of $z$ and has signature $(k,k)$ for real $x$.
Moreover, $\|M_E^{(j)}\|_h\le C_\epsilon e^{\epsilon|j|}$ for every
$\epsilon>0$ and $j\in\Z$.
\end{proposition}

\begin{proof}
The first turning point is zero, so the T-acceleration of \cite{GJ} is $k$.
By \cite[Theorem~1.9]{GJ}, take a periodic analytic frame $Z_E$ of $2k$
solutions. Taking $0<h<L(E)/(2\pi)$ strictly inside the strip of
analyticity, we have
\[
 SZ_E=Z_{E,+}M_E,\qquad
 L_j(\alpha,M_E(\cdot+iy))=0\quad(1\le j\le 2k,\ |y|\le h).
\]
Uniform subadditivity in both directions on $y=\pm h$ and the maximum principle give
\[
 \|M_E^{(j)}\|_h=\max_{y=\pm h}\|M_E^{(j)}(\cdot+iy)\|_0
 \le C_\epsilon e^{\epsilon|j|},\qquad j\in\Z,\quad\epsilon>0.
\]
Taking row zero after $j$ shifts gives
\[
 \|e_j^*Z_E\|_h
 =\|e_0^*Z_E(\cdot+j\alpha)M_E^{(j)}\|_h
 \lesssim_\epsilon e^{\epsilon|j|}.
\]
For $\epsilon<\varrho$ this gives holomorphy into $X_\varrho$.
Since $Z_E$ has rank $2k$ on $\T$, continuity and local constancy
of $\rank\mathcal P$ give, on a smaller strip,
\[
 \ran Z_E(x)=\ker_{X_\varrho}\LL_{x,E}
 =\{u:\LL_{x,E}u=0,\ |u_j|=O_\epsilon(e^{\epsilon|j|})\ \forall\epsilon>0\}.
\]
Indeed, every solution of subexponential growth belongs to $X_\varrho$.

We extend the frame in $z$ so as to keep the current form fixed. Solve
\[
 \partial_z Z_z=\mathcal R Z_z,\qquad Z_z|_{z=E}=Z_E .
\]
By \eqref{eq:K1}, the periodic holomorphic solution satisfies
\[
 \partial_z(\LL Z_z)=(\LL\mathcal R-I)Z_z=0,\qquad
 \mathcal P\partial_z Z_z=\mathcal P\mathcal R Z_z=0 .
\]
Thus $\LL Z_z=0$ and $\mathcal P Z_z=Z_z$. By $\mathcal P^*J=J\mathcal P$,
\[
 Z_z^*J\partial_z Z_z=Z_z^*J\mathcal P\partial_z Z_z=0 .
\]
Adding the reflected adjoint gives $\partial_z H=0$.
Shrinking the strip and disk, $H$ remains invertible and
$\rank Z_z=2k=\rank\mathcal P$. Thus
\[
 Z_z^\sharp Z_z=I,\qquad Z_z^\sharp\mathcal P=Z_z^\sharp,
 \qquad \mathcal P=Z_z Z_z^\sharp .
\]
Since $S\LL=\LL_+S$, we have $SZ_z=Z_{z,+}M_z$ with
$M_z=Z_{z,+}^\sharp SZ_z$. By the current identity and $\LL^*=\LL$,
\[
 M_z^*H_+M_z-H
 =Z_z^*(S^*JS-J)Z_z=-iZ_z^*[\LL,e_0e_0^*]Z_z=0 .\qedhere
\]
\end{proof}

\subsection{Duality at a fixed energy}\label{sub:duality}

Let $\wh f=u$ be polynomially bounded and $d=e^{2\pi i(\theta+iy)}$,
$2\pi|y|\le\varrho/2$. The solution of $Sp=dp_+$ with $p_0=f$ is
\[
 p=\Bh_d f,\qquad p_j(x)=d^jf(x+j\alpha),\qquad
 \wh p_j(m)=(de^{2\pi im\alpha})^j u_m .
\]
This defines an $X_\varrho$-valued distribution, since
\[
 \|\wh p(m)\|_{X_\varrho}^2=|u_m|^2\sum_j e^{-2\varrho|j|}|d|^{2j}
 \asymp_\varrho |u_m|^2.
\]
Row zero gives
\[
 \big((\LL_{x,z}p)_0\big)^\wedge(m)
 =u_{m+1}+u_{m-1}+
 \Big(\sum_l\wh v_l(de^{2\pi im\alpha})^l-z\Big)u_m .
\]
Summing the Fourier series of $v$ and using $S\LL p=d(\LL p)_+$, we obtain
\[
 \LL_{x,z}p=\Bh_d r,\qquad \wh r=(H_{\theta+iy}-z)u .
\]

For $d=e^{2\pi i\theta}$ this gives the Aubry correspondence \cite{WYZ,LWYZ}
between polynomially bounded solutions $u$ and distributional solutions $b$,
\[
 H_\theta u=Eu\quad\longleftrightarrow\quad M_E b=db_+,\qquad
 b=Z_E^\sharp\Bh_d f,\quad u=\wh{(Z_E b)_0}.
\]
Indeed, $\LL_{x,E}p=0$ gives $p=\mathcal Pp=Z_E b$, hence
\[
 M_E b=Z_{E,+}^\sharp Sp=dZ_{E,+}^\sharp p_+=db_+ .
\]
Conversely, $M_E b=db_+$ gives $Sp=dp_+$ for $p=Z_E b$.
Thus $p=\Bh_d p_0$ and $\LL_{x,E}p=0$, proving that the maps are inverse.
By the bound on $\wh p(m)$ and analyticity of $Z_E,Z_E^\sharp$,
\[
 u\text{ decays exponentially}
 \ \Longleftrightarrow\ p\text{ is analytic}
 \ \Longleftrightarrow\ b\text{ is analytic}.
\]

\goodbreak
\begin{proof}[\proofname\ of Lemma~\ref{lem:orbits}]
Under (i) the lifts $b_j$ of the eigenfunctions $u_j$ give an
analytic $F=(b_j)_j$ with $M_E F=F_+D_*$.
If $F(x)c=0$, $x\in\T$, then
\[
 0=(Z_E(x)F(x)c)_l
   =\sum_{j,m}c_ju_j(m)e^{2\pi imx}e^{2\pi il(\theta_j+m\alpha)} .
\]
By exponential decay these are the Fourier coefficients at $-l$ of a finite
measure. The points $\theta_j+m\alpha$ are distinct.
Fourier uniqueness gives $c_ju_j(m)=0$ for all $j,m$, hence $c=0$.

Under (ii) put $b=Fg$. Then $D_*g=dg_+$, so
\[
 (e^{2\pi i\theta_j}-de^{2\pi in\alpha})\wh g_j(n)=0
                  \qquad(1\le j\le 2k,\ n\in\Z).
\]
Nonzero solutions exist precisely for $\theta=\theta_j-n\alpha\pmod1$.
Each has just one Fourier mode in one coordinate. Apply duality.
\end{proof}

\subsection{Approximate solutions}\label{sub:lift}

Keep $d=e^{2\pi i(\theta+iy)}$ with $2\pi|y|\le\varrho/2$.

\begin{lemma}\label{lem:scalar}
Let $\psi$ be an $X_\varrho$-valued distribution with
$\LL_{x,z}\psi=0$. Put $w=\wh\psi_0$. Then for every $m\in\Z$,
\begin{equation}\label{eq:6}
 \|(\psi-\Bh_d\psi_0)^\wedge(m)\|_{X_\varrho}
 +|((H_{\theta+iy}-z)w)_m|
 \lesssim\|(S\psi-d\psi_+)^\wedge(m)\|_{X_\varrho}.
\end{equation}
\end{lemma}

\begin{proof}
At frequency $m$ write
\[
 \xi=de^{2\pi im\alpha},\qquad
 t=(S\psi-d\psi_+)^\wedge(m),\qquad a_j=\wh\psi_j(m)-\xi^jw_m .
\]
Iterate $a_{j+1}=\xi a_j+t_j$ from $a_0=0$ in both directions.
Since $|\xi|^{\pm1}\le e^{\varrho/2}$, we get
\[
 e^{-\varrho|j|}|a_j|\lesssim_\varrho
 \sum_l e^{-\varrho|j-l|/2}e^{-\varrho|l|}|t_l|.
\]
Young's inequality gives $\|a\|_{X_\varrho}\lesssim_\varrho\|t\|_{X_\varrho}$.
Since $\psi$ and $\Bh_d\psi_0$ agree in row zero, $\LL_{x,z}\psi=0$ gives
\[
 |((H_{\theta+iy}-z)w)_m|
   =\Big|\sum_j\wh v_j a_j\Big|\lesssim_\varrho\|a\|_{X_\varrho}.
 \qedhere
\]
\end{proof}

Conversely, project the lift of $u$ onto the center as in \cite{Li,FLZ},
\[
 \wh f=u,\qquad \wh r=(H_{\theta+iy}-z)u,\qquad
 p=\Bh_d f,\qquad b=Z_z^\sharp p.
\]
Since $\LL p=\Bh_d r$ and $Sp=dp_+$, \eqref{eq:K1} and $SZ_z=Z_{z,+}M_z$ give
\begin{equation}\label{eq:lift}
 p-Z_z b=\mathcal R\Bh_d r,\qquad
 M_z b-d b_+=Z_{z,+}^\sharp S(Z_z b-p).
\end{equation}
For $u\in\ell^2$, Parseval's identity in \eqref{eq:lift} gives
\begin{equation}\label{eq:lift2}
 \|p\|_{L^2}+\|b\|_{L^2}\lesssim_E\|u\|_2,\qquad
 \|p-Z_z b\|_{L^2}+\|M_z b-d b_+\|_{L^2}
 \lesssim_E\|(H_{\theta+iy}-z)u\|_2 .
\end{equation}
For $d,d'$ in the same annulus, factoring $d^j-(d')^j$ for either sign of $j$ gives
\[
 \|(\Bh_d f-\Bh_{d'} f)^\wedge(m)\|_{X_\varrho}
 \lesssim_\varrho |u_m|\,|d-d'|\Big(\sum_j j^2 e^{-\varrho|j|}\Big)^{1/2}
 \lesssim_\varrho |d-d'|\,|u_m| .
\]
By Parseval, $u\mapsto(p,b)$ is Lipschitz in $d$ as an operator
$\ell^2\to L^2(\T,X_\varrho\oplus\C^{2k})$.

\section{An approximate basis and absolute continuity}\label{sec:real}

Assume $\beta(\alpha)=0$. Fix $E\in\Sigma_k$ as in Lemma~\ref{lem:currents}
and $q$ from Corollary~\ref{cor:tolerances}.
Using the center projection \cite{GJY,GJYR}, we construct a
basis of $2k$ approximate solutions of
\[
                         M_E b=db_+,\qquad |d|=1.
\]

\subsection{The current on the center}

For $\vartheta_i\in\T$ take unit vectors $u_i$ with
\[
 \operatorname{supp}u_i\subset[-CR,CR],\qquad
 \wh r_i=(H_{\vartheta_i}-E)u_i,\qquad \|\wh r_i\|_2\le e^{-cR}.
\]
For $\wh f_i=u_i$ and $d_i=e^{2\pi i\vartheta_i}$, put
\[
 p_i=\Bh_{d_i}f_i,\quad b_i=Z_E^\sharp p_i,\quad
 h_i=\tfrac1{2\pi}\langle u_i,H'_{\vartheta_i}u_i\rangle,\quad
 a_{ij}=p_i^*Jp_j .
\]
Write $O_\W$ for errors in the norm $\|\cdot\|_\W$.

\begin{lemma}\label{lem:lift}
We have $\|p_i\|_\W+\|b_i\|_\W\lesssim_E\sqrt R$, $|h_i|\ge R^{-C}$ and
\[
 \|p_i-Z_E b_i\|_\W+\|M_E b_i-d_i b_{i,+}\|_\W+
 \|b_i^*Hb_i-h_i\|_\W\le e^{-cR+o_E(R)}.
\]
The Fourier coefficients of the pairings satisfy, for every $n\in\Z$,
\begin{equation}\label{eq:mixed}
 |e^{2\pi i(\vartheta_j+n\alpha-\vartheta_i)}-1|\,|\wh a_{ij}(n)|\le2e^{-cR}.
\end{equation}
\end{lemma}

\begin{proof}
Take $l=\lfloor CR\rfloor+1$, $N=2l+1$. Since $u_i(\pm l)=0$,
\eqref{eq:current} on $[-l,l]$ gives
\[
 \|(A_N(\vartheta_i-l\alpha)-E)u_i\|_2=\|\wh r_i\|_2\le e^{-cR}\le N^{-4q},
 \qquad 2\pi|h_i|>N^{-q}.
\]
By Cauchy--Schwarz on $[-l,l]$ and \eqref{eq:lift},
\[
 \begin{aligned}
 \|p_i\|_\W+\|b_i\|_\W&\lesssim_E\|f_i\|_\W\le\sqrt N,\\
 \|p_i-Z_Eb_i\|_\W+\|M_Eb_i-d_ib_{i,+}\|_\W
 &\lesssim_E\|r_i\|_\W\le\sqrt N\,e^{-cR}.
 \end{aligned}
\]

By $Sp_j=d_jp_{j,+}$, $(\LL p_j)_0=r_j$ and the current identity,
\[
 \bar d_i d_j a_{ij,+}-a_{ij}
 =p_i^*(S^*JS-J)p_j=i(\bar f_i r_j-\bar r_i f_j).
\]
Taking Fourier coefficients gives \eqref{eq:mixed}, since
\[
 \|\bar f_i r_j-\bar r_i f_j\|_{L^1}
 \le\|\wh r_j\|_2+\|\wh r_i\|_2\le2e^{-cR}.
\]
By $J=i[\LL,\chi]$ and $\sum_j(\chi_{j+l}-\chi_j)=l$,
\[
 \wh a_{ii}(0)
  =i\sum_m|u_i(m)|^2\sum_l l\wh v_l e^{2\pi il(\vartheta_i+m\alpha)}
  =h_i .
\]
Since $\deg a_{ii}\le2CR$, \eqref{eq:mixed} and Lemma~\ref{lem:sine} give
\[
 \|a_{ii}-h_i\|_\W
 \le\sum_{0<|n|\le2CR}\frac{2e^{-cR}}{|e^{2\pi in\alpha}-1|}
 \le e^{-cR+o(R)} .
\]
Finally, $Z_E^*J(p_i-Z_E b_i)=0$ gives
\[
 a_{ij}-b_i^*Hb_j=(p_i-Z_E b_i)^*J(p_j-Z_E b_j)=O_\W(Re^{-2cR}).\qedhere
\]
\end{proof}

\subsection{Completing a basis}\label{sec:quot}

\begin{proposition}\label{prop:real}
For all large $R$ there are $2k$ pairs $(\vartheta_i,u_i)$ as above
such that for $B_R=(b_1,\ldots,b_{2k})$, $D_R=\diag(d_i)$,
$D_h=\diag(h_i)$,
\[
 \|M_E B_R-B_{R,+}D_R\|_\W+\|B_R^*HB_R-D_h\|_\W\le e^{-cR},\qquad
 \min_i|h_i|\ge R^{-C}.
\]
There are $k$ currents of each sign. For some fixed $h>0$ we have
\[
 \|B_R^{\pm1}\|_\W\le R^C,\qquad \|B_R^{\pm1}\|_h\le e^{CR},\qquad
 \|B_{R,+}^{-1}M_E B_R-D_R\|_h\le e^{-cR}.
\]
For fixed $c,C>0$ and all large $R$, any $r<2k$ pairs $(\vartheta_i,u_i)$
with $\|u_i\|_2=1$, the same support and residual bounds and
$\|b_i^*Hb_j-h_i\delta_{ij}\|_\W\le e^{-cR}$ for $i,j\le r$
extend to such a basis, with new constants and strip width
uniform in these pairs.
\end{proposition}

\begin{proof}
Given $0\le r<2k$ columns, replace $R$ by $\lfloor R\rfloor$.
Take $A=c=1$ if $r=0$ and $A=\lfloor2C\rfloor+1$ otherwise, so
$\operatorname{supp}u_i\subset[-AR,AR]$ for $i\le r$. Put
\[
 B=(b_1,\ldots,b_r),\qquad \eta=\min\{c,L(E)\}/8.
\]

\emph{Compression of the shift.}
On the Banach space $\X$ of $\C^{2k}$-valued distributions with bounded
Fourier coefficients put
\[
 \|g\|_\X=\sup_m\|\wh g(m)\|,\qquad
 Tg=(M_Eg)(\cdot-\alpha).
\]
By convolution $\|Fg\|_\X\le\|F\|_\W\|g\|_\X$.
Thus Proposition~\ref{prop:center} gives for $n\in\Z$, $\epsilon>0$,
\[
 T^ng=(M_E^{(n)}g)(\cdot-n\alpha),\qquad
 \|T^n\|\le\|M_E^{(n)}\|_\W\lesssim_h\|M_E^{(n)}\|_h
 \lesssim_{E,\epsilon} e^{\epsilon|n|}.
\]

For $r>0$ the hypothesis on the pairings, Lemma~\ref{lem:lift}
and a Neumann series give
\[
 G=B^*HB=\diag(h_i)_{i\le r}+O_\W(e^{-cR}),\qquad
 \|G^{-1}\|_\W\le 2\max_{i\le r}|h_i|^{-1}\le R^C.
\]
Put $Q=I-BG^{-1}B^*H$ for $r>0$ and $Q=I$ for $r=0$. Then
\[
 Q^2=Q,\qquad \ran Q=\ker(B^*H),\qquad \rank Q(x)=2k-r>0.
\]
For unit $g\in\ran Q$, invariance of $H$ gives
\[
 (Tb_i)^*H(Tg)=(b_i^*Hg)(\cdot-\alpha)=0,\qquad i\le r.
\]
Thus by Lemma~\ref{lem:lift},
\[
 \|(I-Q)Tg\|_\X\le R^C\sum_{i\le r}\|d_i b_i-Tb_i\|_\W
 \le e^{-cR+o_E(R)} .
\]

The compression $QT|_{\ran Q}$ acts on a nonzero Banach space.
Choose $d$ on the boundary of its spectrum. Since $d$ is an approximate
eigenvalue, for some unit $g\in\ran Q$,
\[
 \|QTg-dg\|_\X\le e^{-cR},\qquad
 \|(T-d)g\|_\X\le e^{-cR+o_E(R)}.
\]
Summing the resolvent series in $T^{\pm n}$ gives, for each $\delta>0$,
\[
 \sup_{\left||z|-1\right|\ge\delta}\|(T-z)^{-1}\|<\infty,
 \qquad\text{hence}\qquad |d|=1+o_E(1).
\]
Write $d=e^{2\pi i(\theta+iy)}$, $\theta\in\T$, $y=o_E(1)$.
For $\psi=Z_Eg$ and $w=\wh\psi_0$ we have
\[
 \LL\psi=0,\qquad S\psi-d\psi_+=Z_{E,+}((T-d)g)_+.
\]
Since $2\pi|y|\le\varrho/2$ for large $R$, \eqref{eq:6} gives
\[
 \sup_m\|(\psi-\Bh_d\psi_0)^\wedge(m)\|_{X_\varrho}
       +\|(H_{\theta+iy}-E)w\|_\infty\le e^{-6\eta R}.
\]
Since $g=Z_E^\sharp\psi$ and $\|(\Bh_d\psi_0)^\wedge(m)\|_{X_\varrho}\asymp_E|w_m|$,
\[
 \|w\|_\infty\asymp_E\sup_m\|\wh\psi(m)\|_{X_\varrho}\asymp_E\|g\|_\X=1.
\]
Choose $l$ with $|w_l|\ge\|w\|_\infty/2$. The translation
\[
 (g,d,w)\longmapsto(e^{-2\pi ilx}g,e^{2\pi il\alpha}d,w(\cdot+l))
\]
replaces $\theta$ by $\theta+l\alpha$ and preserves $y$ and $B^*Hg=0$.
The bounds are unchanged and now $|w_0|\gtrsim_E1$.

\emph{Estimate of $|y|$.}
We choose the scale of the cuts according to $|y|$. Since $y=o_E(1)$,
\[
 s=\max\{j\in\mathbb N:j\le R,\ |y|\le e^{-\eta j}\}\longrightarrow\infty .
\]
Lemma~\ref{lem:cuts} at $\theta+iy$ gives $a_-<0<a_+$ with $s\le|a_\pm|\le C(A)s$ and
\[
 \max_{|m-a_\pm|\le As+1}|w_m|
 \le e^{o_E(s)}(e^{-2AsL(E)}+e^{-6\eta R})\le e^{-4\eta s}.
\]
For $I=[a_-,a_+]\cap\Z$ put
\[
 a=\|w|_I\|_2,\qquad 1\lesssim_E |w_0|\le a\lesssim_E\sqrt s,\qquad
 u=a^{-1}\mathbf1_Iw .
\]
The four boundary terms give
\[
 \|(H_{\theta+iy}-E)u\|_2
 \le a^{-1}\big(\sqrt{\#I}\,e^{-6\eta R}+4e^{-4\eta s}\big)
 \lesssim_E e^{-4\eta s}.
\]
At the real phase, for $N=\#I+2\asymp_E s$,
\[
 \|(H_\theta-E)u\|_2\lesssim_E e^{-4\eta s}+|y|\lesssim_E e^{-\eta s}=o(N^{-4q}).
\]
Thus \eqref{eq:current} on $[a_--1,a_++1]$ gives
\[
 |\langle u,H'_\theta u\rangle|>N^{-q}\gtrsim_E s^{-q}.
\]
Since $\Im v(x+iy)=yv'(x)+O(|y|^3)$ for real $x$,
\[
 |y|s^{-q}\lesssim_E |y\langle u,H'_\theta u\rangle|
 \le|\Im\langle u,(H_{\theta+iy}-E)u\rangle|+O(|y|^3)
 \lesssim_E e^{-4\eta s}+|y|^3 .
\]
Absorb the cubic term since $s^q|y|^2\le s^qe^{-2\eta s}=o(1)$. Thus
\[
 |y|\le C_Es^qe^{-4\eta s}<e^{-3\eta s}\le e^{-\eta(s+1)} .
\]
By maximality $s=R$, so
\[
 |y|\le e^{-3\eta R},\qquad
 \|(H_\theta-E)u\|_2\le e^{-2\eta R}.
\]

\emph{Estimate of the pairings.}
Take $(\vartheta_{r+1},u_{r+1})=(\theta,u)$. For the Fourier projection
$\Pi_I$, \eqref{eq:6} and the bound after \eqref{eq:lift2} give
\[
 a p_{r+1}=\Pi_I\Bh_{e^{2\pi i\theta}}\psi_0,\qquad
 \|a p_{r+1}-\Pi_I\psi\|_\W
 \lesssim_E R(e^{-6\eta R}+|y|)\le e^{-2\eta R}.
\]
Since $p_i^*J\psi=b_i^*Hg=0$ for $i\le r$, Lemma~\ref{lem:lift} gives
\[
 a b_i^*H b_{r+1}=p_i^*J(aZ_Eb_{r+1})
 =[p_i^*J,\Pi_I]\psi+O_\W(e^{-2\eta R+o_E(R)}).
\]
In the commutator $\wh p_i(l)^*J\wh\psi(m)$ has factor
$\mathbf1_I(m)-\mathbf1_I(m-l)$. Since $|l|\le AR$, only
$|m-a_\pm|\le AR$ contribute. There \eqref{eq:6} gives
\[
 \|\wh\psi(m)\|_{X_\varrho}\lesssim_E |w_m|+e^{-6\eta R}
 \lesssim_E e^{-4\eta R}.
\]
Hence
\[
 \|[p_i^*J,\Pi_I]\psi\|_\W
 \lesssim_E \|p_i\|_\W\sum_{\pm}\sum_{|m-a_\pm|\le AR}\|\wh\psi(m)\|_{X_\varrho}
 \lesssim_E R^{3/2}e^{-4\eta R}.
\]
Use $a\gtrsim_E1$ and Lemma~\ref{lem:lift} on the diagonal to obtain
\[
 \max_{i\le r+1}\|b_i^*Hb_{r+1}-h_i\delta_{i,r+1}\|_\W\le e^{-\eta R}.
\]

\emph{Estimates on a strip.}
At most $2k$ iterations of $(C,c)\mapsto(\max\{A,C(A)\},\eta)$ give
\[
 G=B_R^*HB_R=D_h+O_\W(e^{-cR}),\qquad
 F=M_E B_R-B_{R,+}D_R=O_\W(e^{-cR}).
\]
Since $\min_i|h_i|\ge R^{-C}$, a Neumann series gives
\[
 \|G^{-1}\|_\W\le2\|D_h^{-1}\|\le R^C,\qquad
 B_R^{-1}=G^{-1}B_R^*H,\qquad\|B_R^{\pm1}\|_\W\le R^C .
\]
By invertibility along $(1-t)G+tD_h$, $0\le t\le1$, and Sylvester's law,
\[
 \operatorname{sig}D_h=\operatorname{sig}G=\operatorname{sig}H=(k,k)\qquad(x\in\T).
\]
As $b_i=Z_E^\sharp p_i$ with $\deg p_i=O(R)$, on a fixed strip
\[
 \|B_R\|_{h_0}+\|G-D_h\|_{h_0}+\|F\|_{h_0}\le e^{CR}.
\]
The three-lines theorem gives, for some fixed $0<h<h_0$,
\[
 \|B_R\|_h\le e^{cR/8},\qquad
 \|G-D_h\|_h+\|F\|_h\le e^{-cR/2}.
\]
Hence $\|G^{-1}\|_h\le2\|D_h^{-1}\|$ and $\|B_R^{-1}\|_h\le e^{cR/4}$, giving
\[
 \|B_{R,+}^{-1}M_EB_R-D_R\|_h=\|B_{R,+}^{-1}F\|_h\le e^{-cR/4}.\qedhere
\]
\end{proof}

\subsection{Matching phases and currents}\label{sec:hom}

We match successive bases without assuming separation at either scale.

\begin{lemma}\label{lem:phases}
At dyadic scales $R$ we can order the columns of
Proposition~\ref{prop:real} so that
\begin{align}
 \vartheta_j(R)&=\theta_j+l_j(R)\alpha+O(e^{-cR})\pmod1,
       &&l_j(R)\in\Z,\quad |l_j(R)|\le C_0R ,\label{eq:P2}\\
 h_j(R)^{-1}&=\nu_j+O(e^{-cR}), &&\nu_j\ne0 .\label{eq:S1}
\end{align}
The $\theta_j\in\T$ and $\nu_j\in\R$ are independent of $R$,
with $k$ velocities of each sign.
\end{lemma}

\begin{proof}
By Lemma~\ref{lem:lift} and $Z_E^*J(p_i-Z_Eb_i)=0$,
\[
 A=(p_i(R)^*Jp_j(2R))_{ij}=B_R^*HB_{2R}+O_\W(e^{-cR}),
 \qquad\|A\|_\W\lesssim_E R.
\]
By Proposition~\ref{prop:real} and a Neumann series, $\|A(0)^{-1}\|\le R^C$.
Since $\deg A\le CR$, expanding the determinant gives
\[
 R^{-C}\le|\det A(0)|\le (2k)!(2CR+1)^{2k}
 \max_{\sigma,\,|n_j|\le CR}\prod_{j=1}^{2k}|\wh A_{j,\sigma(j)}(n_j)|.
\]
Reorder the columns at $2R$ by a maximizing $\sigma$.
Each factor is $O_E(R)$, so for the maximizing $n_j$ we get by \eqref{eq:mixed}
\[
 |\wh A_{jj}(n_j)|\ge R^{-C},\qquad
 \|\vartheta_j(R)-\vartheta_j(2R)-n_j\alpha\|_\T
 \le e^{-c'R}.
\]

In $\wh A_{jj}(n_j)$ the mode $m$ at scale $R$ pairs with $m+n_j$
at scale $2R$. Put $\theta=\vartheta_j(R)$ and $w=u_j(2R)(\cdot+n_j)$.
By translation and Lipschitz continuity of $v,v'$,
\[
 \|(H_\theta-E)w\|_2\lesssim_E e^{-c'R},\qquad
 2\pi h_j(2R)=\langle w,H'_\theta w\rangle+O_E(e^{-c'R}).
\]
Fix $C'\in\mathbb N$ with both supports in $(-C'R,C'R)$.
For $N=2C'R+1$ choose $\lambda_l$ nearest $E$ at $\theta-C'R\alpha$.
Applying \eqref{eq:current} to both vectors gives
\[
 \max_{z\in\{u_j(R),w\}}
 |\langle z,H'_\theta z\rangle-\lambda_l'(\theta-C'R\alpha)|
 \lesssim_E R^C e^{-c'R}.
\]
By the current lower bound in Proposition~\ref{prop:real},
\[
 |h_j(R)^{-1}-h_j(2R)^{-1}|
 =\frac{|h_j(R)-h_j(2R)|}{|h_j(R)h_j(2R)|}
 \lesssim_E R^C e^{-c'R}\le e^{-cR}.
\]

Starting with $l_j(R_0)=0$, the recursion $l_j(2R)=l_j(R)-n_j$ gives
\[
 |l_j(R)|\le C_0 R,\qquad
 \|(\vartheta_j(2R)-l_j(2R)\alpha)
    -(\vartheta_j(R)-l_j(R)\alpha)\|_\T\le e^{-cR}.
\]
Dyadic summation gives \eqref{eq:P2} and \eqref{eq:S1}.
By the current formula and Proposition~\ref{prop:real},
\[
 |\nu_j|=\lim_R |h_j(R)|^{-1}\ge2\pi/\|v'\|_0,\qquad
 \#\{j:\nu_j>0\}=\#\{j:\nu_j<0\}=k.\qedhere
\]
\end{proof}

We call the $\nu_j$ angular velocities since $h^{-1}=d(2\pi\theta)/dE$
on a simple finite eigenvalue branch with nonzero current $h$.

We record a uniform $L^2$ bound for use here and in Section~\ref{sec:freeze}.
At dyadic scales, \eqref{eq:S1} and Proposition~\ref{prop:real} give
\[
 \min_i|h_i|\gtrsim_E 1,\qquad \|(B_R^*HB_R)^{-1}\|_\W\lesssim_E 1.
\]
By \eqref{eq:lift2} and $B_R^{-1}=(B_R^*HB_R)^{-1}B_R^*H$,
\[
 \|B_R\|_{L^2}+\|B_R^{-1}\|_{L^2}\lesssim_E1 .
\]

\subsection{Absolute continuity of the integrated density of states}\label{sec:ids}

\begin{proof}[\proofname\ of Theorem~\ref{thm:ac}]
Fix $E\in\Sigma_k$ as in Lemma~\ref{lem:currents} and $I=[E-h,E+h]$,
$0<h\ll1$. For $c$ below the exponents in Lemma~\ref{lem:lift}
and Proposition~\ref{prop:real}, take
\[
 R\in2^{\mathbb N},\qquad R\asymp_E\log(1/h),\qquad e^{-cR}\le h^2 .
\]
Normalize $P_\theta\delta_0$, $P_\theta=\mathbf1_I(H_\theta)$, to
obtain $u$, taking $u=0$ if $P_\theta\delta_0=0$. Then
\[
 u_0=\|P_\theta\delta_0\|_2,\qquad
 \|u\|_2\le1,\qquad \|(H_\theta-E)u\|_2\le h.
\]
Write the lift of $u$ in the basis $B_R$,
\[
 \wh f=u,\qquad d=e^{2\pi i\theta},\qquad b=Z_E^\sharp\Bh_d f=B_Rg .
\]
By Cauchy--Schwarz, \eqref{eq:lift2} and Proposition~\ref{prop:real},
\[
 \begin{aligned}
 \|g\|_{L^1}&\le\|B_R^{-1}\|_{L^2}\|b\|_{L^2}\lesssim_E1,\\
 \|D_Rg-dg_+\|_{L^1}&\le\|B_{R,+}^{-1}\|_{L^2}\|M_E b-db_+\|_{L^2}
              +h^2\|g\|_{L^1}\lesssim_E h .
 \end{aligned}
\]
Taking Fourier coefficients gives
\[
 |\wh g_i(n)|\lesssim_E
 \min\{1,h/\|\theta+n\alpha-\vartheta_i\|_\T\},\qquad h/0=+\infty .
\]
By \eqref{eq:lift2} and Lemma~\ref{lem:lift},
\[
 f=e_0^*Z_E B_Rg+O_{L^2}(h),\qquad e_0^*Z_E B_R=(f_i)_i+O_\W(h^2).
\]
Taking the mean and using $\|g\|_{L^1}\lesssim_E1$ gives
\[
 u_0=\sum_{i,|n|\le CR}u_i(-n)\wh g_i(n)+O_E(h).
\]

We keep only the nearest Fourier mode in each column.
For each $i$ choose $n_i$ minimizing
$\|\theta+n\alpha-\vartheta_i\|_\T$ over $|n|\le CR$.
For $n\ne n_i$ in this range, Lemma~\ref{lem:sine} gives
\[
 \|\theta+n\alpha-\vartheta_i\|_\T\ge\tfrac12\|(n-n_i)\alpha\|_\T\ge e^{-o(R)} .
\]
Since $R\asymp_E\log(1/h)$, these terms contribute at most
\[
 he^{o(R)}\sum_{i,|n|\le CR}|u_i(-n)|
 \lesssim_E\sqrt R\,he^{o(R)}=o(\sqrt h).
\]
Apply Cauchy--Schwarz to the $2k$ remaining terms, then enlarge the
nonnegative sum to all $|n|\le CR$. This gives
\[
 \|P_\theta\delta_0\|_2^2\lesssim_E h+
 \sum_{i,|n|\le CR}|u_i(-n)|^2
 \min\{1,h^2/\|\theta+n\alpha-\vartheta_i\|_\T^2\}.
\]
The left side is Borel by continuous approximation from above,
\[
 f_l(t)=\big(1+l\,\operatorname{dist}(t,I)\big)^{-1},\qquad
 \langle\delta_0,f_l(H_\theta)\delta_0\rangle
 \downarrow\|P_\theta\delta_0\|_2^2 .
\]
Each minimum has integral
\[
 \int_\T\min\{1,h^2/\|x\|_\T^2\}\dd x
 =2h+2h^2\int_h^{1/2}x^{-2}\dd x\le4h.
\]
Since the $u_i$ are fixed unit vectors, averaging gives
\[
 dN(I)=\int_\T\|P_\theta\delta_0\|_2^2\dd\theta
 \lesssim_E h+h\sum_{i,n}|u_i(-n)|^2=(1+2k)h .
\]

Together with $dN(\R)=1$ this gives, at each such $E$,
\[
 \sup_{0<h<1}\frac{N(E+h)-N(E-h)}h
 \le\sup_{0<h<1}\frac{dN([E-h,E+h])}h<\infty .
\]
For $m\in\mathbb N$ put
\[
 F_m=\{E\in\Sigma_+:dN([E-h,E+h])\le mh\text{ for all }0<h<1\}.
\]
By continuity from above, rational $h$ suffice.
Upper semicontinuity in $E$ then gives Borel measurability.
For an interval $J$ of length $0<h<1$ meeting $F_m$ at $E$,
\[
 dN(J)\le dN([E-h,E+h])\le mh.
\]
Covering null subsets of $F_m$ by such intervals gives $dN|_{F_m}\ll dE$.
By Lemma~\ref{lem:currents} and Corollary~\ref{cor:transfer},
\[
 \dimH\Big(\Sigma_+\setminus\bigcup_m F_m\Big)=
 dN\Big(\Sigma_+\setminus\bigcup_m F_m\Big)=0,\qquad
 dN|_{\Sigma_+}\ll dE.\qedhere
\]
\end{proof}

\section{Motion of the phases and reduction at a resonance}\label{sec:motion}

Assume $\beta(\alpha)=0$ and fix $E\in\Sigma_k$ as in
Section~\ref{sec:hom}. We first separate phases with different
velocities. To treat equal velocities we will need to vary the energy.

\subsection{Phases with different velocities}

\begin{lemma}\label{lem:distinct}
Let $q$ be as in Corollary~\ref{cor:tolerances}.
If $\nu_i\ne\nu_j$, then \eqref{eq:NR} holds for this pair
for every $b_E>4q$.
\end{lemma}

\begin{proof}
Suppose for some $b_E>4q$ and arbitrarily large dyadic $R$,
\[
 \|\theta_i-\theta_j-n\alpha\|_\T<R^{-b_E}
 \qquad\text{for some }n\in\Z,\quad |n|\le R .
\]
Put $l=n+l_i(R)-l_j(R)$ and $u=u_j(\cdot+l)$. By \eqref{eq:P2},
\[
 |l|\lesssim R,\qquad \|\vartheta_i-\vartheta_j-l\alpha\|_\T\lesssim R^{-b_E}.
\]
Translation, Proposition~\ref{prop:real} and Lipschitz continuity of $v,v'$ give
\[
 \|(H_{\vartheta_i}-E)u\|_2+
 |\langle u,H'_{\vartheta_i}u\rangle-2\pi h_j|\lesssim R^{-b_E}.
\]
On $[a,a+N-1]$ strictly enclosing both supports, $N\asymp R$,
apply \eqref{eq:current} with one nearest eigenvalue at $\vartheta_i+a\alpha$.
Since $R^{-b_E}=o(N^{-4q})$, this contradicts \eqref{eq:S1},
\[
 |h_i-h_j|\lesssim N^q R^{-b_E}\to0,\qquad
 h_i-h_j\to\nu_i^{-1}-\nu_j^{-1}\ne0 .
\]
Thus for large $R_0$ the first dyadic $R\ge\max\{R_0,|n|\}$ gives
\[
 \|\theta_i-\theta_j-n\alpha\|_\T\ge R^{-b_E}
 \ge (2R_0)^{-b_E}(1+|n|)^{-b_E}.\qedhere
\]
\end{proof}

\subsection{Continuation in energy}

From now through the proof of Theorem~\ref{thm:phase}, assume
$\alpha$ is Diophantine and take $R$ dyadic.

Lemma~\ref{lem:phases} gives the limiting phases $\theta_i$ only at $E$.
At scale $R$ we can move all $\vartheta_i(R)$ by exponentially small
amounts to roots of one determinant. We continue these roots in energy.

Order the negative currents first and set $J_0=\diag(-I_k,I_k)$.
The adjoint includes reflection in $x,w$ as in Section~\ref{sec:center}.
We use $|\cdot|_h$ of Section~\ref{sec:prelim}.

\begin{lemma}\label{lem:first}
For some $A_0>10$ and all large $R$ there are holomorphic
phases $\phi_i(w)$ and a holomorphic basis $B(w,x)$ on
$|w|\le r=R^{-A_0}$, $|\Im x|\le1/R$.
The phases are real for real $w$. We have $B^*HB=J_0$,
$|B^{\pm1}|_{1/R}\lesssim_E\sqrt R$ and
\begin{align}
 B_+^{-1}M_{E+w}B&=D(w)+O(e^{-cR})\quad\text{in }|\cdot|_{1/R},
 \qquad D(w)=\diag(e^{2\pi i\phi_i(w)}),\label{eq:branchbasis}\\
 \phi_i(0)&=\vartheta_i(R)+O(e^{-cR}),\qquad 2\pi\phi_i'(w)=\nu_i+o(1),
 \label{eq:P3}\\
 \phi_i'(w)-\phi_j'(w)&=O(e^{-cR})\qquad(\nu_i=\nu_j).\label{eq:G7}
\end{align}
\end{lemma}

\begin{proof}
\emph{The phases.}
Take $A_0=4b+4$ with $b$ from Lemma~\ref{lem:currents}.
For $C$ in Lemma~\ref{lem:cuts} with $A=1$, choose $s\in\mathbb N$ and odd $N$ with
\[
 s\asymp N\asymp R,\qquad \bigcup_i\operatorname{supp}u_i\subset(-s,s),
 \qquad Cs+1\le(N-1)/2 .
\]
Replace $x$ by $x-(N-1)\alpha/2$ in $\wt A_N,\lambda_j,P_j$.
For $\theta=\vartheta_i(R)$ choose $\lambda_j(\theta)$ nearest $E$.
Since $u_i$ vanishes at both ends, Proposition~\ref{prop:real} gives
\[
 w_i:=\lambda_j(\theta)-E,\qquad
 |w_i|\le\|(\wt A_N(\theta)-E)u_i\|_2
 \le\|(H_\theta-E)u_i\|_2+Ce^{-cN^2}\le e^{-cR}.
\]
By Lemma~\ref{lem:currents}(1) we have a simple holomorphic root
\[
 \det(E+w-\wt A_N(\phi_i(w)))=0,\qquad
 \phi_i(w_i)=\theta,\qquad |w|<2N^{-b}.
\]
Uniqueness and $\wt A_N(\bar x)^*=\wt A_N(x)$ give reality on the real axis.
Integrating the derivative bound gives
\[
 |\phi_i(w)-\theta|\le N^{2b}|w-w_i|=o(N^{-b})\qquad(|w|\le r).
\]
By simplicity in Lemma~\ref{lem:currents}(2), $\lambda_j(\phi_i(w))=E+w$ on this disk.
Differentiation at $w_i$ and \eqref{eq:current}, \eqref{eq:S1} give
\[
 2\pi\phi_i'(w_i)=2\pi/\lambda_j'(\theta)
 =h_i^{-1}+O(e^{-cR})=\nu_i+O(e^{-cR}).
\]
Thus \eqref{eq:P3} follows by Cauchy's estimate
\[
 \sup_{|w|\le N^{-b}}|\phi_i''(w)|\lesssim N^{3b},\qquad
 2\pi\phi_i'(w)=\nu_i+O(e^{-cR}+N^{3b}|w|)\quad(|w|\le r).
\]
Since the roots come from one determinant, Lemma~\ref{lem:currents}(1)
also controls differences of derivatives. For $\nu_i=\nu_l$,
Gronwall along $[0,w]$ gives \eqref{eq:G7},
\[
 |(\phi_i'-\phi_l')(w)|\le e^{N^{2b}|w|}|(\phi_i'-\phi_l')(0)|\le e^{-cR}.
\]

\emph{The vectors.}
The nearest eigenvalue determines the phase, but $P_j(\theta)u_i$
may vanish. We therefore continue every spectral component,
\[
 \theta'=\phi_i(w),\qquad u_{il}=P_l(\theta)u_i,\qquad
 \wt u_i(w)=\sum_l P_l(\theta')u_{il}.
\]
For $f=\lambda_l-\lambda_j$ or an entry of $P_l$, Gronwall and Lemma~\ref{lem:currents}(2) give
\[
 |f(\theta')-f(\theta)|\le\delta|f(\theta)|,\qquad
 \delta=2N^{2b}|\theta'-\theta|\lesssim N^{4b}r=O(R^{-4}).
\]
Since $P_l(\theta)=ee^*$ with $\|e\|_2=1$ and $u_{il}\in\C e$, we have at each site
\[
 |(P_l(\theta')u_{il}-u_{il})_p|
 \le\delta\sum_n|P_l(\theta)_{pn}(u_{il})_n|=\delta|(u_{il})_p|.
\]
By orthogonality at $\theta$,
\[
 |\lambda_l(\theta)-E|\|u_{il}\|_2
 =\|P_l(\theta)(\wt A_N(\theta)-E)u_i\|_2\le e^{-cR}.
\]
Using the relative bounds for both projections and gaps gives
\[
 \begin{aligned}
 \|(\wt A_N(\theta')-E-w)\wt u_i(w)\|_2
 &\le4\sum_l|\lambda_l(\theta)-\lambda_j(\theta)|\|u_{il}\|_2\\
 &\le8\sum_l|\lambda_l(\theta)-E|\|u_{il}\|_2\le8N e^{-cR},
 \end{aligned}
\]
since $\lambda_j(\theta')=E+w$ and $\lambda_j(\theta)$ is nearest $E$.

Extend $u_{il}$ by zero. Away from the endpoints we have
\[
 \max_{|p|\le Cs}|((H_\theta-E)u_{il})_p|
 \le|\lambda_l(\theta)-E|\|u_{il}\|_2+Ce^{-cN^2}\le e^{-c'R}.
\]
Apply Lemma~\ref{lem:cuts} at $\theta$ to all $u_{il}$ with $i$ fixed.
For $|p-a_\pm|\le1$ the sitewise estimate gives
\[
 |(\wt u_i(w))_p|\le2\sum_l|(u_{il})_p|
 \le2N e^{o(s)}(e^{-2sL(E)}+e^{-c'R})\le e^{-cR}.
\]
The cuts are independent of $w$ and enclose $\operatorname{supp}u_i$.
Thus $u_i(w)=\mathbf1_{[a_-,a_+]}\wt u_i(w)$ is holomorphic with
\[
 \|u_i(w)-u_i\|_2\le\delta\sum_l\|u_{il}\|_2\le\sqrt N\,\delta.
\]
Adding the four boundary terms and the Fourier tail gives
\[
 \|(H_{\theta'}-E-w)u_i(w)\|_2
 \le (8N+4)e^{-cR}+Ce^{-cN^2}\le e^{-c'R}.
\]

\emph{Normalization.}
For $\wh f_i(w)=u_i(w)$ and $d=e^{2\pi i\theta'}$ put
\[
 U_i=|h_i|^{-1/2}Z_{E+w}^\sharp\Bh_d f_i(w).
\]
For $\wh f=u_i(w)$ or its residual, $|\Im\theta'|=o(1)$ and Cauchy--Schwarz give
\[
 \sum_n e^{2\pi |n|/R}\|(\Bh_d f)^\wedge(n)\|_{X_\varrho}
 \lesssim_E \sum_{|n|\le Cs+1}e^{2\pi |n|/R}|\wh f(n)|
 \lesssim_E\sqrt R\,\|\wh f\|_2 .
\]
By \eqref{eq:S1}, $|h_i|\gtrsim_E1$. On a fixed strip,
$Z_{E+w}^\sharp-Z_E^\sharp=O_E(|w|)$. Cauchy's estimate gives the same
bound for the sum of the Fourier coefficient norms with weights $e^{2\pi|n|/R}$.
Thus \eqref{eq:lift} and the bound after \eqref{eq:lift2} give
\[
 \begin{aligned}
 |M_{E+w}U-U_+D|_{1/R}&\le e^{-cR},\\
 \left|U_i-\frac{b_i}{\sqrt{|h_i|}}\right|_{1/R}
 &\lesssim_E\sqrt R\big(\sqrt N\,\delta+|\theta'-\theta|+|w|\big)
 \lesssim_E R^{-3}.
 \end{aligned}
\]
The proof of Proposition~\ref{prop:real} gives $\|B_R^*HB_R-D_h\|_h\le e^{-cR}$
for fixed $h>0$, hence the same bound in $|\cdot|_{1/R}$ by Fourier decay.
Since $|U|_{1/R}\lesssim_E\sqrt R$, we get
\[
 G=J_0U^*HU,\qquad |G-I|_{1/R}\lesssim_E e^{-cR}+\sqrt R\,R^{-3}=o(1).
\]
By invariance of $H$ and $D^*=D^{-1}$,
\[
 G=J_0(M_{E+w}U)^*H_+(M_{E+w}U)=D^{-1}G_+D+O(e^{-cR}),
 \qquad G^*J_0=J_0G.
\]
The real binomial series for $V=G^{-1/2}$ is Lipschitz near $I$, hence
\[
 V=I+o(1),\qquad D^{-1}V_+D=V+O(e^{-cR}),\qquad V^*J_0=J_0V .
\]
Thus $B=UV$ satisfies
\[
 B^*HB=J_0VGV=J_0,\qquad M_{E+w}B=B_+D+O(e^{-cR}).
\]
Now $B^{-1}=J_0B^*H$ gives $|B^{\pm1}|_{1/R}\lesssim_E\sqrt R$ and \eqref{eq:branchbasis}.
\end{proof}

\subsection{The resonant components}\label{sec:reductions}

Multiplying column $i$ by $e^{2\pi in_i x}$ makes mode $n_i-n_l$
in entry $(i,l)$ constant. We seek shifts of size $O(m)$ that do
this for every resonant mode up to $mR^2$.

For real $|w_0|\le r/8$ and an integer $M>(A_0+1)\tau$, set
\begin{equation}\label{eq:scales}
 K_j=2R^{M+2j},\qquad \sigma_j=(M+4k)\tau+2+2j,\qquad 0\le j\le2k .
\end{equation}
For fixed $E,M$ the estimates are uniform in $w_0$ and in the admissible components and shifts.

\begin{lemma}\label{lem:selection}
For $0\le j<2k$ put $m=K_j$, $K=K_{j+1}=mR^2$ and
$\sigma=\sigma_{2k-j-1}$. For some such $j$ we can partition
$\{1,\ldots,2k\}$ into components $F$ and choose integers
$|n_i|\le(2k-1)m$ such that for $|n|\le K$,
\[
 \|\phi_i(w_0)-\phi_l(w_0)-n\alpha\|_\T
 \begin{cases}
 \le 2kR^{-\sigma-2}&\text{if }i,l\in F,\ n=n_i-n_l,\\
 \ge R^{-\sigma}&\text{otherwise}.
 \end{cases}
\]
\end{lemma}

\begin{proof}
As in \cite{GYZ}, at level $0\le j\le2k$ join $l$ to $i$ with label $n$ if
\[
 |n|\le K_j,\qquad
 \|\phi_i(w_0)-\phi_l(w_0)-n\alpha\|_\T<R^{-\sigma_{2k-j}}.
\]
Edges persist and there are at most $2k-1$ mergers. Thus for some $j$
the components at levels $j,j+1$ coincide.

In each component take a rooted spanning tree at level $j$.
Let $n_i$ be the signed sum of labels from the root to $i$.
The path from $l$ to $i$ gives
\[
 |n_i-n_l|\le(2k-1)m,\qquad
 \|\phi_i(w_0)-\phi_l(w_0)-(n_i-n_l)\alpha\|_\T
 \le(2k-1)R^{-\sigma-2}.
\]
Taking $l$ to be the root gives $|n_i|\le(2k-1)m$.
Compare any edge $l\xrightarrow{n}i$ at level $j+1$ with the tree path,
\[
 s=n-(n_i-n_l),\qquad |s|\le2kK,\qquad
 \|s\alpha\|_\T<2kR^{-\sigma_0}.
\]
Hence $s=0$ by \eqref{eq:scales} and the Diophantine bound
\[
 \min_{0<|s|\le2kK}\|s\alpha\|_\T
 \ge\gamma_0(2kK_{2k})^{-\tau}>2kR^{-\sigma_0}.\qedhere
\]
\end{proof}

\subsection{The constant blocks}

We first remove the nonresonant modes up to $K$.
The subsequent shifts are unitary on $\T$, but may be large on the strip.
With $m,K,\sigma$ as in Lemma~\ref{lem:selection}, take
\[
 a=R^{-\sigma-1}=o(r),\qquad q=K/R=mR.
\]
In each $F$ fix $l\in F$ and choose $|a\beta_i|\le\pi$ for $i\in F$ by
\[
 \lambda_F^0=e^{2\pi i(\phi_l(w_0)-n_l\alpha)},\qquad
 \frac{a\beta_i}{2\pi}\equiv\phi_i(w_0)-\phi_l(w_0)-(n_i-n_l)\alpha\pmod1.
\]
The bound $2kR^{-\sigma-2}$ gives $|\beta_i|\le4\pi k/R$.

\begin{lemma}\label{lem:second}
Let $w=w_0+at$, $|t|\le2$. In the frame $Z_{E+w}$ there is a
holomorphic change $B=\wt B\diag(e^{2\pi i n_ix})$ with
$|\wt B^{\pm1}|_{1/R}+\|B^{\pm1}\|_0\lesssim_E\sqrt R$.
On $\T$ we have
\begin{equation}\label{eq:P4}
 B_+^{-1}M_{E+w}B=\bigoplus_F\lambda_F^0\exp(iaK_F(t))+O(e^{-2\pi q}).
\end{equation}
Each $K_F$ is holomorphic and satisfies $K_F^*J_F=J_FK_F$
for real $t$, where $J_F=J_0|_F$. We have
$K_F(t)=t\diag_{i\in F}(\nu_i)+o(1)$ and
\begin{equation}\label{eq:diagonal}
 K_F(t)=\diag_{i\in F}\left(\beta_i+
 \frac{2\pi}{a}(\phi_i(w)-\phi_i(w_0))\right)+O(e^{-cR}).
\end{equation}
\end{lemma}

\begin{proof}
\emph{Removal of the nonresonant modes.}
For $B_0$ of Lemma~\ref{lem:first} and $D=D(w)$ take the logarithm near $I$,
\[
 Q=\log(D^{-1}B_{0,+}^{-1}M_{E+w}B_0),\qquad |Q|_{1/R}\le e^{-cR}.
\]
Let $\Pi$ retain all modes $(i,l,n)$ with $|n|\le K$ except
$n=n_i-n_l$ within a component. We seek
\[
 X=\Pi X,\qquad Y(X)=\log(e^{-D^{-1}X_+D}e^Qe^X),\qquad \Pi Y(X)=0.
\]
For $LX=X-D^{-1}X_+D$, we have
\[
 \widehat{LX}_{il}(n)
 =\big(1-e^{2\pi i(n\alpha+\phi_l(w)-\phi_i(w))}\big)\wh X_{il}(n).
\]
By \eqref{eq:P3}, $|\phi_i(w)-\phi_i(w_0)|\lesssim a=o(R^{-\sigma})$.
Thus Lemma~\ref{lem:selection} bounds the divisors on $\ran\Pi$,
\[
 |1-e^{2\pi i(n\alpha+\phi_l(w)-\phi_i(w))}|\gtrsim R^{-\sigma},
 \qquad |L^{-1}\Pi X|_{1/R}\lesssim R^\sigma|X|_{1/R}.
\]
On $|X|_{1/R}\le e^{-cR/2}$, the power series and $|D^{\pm1}|_{1/R}\lesssim1$ give
\[
 Y(0)=Q,\qquad |(\partial_XY-L)V|_{1/R}\lesssim e^{-cR/2}|V|_{1/R}.
\]
On this ball in $\ran\Pi$ put $\Phi(X)=X-L^{-1}\Pi Y(X)$.
Since $L\Pi=\Pi L$,
\[
 |\Phi(0)|_{1/R}\lesssim R^\sigma e^{-cR},\qquad
 \operatorname{Lip}\Phi\lesssim R^\sigma e^{-cR/2}=o(1).
\]
Iteration from zero stays in the ball and converges uniformly for $|t|\le2$.
The holomorphic limit $X$ and $Y=Y(X)$ satisfy
\[
 e^{-X_+}De^Qe^X=De^Y,\qquad\Pi Y=0,\qquad |X|_{1/R}+|Y|_{1/R}\le e^{-c'R}.
\]

For real $t,x$, both $D$ and $De^Q$ are $J_0$-unitary.
The logarithm near $I$ of a $J_0$-unitary matrix is $J_0$-skew-adjoint, so
\[
 X^*J_0=-J_0X\quad\Longrightarrow\quad Y(X)^*J_0=-J_0Y(X).
\]
Both $\Pi$ and $L$ commute with $X\mapsto J_0X^*J_0$ by symmetry under
$(i,l,n)\mapsto(l,i,-n)$ and $D^*=D^{-1}$.
Thus the iteration preserves $J_0$-skew-adjointness.

\emph{The shifts.}
For $U=\diag(e^{2\pi in_ix})$ we have
\[
 \begin{aligned}
 U_+^{-1}De^YU&=U_+^{-1}DU\exp(U^{-1}YU),\\
 (U^{-1}YU)_{il}&=\sum_n\wh Y_{il}(n)e^{2\pi i(n-n_i+n_l)x}.
 \end{aligned}
\]
Since $\Pi Y=0$ and $|n_i-n_l|<K$, the modes $|n|\le K$ give just the blocks
\[
 Y_F=(\wh Y_{il}(n_i-n_l))_{i,l\in F},\qquad Y_F^*J_F=-J_FY_F\quad(t\in\R).
\]
The remaining modes contribute on $\T$ at most
\[
 \sum_{i,l,|n|>K}|\wh Y_{il}(n)|\le e^{-2\pi K/R}|Y|_{1/R}\le e^{-2\pi q}.
\]
Up to $O(e^{-2\pi q})$, $U_+^{-1}De^YU$ is the direct sum of the blocks
\[
 \mathcal C=\diag_{i\in F}(e^{2\pi i(\phi_i(w)-n_i\alpha)})e^{Y_F}.
\]
By the choice of $\beta_i$, \eqref{eq:P3} and the bound on $Y$,
\[
 (\lambda_F^0)^{-1}\mathcal C
 =\diag_{i\in F}\big(e^{ia\beta_i+2\pi i(\phi_i(w)-\phi_i(w_0))}\big)
   +O(e^{-c'R})=I+O(a).
\]
This matrix is $J_F$-unitary for real $t$, hence
\[
 K_F(t)=\frac1{ia}\log\big((\lambda_F^0)^{-1}\mathcal C\big),\qquad
 K_F^*J_F=J_FK_F\quad(t\in\R).
\]
Lipschitz continuity of the logarithm near $I$ gives \eqref{eq:diagonal}
with error $O(a^{-1}e^{-c'R})=O(e^{-c''R})$. By \eqref{eq:P3} and $\beta_i=O(1/R)$,
\[
 K_F=t\diag_{i\in F}(\nu_i)+o(1).
\]
Thus $\wt B=B_0e^X$, $B=\wt BU$ give \eqref{eq:P4} and the bounds
by Lemma~\ref{lem:first} and unitarity of $U$ on $\T$.
\end{proof}

\subsection{Separation by the Wronskian}

\begin{lemma}\label{lem:wronskian}
For some $C_*>0$ and all large $R$, each block $\mathcal C$ in
\eqref{eq:P4} satisfies, for $|t|\le1$ and $|d|=1$,
\[
 \|(\mathcal C-dI)|_P\|>e^{-C_*m}\qquad(\dim_\C P=2).
\]
\end{lemma}

\begin{proof}
Fix $C_*>2(2k+1)L(E)$.
Let $d=e^{2\pi i\theta}$, $z=E+w_0+at$ and extend $v\in\C^F$ by zero.
For any unit $v$ with $\|(\mathcal C-dI)v\|\le e^{-C_*m}$ put
\[
 \psi=Z_zBv,\qquad g=g(v)=\wh\psi_0,\qquad r_g=(H_\theta-z)g.
\]
By Proposition~\ref{prop:center},
\[
 \LL_{x,z}\psi=0,\qquad
 S\psi-d\psi_+=Z_{z,+}B_+(B_+^{-1}M_zB-dI)v .
\]
Lemma~\ref{lem:scalar}, Parseval and \eqref{eq:P4} with $q=mR$ give
\[
 \|\psi-\Bh_d\psi_0\|_{L^2}+\|r_g\|_2
 \le R^C\big(\|(\mathcal C-dI)v\|+e^{-2\pi q}\big).
\]
This is at most $R^Ce^{-C_*m}$. For $\mathcal Cv=dv$ we retain
$\|r_g\|_2\le R^Ce^{-2\pi q}$ for Section~\ref{sec:multipliers}.

Since $v=B^{-1}Z_z^\sharp\psi$ and $|d|=1$, Lemma~\ref{lem:second} gives
\[
 R^{-1/2}\lesssim_E\|\psi\|_{L^2}\asymp_E\|\Bh_d\psi_0\|_{L^2}
 \asymp_E\|g\|_2\lesssim_E\sqrt R.
\]
For $I=[-(2k+1)m,(2k+1)m]\cap\Z$ and $F_0=e_0^*Z_z\wt B$, the shifts give
\[
 g_j=\sum_{i\in F}\wh{(F_0)_i}(j-n_i)v_i,\qquad
 |j-n_i|>2m\quad(j\notin I).
\]
By $|F_0|_{1/R}\lesssim_E\sqrt R$ and $\#I\lesssim R^{M+4k}$,
\[
 \|\mathbf1_{I^c}g\|_2\le e^{-4\pi m/R}|F_0|_{1/R}=o(R^{-1/2}),
 \qquad \max_{j\in I}|g_j|\gtrsim_E(R\,\#I)^{-1/2}\ge R^{-C}.
\]

Suppose $\|(\mathcal C-dI)|_P\|\le e^{-C_*m}$ on a plane $P$.
We will force two consecutive entries of a second approximate solution to be small.
For a unit $v\in P$ maximize $|g_j|$ on $I$.
By linearity choose a unit $v'\in P$ with
\[
              h_j=0,\qquad h=g(v').
\]
Since $g,h\in\ell^2$, summing the Wronskian identity as in \cite{GJY} gives
\[
 g_jh_{j+1}=\sum_{l\le j}(g_lr_h(l)-h_lr_g(l)),\qquad r_h=(H_\theta-z)h.
\]
By Cauchy--Schwarz and $|g_j|\ge R^{-C}$,
\[
 |h_{j+1}|\le R^C(\|g\|_2\|r_h\|_2+\|h\|_2\|r_g\|_2)\le R^Ce^{-C_*m}.
\]
Iterate in either direction from $(h_{j+1},0)$ using
\[
 \binom{h_{l+1}}{h_l}
 =A_z(\theta+l\alpha)\binom{h_l}{h_{l-1}}+\binom{r_h(l)}{0} .
\]
To reach $(h_{l+1},h_l)$ for $l\in I$ takes $|l-j|\le 2(2k+1)m$
steps. By Lemma~\ref{lem:uniform},
\[
 \begin{aligned}
 R^{-C}\le\max_{l\in I}|h_l|
 &\le e^{2(2k+1)mL(E)+o(m)}\big(|h_{j+1}|+m\|r_h\|_2\big)\\
 &\le e^{-(C_*-2(2k+1)L(E))m+o(m)},
 \end{aligned}
\]
contrary to $\log R=o(m)$.
\end{proof}

\section{Separation of phases with equal velocity}\label{sec:separation}

Let $\alpha$ be Diophantine and $E$ as in Section~\ref{sec:hom}.
We exclude also the polar set of Proposition~\ref{prop:deficit},
which we construct in Section~\ref{sec:freeze}.
By Lemma~\ref{lem:distinct} only pairs of equal velocity remain.
We allow exact coincidences until Section~\ref{sec:end}.

\begin{proposition}\label{prop:same}
For $b>\tau$ there is $c=c(E,b)>0$ such that for $\nu_i=\nu_j$ and $n\in\Z$,
\begin{equation}\label{eq:D0}
 \|\theta_j-\theta_i-n\alpha\|_\T\ge c(1+|n|)^{-b}
 \quad\text{if }\ \theta_j-\theta_i-n\alpha\notin\Z .
\end{equation}
\end{proposition}

\subsection{Choice of the third phase}\label{sec:tune}

For $\nu_i=\nu_{i'}$ the difference $\phi_i-\phi_{i'}$ varies by
$O(e^{-cR})$ on $[-r,r]$. We vary the energy until $\phi_i$ meets
a translate of a phase moving in the opposite direction.

\begin{proposition}\label{prop:diameter}
Fix an integer $M>(A_0+1)\tau$. Let $F$ be a component of
Lemma~\ref{lem:selection} with velocities of both signs.
For some $\gamma>0$,
\[
 |\beta_i-\beta_{i'}|\lesssim e^{-\gamma R}
 \qquad(i,i'\in F,\ \nu_i=\nu_{i'}),
\]
uniformly in $F$ and real $|w_0|\le r/8$.
\end{proposition}

\begin{proof}[\proofname\ of Proposition~\ref{prop:same}]
For $i=i'$ the Diophantine condition gives \eqref{eq:D0}.
Since $b>\tau$, choose an integer $M>(A_0+1)\tau$ in \eqref{eq:scales} with
\[
 \sigma_{2k}=M\tau+4k(\tau+1)+2<Mb .
\]
For $i\ne i'$, $\nu_i=\nu_{i'}$ and a small nonzero gap, choose $R$ dyadic with
\[
 (2R)^{-Mb}<\delta=\|\theta_{i'}-\theta_i-n\alpha\|_\T\le R^{-Mb}.
\]
If $|n|>R^M$, then $\delta>2^{-Mb}|n|^{-b}$. Otherwise put
\[
 n'=n+l_{i'}(R)-l_i(R),\qquad |n'|\le R^M+2C_0R\le K_0 .
\]
By \eqref{eq:P2}, \eqref{eq:P3} and integration of \eqref{eq:G7}, for real $|w|\le r/8$,
\begin{equation}\label{eq:T1}
 \|\phi_{i'}(w)-\phi_i(w)-n'\alpha\|_\T
 =\delta+O(e^{-\gamma R})=o(R^{-\sigma_{2k}})
\end{equation}
for some $\gamma>0$.

Choose $j$ with $\nu_i\nu_j<0$ by Lemma~\ref{lem:phases}.
Integrating \eqref{eq:P3} on real lifts as in \cite{GJY} gives
\[
 |(\phi_i-\phi_j)'|\gtrsim1,\qquad
 \big|(\phi_i-\phi_j)((-r/8,r/8))\big|\gtrsim r .
\]
For $q_{s-1}\le R^{A_0+1}<q_s$, Section~\ref{subsec:arithmetic} gives
$q_s\le\gamma_0^{-1}q_{s-1}^\tau\lesssim R^{(A_0+1)\tau}=o(R^M)$.
Comparison with the grid $np_s/q_s$ gives
\[
 \sup_{x\in\T}\min_{0\le n<q_s}\|x-n\alpha\|_\T
 \le \frac1{2q_s}+q_s|\alpha-p_s/q_s|<\frac2{q_s}=o(r).
\]
Thus for some $w_0\in(-r/8,r/8)$,
\begin{equation}\label{eq:T2}
 \phi_i(w_0)-\phi_j(w_0)=n_0\alpha\pmod1,\qquad |n_0|\le R^M .
\end{equation}
By \eqref{eq:T1}, \eqref{eq:T2} and Lemma~\ref{lem:selection}, some component $F$ satisfies
\[
 i,i',j\in F,\qquad n_{i'}-n_i=n',\qquad n_i-n_j=n_0 .
\]
Since $\beta_i,\beta_{i'}=O(1/R)$, Proposition~\ref{prop:diameter} and \eqref{eq:T1}
give, on decreasing $\gamma$,
\[
 (2R)^{-Mb}<\delta=\frac a{2\pi}|\beta_{i'}-\beta_i|+O(e^{-\gamma R})
 \lesssim e^{-\gamma R},
\]
a contradiction for large $R$.
\end{proof}

\subsection{Variation of the phase zeros}\label{sec:freeze}

We turn to the proof of Proposition~\ref{prop:diameter}.
The error in \eqref{eq:diagonal} may exceed the multiplier gaps.
We first compare velocities of trace zeros at $E$. In
Section~\ref{sec:multipliers} we transfer the estimate to multipliers
using $N\sim mR$, so that $e^{-cN}=o(e^{-Cm})$ for any $c,C>0$.

Throughout this subsection $N$ ranges over large return lengths.
For $z$ in a disk of
Section~\ref{subsec:trace} and $u,v$ in the corresponding strip put
\[
 \Delta_N(u,v,z)=\det(\nabla T_N(u,z),\nabla T_N(v,z)),\qquad
 \nabla=(\partial_\theta,\partial_z).
\]
Write a dot for $d/dz$. At simple phase zeros $u(z),v(z)$ we have
\[
 \Delta_N(u,v,z)=\partial_\theta T_N(u,z)\,\partial_\theta T_N(v,z)
        (\dot u-\dot v).
\]
We sum over all ordered pairs with multiplicity to avoid choosing
branches at collisions. We divide by $N^2$ since each pair of phases
gives $N^2$ pairs of translates. With $\log0=-\infty$, define for $\lambda\in\mathbb Q$
\begin{equation}\label{eq:test}
 U_{N,\lambda}(z)=\frac1{N^2}
 \sum_{u,v\in\mathcal Z_N(z)}
 \max\left\{0,\frac1{2N}\log|\Delta_N(u,v,z)|-\lambda\right\}.
\end{equation}
As $N\to\infty$ and $z\to E$ the zeros approach $\T$.
Thus Lemma~\ref{lem:uniform} gives
\[
 |\Delta_N(u,v,z)|\le e^{2NL(E)+o(N)}
 \begin{cases}
 \min\{1,|\dot u-\dot v|\}&\text{for simple zeros},\\
 1&\text{otherwise}.
 \end{cases}
\]
For $\lambda<L(E)$ each summand is at most $L(E)-\lambda+o(1)$.

The zeros vary continuously as a multiset, so $U_{N,\lambda}$ is continuous.
To prove subharmonicity, fix $z_0$ and disjoint disks $D_u$ about the
distinct zeros there. Retain the ordered pairs of disks with
\[
                   |\Delta_N(u,v,z_0)|>e^{2N\lambda}.
\]
Shrink the disks so $\log\Delta_N$ has a holomorphic branch near
each retained $\overline D_u\times\overline D_v\times\{z_0\}$.
Sum this branch over the zeros in $D_u$ and $D_v$ with multiplicity.
By the argument principle this sum is holomorphic in $z$ and equals
\[
 \frac1{(2\pi i)^2}\int_{\partial D_u}\int_{\partial D_v}
 \log\Delta_N(\xi,\eta,z)
 \frac{\partial_\theta T_N(\xi,z)}{T_N(\xi,z)}
 \frac{\partial_\theta T_N(\eta,z)}{T_N(\eta,z)}
 \dd\eta\,\dd\xi .
\]
In \eqref{eq:test} keep only the retained pairs and omit the maximum
with zero. Taking real parts above gives a harmonic minorant equal to
$U_{N,\lambda}$ at $z_0$.
This proves the submean inequality. Locally $|\nabla T_N|\le C^N$, so
\[
 0\le U_{N,\lambda}(z)\lesssim_\lambda N^{-2}(\#\mathcal Z_N(z))^2=4k^2 .
\]

\begin{proposition}\label{prop:deficit}
Let $E$ be as in Section~\ref{sec:hom} and put
$p=\#\{(i,j):\nu_i\ne\nu_j\}$. Outside a polar set of such $E$,
there is a rational $\lambda<L(E)$ such that
\[
 \limsup_{N\to\infty,\ z\to E}U_{N,\lambda}(z)
 \le (p+\tfrac12)(L(E)-\lambda).
\]
\end{proposition}

\begin{proof}
\emph{Zeros at $E$.}
We assign distinct simple zeros of $T_N(\cdot,E)$ to the pairs
\[
 1\le i\le2k,\qquad j\in\mathcal J_N=[\delta N,(1-\delta)N)\cap\Z,
 \qquad \delta=\frac1{100k^2}.
\]
Choose $R'\asymp N$ dyadic so all $u_i(R')$ are supported in
$[-\delta N/2,\delta N/2]$. Translate by $j$,
\[
 y_{ij}=\vartheta_i(R')-j\alpha,\qquad f_{ij}=u_i(R')(\cdot-j).
\]
Since $f_{ij}$ vanishes near both ends of $[0,N-1]$,
Proposition~\ref{prop:real} and \eqref{eq:S1} give
\[
 \|(A_N(y_{ij})-E)f_{ij}\|_2\le e^{-cN},\qquad
 \langle f_{ij},A_N'(y_{ij})f_{ij}\rangle=2\pi/\nu_i+O(e^{-cN}).
\]

The $y_{ij}$ may coincide. We group nearby phases before assigning zeros.
Put $\rho=e^{-c'N}$ with $0<c'<c/(4k^2+3)$.
For fixed $i,i'$ at most one $j-j'$ gives $\|y_{ij}-y_{i'j'}\|_\T<\rho$, since
\[
 \min_{0<|n|\le2N}\|n\alpha\|_\T\ge\gamma_0(2N)^{-\tau}>2\rho .
\]
Thus at most $4k^2$ distances occur below $\rho$. For some $1\le l\le4k^2+1$,
\[
 \|y_{ij}-y_{i'j'}\|_\T\notin[\rho^{l+1},\rho^l)
 \qquad\text{for all }(i,j),(i',j').
\]
Since $2\rho^{l+1}<\rho^l$, distance $<\rho^{l+1}$ defines an equivalence relation.
By the Diophantine bound the first indices in each class are distinct.

\emph{Independence within a class.}
Fix a class of size $d\le2k$ with representative phase $y$.
For $\wh f_i=u_i(R')$ the translates satisfy
\[
 Z_E^\sharp\Bh_{e^{2\pi iy_{ij}}}(e^{2\pi ijx}f_i)=e^{2\pi ijx}b_i(x).
\]
Put $f=\sum c_{ij}f_{ij}$ in this class. Since the $i$ are distinct,
\[
 \Big\|B_{R'}(x)^{-1}\sum c_{ij}e^{2\pi ijx}b_i(x)\Big\|=\|\mathbf c\|_2 .
\]
Integrate and apply Cauchy--Schwarz. Comparing the lifts at $y$
by Section~\ref{sec:hom} and the bound after \eqref{eq:lift2} gives
\[
 \begin{aligned}
 \|\mathbf c\|_2
 &\le\|B_{R'}^{-1}\|_{L^2}\Big\|\sum c_{ij}e^{2\pi ijx}b_i\Big\|_{L^2}\\
 &\lesssim_E\|f\|_2+\rho^{l+1}\|\mathbf c\|_2 .
 \end{aligned}
\]
Absorbing the last term proves independence. Since $e^{-cN}\le\rho^{l+1}$,
Lipschitz continuity of $v$ gives on this $d$-dimensional span
\[
 \|(A_N(y)-E)f\|_2\lesssim\rho^{l+1}\|\mathbf c\|_2
                         \lesssim_E\rho^{l+1}\|f\|_2 .
\]

\emph{The velocities of the zeros.}
By min--max for $(A_N(y)-E)^2$, at least $d$ ordered eigenvalue branches satisfy
\[
                  |\Lambda(y)-E|\lesssim_E\rho^{l+1}.
\]
Follow any $d$ such branches on $\|\theta-y\|_\T\le\rho^{l+1/2}$.
For a unit eigenvector $e$ at $\Lambda(\theta)$ and each $(i,j)$ in the class,
Lipschitz continuity gives
\[
 \|(A_N(\theta)-E)e\|_2+\|(A_N(\theta)-E)f_{ij}\|_2\lesssim\rho^{l+1/2}.
\]
Since $\rho^{l+1/2}=o(N^{-4q(E)})$ for the fixed exponent in
Corollary~\ref{cor:tolerances}, apply \eqref{eq:current} to both vectors
with the same nearest eigenvalue of $\wt A_N(\theta)$.
By Lipschitz continuity of $v'$, for some uniform $c''>0$,
\[
 \begin{aligned}
 \Lambda'(\theta)&=\langle e,A_N'(\theta)e\rangle
 =\langle f_{ij},A_N'(\theta)f_{ij}\rangle+O(e^{-c''N})\\
 &=\langle f_{ij},A_N'(y_{ij})f_{ij}\rangle+O(e^{-c''N})
 =2\pi/\nu_i+O(e^{-c''N}).
 \end{aligned}
\]
The $\nu_i$ belong to a fixed finite set. Thus for large $N$ they
are equal within each class.
By $|\Lambda'|\gtrsim1$ and $\rho^{l+1}=o(\rho^{l+1/2})$, each branch crosses $E$ once.

At each crossing $u$, simplicity and implicit differentiation give
\[
 \begin{aligned}
 \partial_\theta T_N(u,E)&=-\Lambda'(u)
 \prod_{\widetilde\Lambda\ne\Lambda}(E-\widetilde\Lambda(u))\ne0 ,\\
 \dot u&=1/\Lambda'(u)=\nu_i/(2\pi)+O(e^{-c''N}).
 \end{aligned}
\]
The $d$ crossings are distinct by simplicity. Assign them to the $d$
labels of the class in any order. Different classes give disjoint arcs
since $\rho^l>2\rho^{l+1/2}$.

\emph{Counting pairs.}
Take rational $L(E)-c''/4<\lambda<L(E)$. For assigned pairs with $\nu_i=\nu_{i'}$,
\[
 |\dot u-\dot v|\lesssim e^{-c''N},\qquad
 \frac1{2N}\log|\Delta_N(u,v,E)|\le L(E)-c''/2+o(1)<\lambda .
\]
Thus at most $p(\#\mathcal J_N)^2\le pN^2$ assigned pairs contribute to \eqref{eq:test}.
The number involving an unassigned zero is at most
\[
 2(2kN)\,2k(N-\#\mathcal J_N)=\tfrac4{25}N^2+O(N)<N^2/2 .
\]
The summand bound now gives
\[
 U_{N,\lambda}(E)\le(p+\tfrac12)(L(E)-\lambda+o(1)).
\]

\emph{Nearby energies.}
On each disk $D$ of Section~\ref{subsec:trace} take $n_0$ so that the
zero count holds throughout $D$ for every return length $N\ge n_0$.
For rational $\lambda$ take the supremum over these lengths,
\[
 F_n(z)=\sup_{N\ge n}U_{N,\lambda}(z),\qquad
 F_n^*(E)=\limsup_{z\to E}F_n(z)\qquad(n\ge n_0).
\]
By Cartan's upper envelope theorem \cite{Son}, $F_n^*=F_n$ off a polar set.
Exclude the countable union over disks, $n$ and $\lambda$. Then
\[
 \limsup_{N\to\infty,\ z\to E} U_{N,\lambda}(z)
 \le\inf_n F_n^*(E)=\inf_n F_n(E)
 =\limsup_{N\to\infty} U_{N,\lambda}(E).
\]
We may now take the rational $\lambda$ chosen at $E$.
\end{proof}

A countable union of polar sets is polar and hence has Hausdorff
dimension zero \cite{AJ}.

\subsection{Derivatives of the multipliers}\label{sec:multipliers}

For $M$ as in \eqref{eq:scales} and real $|w_0|\le r/8$ put
\[
 z=E+w_0+at,\qquad t\in I=[1/3,2/3].
\]
By Lemma~\ref{lem:second},
\[
 W=J_FK_F(t)/t=\diag_{i\in F}(|\nu_i|)+o(1)>0,\qquad WK_F=K_F^*W .
\]
Take a $W$-orthonormal eigenbasis $U_F$ and write the multipliers as
\[
 U_F^{-1}K_FU_F=\diag_{i\in F}(\kappa_i),\qquad
 e^{2\pi ix_i(t)}=\lambda_F^0e^{ia\kappa_i(t)},\qquad
 \kappa_i(t)\in\R .
\]
Apply Lemma~\ref{lem:wronskian} on the span of columns $i,j$
with $d=e^{2\pi ix_i(t)}$. Since $\|U_F^{\pm1}\|\lesssim1$,
\[
 e^{-C_*m}\lesssim\|x_i(t)-x_j(t)\|_\T
             \lesssim a|\kappa_i(t)-\kappa_j(t)|\quad(i\ne j,\ i,j\in F).
\]
Thus the eigenvalues are simple and real analytic on $I$.
Apply min--max to the Hermitian matrix
\[
             W^{1/2}(K_F/t)W^{-1/2}=\diag_{i\in F}(\nu_i)+o(1).
\]
Matching the eigenvalues in increasing order, with any fixed order
within ties among the $\nu_i$, gives $\kappa_i/t=\nu_i+o(1)$ uniformly on $I$.

Cauchy's estimate for $K_F-t\diag_{i\in F}(\nu_i)=o(1)$ on $|t|\le2$
gives $K_F'=K_F/t+o(1)$ on $I$.
Choose $U_F$ real analytic locally, by simplicity. Differentiating
the eigenvalue equation with $dz/dt=a$ gives
\[
 2\pi\frac{dx_i}{dz}=\kappa_i'
      =(U_F^{-1}K_F'U_F)_{ii}=\kappa_i/t+o(1)=\nu_i+o(1).
\]
For $P_F(t,\xi)=\det(\xi I-K_F(t))$ the gap bound gives
\[
 |\partial_\xi P_F(t,\kappa_i)|=\prod_{j\in F\setminus\{i\}}
 |\kappa_i-\kappa_j|\ge e^{-Cm}.
\]
Since the second partial derivatives are bounded, differentiating
$P_F(t,\kappa_i(t))=0$ twice gives $|\kappa_i''|\le e^{Cm}$.

\begin{proposition}\label{prop:relative}
Fix $E,M$. For some $c_1>0$ and all large $R$,
\begin{equation}\label{eq:real}
 |\kappa_i'(t)-\kappa_j'(t)|\le e^{-c_1q}\qquad(\nu_i=\nu_j),
\end{equation}
uniformly in $w_0$, the choice of components and $t\in I$.
The indices $i,j$ may belong to different components.
\end{proposition}

\begin{proof}
If \eqref{eq:real} fails, take $c_1\downarrow0$ and $R\to\infty$ with
choices of $w_0$, components and $t_0\in I$ such that
\[
 l\ne l',\qquad \nu_l=\nu_{l'},\qquad
 |\kappa_l'(t_0)-\kappa_{l'}'(t_0)|\ge e^{-o(q)}.
\]
Keep $p,\lambda,\delta,\mathcal J_N$ from Proposition~\ref{prop:deficit}
and its proof. Take a return length
\[
 N\sim q=mR,\qquad m=o(N),\qquad N=o(K).
\]
For $\nu_i\ne\nu_{i'}$ we have $|\kappa_i'-\kappa_{i'}'|\gtrsim1$.
Adding $(l,l')$ and $(l',l)$ gives $p+2$ ordered pairs with
\[
 |\kappa_i'(t_0)-\kappa_{i'}'(t_0)|\ge e^{-o(N)} .
\]

\emph{Separation of the translates.}
The quantity $\phi_i(w_0)-n_i\alpha-a\beta_i/(2\pi)$ is constant
modulo one in each block. Thus for any ordering within ties, $t\in I$ and $0\le j<N$,
\[
 u_{ij}=x_i(t)-j\alpha
 =\phi_i(w_0)-(n_i+j)\alpha+\frac a{2\pi}(\kappa_i(t)-\beta_i)\pmod1 .
\]
Put $\rho=e^{-4C_*m}=e^{-o(N)}$. We claim
\[
 \|u_{ij}-u_{i'j'}\|_\T\ge\sqrt\rho\qquad((i,j)\ne(i',j')) .
\]
Otherwise, since $a=o(R^{-\sigma})$ and $\kappa_i,\beta_i$ are bounded,
$n=j-j'+n_i-n_{i'}$ satisfies
\[
 \|\phi_i(w_0)-\phi_{i'}(w_0)-n\alpha\|_\T<R^{-\sigma},\qquad
 |n|\le N+2(2k-1)m<K .
\]
By Lemma~\ref{lem:selection}, $i,i'$ belong to one component and
$n=n_i-n_{i'}$. Thus $j=j'$ and $i\ne i'$, contrary to
$\|x_i-x_{i'}\|_\T\gtrsim e^{-C_*m}=\rho^{1/4}$.

\emph{The trace along a translate.}
For $j\in\mathcal J_N$ put
\[
 u=u_{ij},\qquad G(t)=T_N(u,z),\qquad 0<4\gamma<\min(\delta L(E),2\pi).
\]
A unit eigenvector $v$ at $\kappa_i(t)$ satisfies
$\mathcal Cv=e^{2\pi ix_i(t)}v$. Thus the construction in
Lemma~\ref{lem:wronskian} gives
\[
 \|g\|_2\le R^C,\qquad \max_{|n|\le(2k+1)m}|g_n|\ge R^{-C},\qquad
 \|(H_{x_i(t)}-z)g\|_2\le R^C e^{-2\pi q}.
\]
At a maximizing site $p_0$ we have $\min\{p_0+j,N-j-p_0\}\ge\delta N-(2k+1)m$.
Applying \eqref{eq:inhomogeneous} there on $[-j,N-1-j]$ at phase $x_i(t)$ gives
\[
 \sup_I|G|\le e^{NL(E)+o(N)}(e^{-\delta NL(E)+O(m)}+e^{-2\pi q})
                                     \le e^{NL(E)-4\gamma N}.
\]
Since $u'=a\kappa_i'/(2\pi)$ and $|\kappa_i''|\le e^{Cm}=e^{o(N)}$,
Lemma~\ref{lem:uniform} gives $\sup_I|G''|\le e^{NL(E)+o(N)}$.
One-sided Taylor expansion in $I$ with step $h=e^{-2\gamma N}$ gives
\[
 \left|\left(\partial_z+\frac{\kappa_i'}{2\pi}\partial_\theta\right)
 T_N(u,z)\right|=\frac{|G'|}{a}
 \le\frac{2h^{-1}\sup_I|G|+h\sup_I|G''|}{a}
 \le e^{NL(E)-\gamma N},
\]
since $a^{-1}=e^{o(N)}$.

\emph{Matching the translates to zeros.}
Fix $t=t_0$, so $z=E+w_0+at_0\to E$.
Let $u$ range over $u_{ij}$ with $j\in\mathcal J_N$. By \eqref{eq:traceproduct},
\[
 \prod_{v\in\mathcal Z_N(z)}|2\sin\pi(u-v)|
 =|G(t_0)|e^{-NL(E)+o(N)}\le e^{-4\gamma N+o(N)} .
\]
We show that $P_u\ge e^{-o(N)}$ for all but $o(N)$ translates, where
\[
 P_u=\prod_{v\in\mathcal Z_N(z)}\max\{\rho,|2\sin\pi(u-v)|\}.
\]
Put $Y=2\max_{v\in\mathcal Z_N(z)}|\Im v|+\rho=o(1)$. Since
$|\sin\pi(x+iy)|^2=\sin^2\pi x+\sinh^2\pi y$ for $x,y\in\R$,
\[
 \max\{\rho,|2\sin\pi(u-v)|\}\le |2\sin\pi(u+iY-v)|.
\]
Thus \eqref{eq:traceproduct} and Lemma~\ref{lem:uniform} give
\[
             P_u\le e^{-NL(E)+o(N)}|T_N(u+iY,z)|\le e^{o(N)} .
\]
For fixed $v,i$ let $j_0\in\mathcal J_N$ minimize $\|u_{ij}-\Re v\|_\T$.
Since $|\sin\pi(u-v)|\ge|\sin\pi(u-\Re v)|$, Lemma~\ref{lem:sine} gives
\[
 \prod_{j\in\mathcal J_N}\max\{\rho,|2\sin\pi(u_{ij}-v)|\}
 \ge\rho\prod_{j\in\mathcal J_N\setminus\{j_0\}}
       |2\sin\pi(u_{ij}-\Re v)|\ge e^{-o(N)} .
\]
Summing the logarithms over $v,i$ and using $\sup_u\log P_u\le o(N)$ gives
\[
 \sum_u\log P_u\ge-o(N^2),\qquad \sum_u|\log P_u|=o(N^2).
\]
Thus we may discard $o(N)$ translates,
\[
 \epsilon_N=\left(\frac1N+\frac1{N^2}\sum_u|\log P_u|\right)^{1/2},\qquad
 \#\{u:P_u<e^{-\epsilon_N N}\}\le\epsilon_N N=o(N).
\]

At each remaining $u$ the untruncated product is smaller than $P_u$.
Thus at least one factor was truncated. For the corresponding zero $v$,
\[
            |2\sin\pi(u-v)|<\rho,\qquad |u-v|\lesssim\rho
                  \quad\text{in nearest lifts}.
\]
The translates are $\sqrt\rho$ apart, so no zero matches twice.
Counting with multiplicity,
\[
 \#\{u\text{ retained with multiple matches}\}
 \le 2kN-2k\#\mathcal J_N+o(N)=4k\delta N+o(N).
\]

\emph{Comparison of derivatives.}
At a retained $u$ with unique match $v$, all other factors are at least $\rho$. Thus
\[
 |u-v|\lesssim |2\sin\pi(u-v)|=|G(t_0)|e^{-NL(E)+o(N)}\rho/P_u
 \le e^{-3\gamma N}.
\]
Moving the other factors from $u$ to $v$ gives
\[
 \prod_{v'\in\mathcal Z_N(z)\setminus\{v\}}|2\sin\pi(v-v')|
 =\frac{P_u}{\rho}\big(1+O(Ne^{-3\gamma N}/\rho)\big)
 =\frac{P_u}{\rho}(1+o(1)).
\]
The match is simple. Dividing out its factor in \eqref{eq:traceproduct} gives
\[
 |\partial_\theta T_N(v,z)|=2\pi e^{NL(E)+o(N)}P_u/\rho
                         \ge e^{NL(E)-o(N)}.
\]
By Lemma~\ref{lem:uniform}, moving from $u$ to $v$ changes $\nabla T_N$
by at most $e^{NL(E)-3\gamma N+o(N)}$.
Implicit differentiation and the bound on $|G'|/a$ give
\[
 \left|\dot v-\frac{\kappa_i'}{2\pi}\right|
 =\frac{|(\partial_z+(\kappa_i'/2\pi)\partial_\theta)T_N(v,z)|}
        {|\partial_\theta T_N(v,z)|}
 \le e^{-\gamma N/2}.
\]

\emph{Counting pairs.}
Discarding $j\notin\mathcal J_N$, small products and multiple matches costs at most
\[
 2k(N-\#\mathcal J_N)+4k\delta N+o(N)=8k\delta N+o(N)
 \quad\text{indices}.
\]
Each exclusion costs at most $2(2kN)$ ordered pairs.
Of the $(p+2)N^2$ pairs of translates we retain at least
\[
 (p+2)N^2-32k^2\delta N^2-o(N^2)
 =\big(p+2-\tfrac8{25}-o(1)\big)N^2>(p+\tfrac32)N^2 .
\]
They give distinct ordered pairs of zeros with
\[
 |\dot v-\dot v'|\ge\frac{|\kappa_i'-\kappa_{i'}'|}{2\pi}
                   -2e^{-\gamma N/2}\ge e^{-o(N)}.
\]
Thus $|\Delta_N(v,v',z)|\ge e^{2NL(E)-o(N)}$ by the lower bound on both phase derivatives.
Keeping these pairs in \eqref{eq:test} gives
\[
 U_{N,\lambda}(z)\ge (p+\tfrac32)(L(E)-\lambda-o(1)),
\]
contrary to Proposition~\ref{prop:deficit} since $z\to E$.
\end{proof}

\subsection{Translations of consecutive roots}\label{sec:reverse}

Fix $w_0,F$ as in Proposition~\ref{prop:diameter}. Near $t=0$ the
multipliers may branch. We fix the multiplier and solve for $t$.
For bounded $\xi$ and $|t|\le2$, since $a=o(1)$,
\[
 \lambda_F^0e^{ia\xi}\in\sigma(\lambda_F^0e^{iaK_F(t)})
 \quad\Longleftrightarrow\quad
 P_F(t,\xi)=\det(\xi I-K_F(t))=0 .
\]
By Lemma~\ref{lem:second}, uniformly in $w_0,F$,
\[
                 P_F(t,\xi)=\prod_{i\in F}(\xi-\nu_i t)+o(1).
\]
Order $(1/\nu_i)_{i\in F}$ as $b_1\le\cdots\le b_{|F|}$.
The limiting roots reverse order at zero,
\[
 b_j^\pm\xi\quad(\pm\xi\ge0),\qquad
 b_j^+=b_j,\qquad b_j^-=b_{|F|+1-j}.
\]
With $C_*$ from Lemma~\ref{lem:wronskian}, fix
\[
      0<c<\min_i|\nu_i|/16,\qquad \eta=e^{-2C_*m}.
\]

\begin{lemma}\label{lem:crossings}
For real $|\xi|\le2c$, the zeros of $P_F(\cdot,\xi)$ in $|t|<1/3$
are real and simple. In increasing order $t_1,\ldots,t_{|F|}$ they satisfy
\[
 t_{j+1}(\xi)-t_j(\xi)>10\eta,\qquad
 t_j(\xi)=b_j^\pm\xi+o(1)\quad(\pm\xi\ge0).
\]
They are uniformly Lipschitz and extend holomorphically to a
neighborhood of $|\Re\xi|\le2c$, $|\Im\xi|\le\eta^{2k+1}$, with
$|t_j(\xi)-t_j(\Re\xi)|<\eta/3$ there.
\end{lemma}

\begin{proof}
Take real $|t|\le1/3$, $|\xi|\le2c'$ with $c<c'<\min_i|\nu_i|/16$.
By Lemma~\ref{lem:second} and Cauchy's estimate,
\[
 \begin{aligned}
 T_\xi(t)&:=J_F(K_F(t)-\xi I)=T_\xi(t)^*,\qquad T_\xi(-1/3)<0<T_\xi(1/3),\\
 T_\xi'(t)&=\diag_{i\in F}(|\nu_i|)+o(1).
 \end{aligned}
\]
By min--max, the $j$th largest eigenvalue $\lambda_j$ satisfies
\[
 c_0(t-s)\le\lambda_j(t)-\lambda_j(s)\le C_0(t-s)
                     \qquad(-1/3\le s<t\le1/3)
\]
with $c_0>0$. Thus the zeros $t_j$ are ordered,
\[
 \lambda_j(t_j)=0,\qquad t_1\le\cdots\le t_{|F|}.
\]
If the $j$th largest eigenvalue of a Hermitian family $\widetilde T$
vanishes at $\widetilde t_j\in[-1/3,1/3]$, then
\[
 c_0|t_j-\widetilde t_j|\le|\lambda_j(\widetilde t_j)|
       \le\|T_\xi(\widetilde t_j)-\widetilde T(\widetilde t_j)\|.
\]
Compare with $T_{\xi'}$ and with $\diag_{i\in F}(|\nu_i|(t-\xi/\nu_i))$ to get
\[
 |t_j(\xi)-t_j(\xi')|\le c_0^{-1}|\xi-\xi'|,\qquad
 t_j(\xi)=b_j^\pm\xi+o(1)\quad(\pm\xi\ge0).
\]

For $j<|F|$ take orthonormal eigenvectors for $\lambda_j,\lambda_{j+1}$
at $t=t_j$ and let $P$ be their span.
The plane need not be invariant under $K_F(t)$. We use
\[
 e^{iaK_F(t)}-e^{ia\xi}I
 =ia\int_0^1e^{ia(sK_F(t)+(1-s)\xi I)}\dd s\,(K_F(t)-\xi I).
\]
Since $\lambda_j(t_j)=0$, Lemma~\ref{lem:wronskian} with $d=\lambda_F^0e^{ia\xi}$ gives
\[
 \begin{aligned}
 e^{-C_*m}&<\|(e^{iaK_F(t)}-e^{ia\xi}I)|_P\|\\
          &\lesssim a\|(K_F(t)-\xi I)|_P\|
           =a|\lambda_{j+1}(t)|\le aC_0(t_{j+1}-t_j).
 \end{aligned}
\]
Hence $t_{j+1}-t_j>10\eta$.

On $|t|=1/3$ we have
\[
        \prod_{i\in F}|\xi-\nu_i t|\ge\prod_{i\in F}(|\nu_i|/3-2c')\gtrsim1.
\]
By Rouch\'e's theorem the $|F|$ distinct zeros exhaust the count.
Dividing them out and applying the minimum principle gives
\[
 |P_F(t,\xi)|\gtrsim\prod_l|t-t_l(\xi)|\qquad (|t|\le1/3).
\]
For $|t-t_j(\xi)|=\eta/3$ and $|\xi'-\xi|<2\eta^{2k+1}$, separation gives
\[
 |P_F(t,\xi')-P_F(t,\xi)|\lesssim\eta^{2k+1}
       =o(\eta^{|F|}),\qquad |P_F(t,\xi)|\gtrsim\eta^{|F|}.
\]
The unique root is simple and holomorphic in $\xi'$.
By Lipschitz continuity the branches agree on real overlaps, hence throughout.
\end{proof}

\begin{figure}[b]
\centering
\setlength{\unitlength}{1pt}
\small
\begin{picture}(392,100)
 \put(85,49){\begin{picture}(0,0)
  {\color{black!60}\linethickness{.4pt}
   \put(-82,0){\vector(1,0){164}}\put(0,-43){\vector(0,1){87}}
   \linethickness{.65pt}
   \qbezier[45](-70,-35)(0,0)(70,35)
   \qbezier[45](-70,35)(0,0)(70,-35)}%
  \put(85,-2){$\xi$}\put(4,41){$t$}
  \linethickness{1pt}
  \color{black!65}
  \cbezier(-70,36.12)(-48,25.46)(-35,19.46)(-24,15)
  \cbezier(-24,15)(-16,11.8)(-8.5,9)(0,9)
  \cbezier(0,9)(8.5,9)(16,11.8)(24,15)
  \cbezier(24,15)(35,19.46)(48,25.46)(70,36.12)
  \put(73,34){$t_2$}
  \color{bleu1}\linethickness{1.45pt}
  \cbezier(-70,-36.12)(-48,-25.46)(-35,-19.46)(-24,-15)
  \cbezier(-24,-15)(-16,-11.8)(-8.5,-9)(0,-9)
  \cbezier(0,-9)(8.5,-9)(16,-11.8)(24,-15)
  \cbezier(24,-15)(35,-19.46)(48,-25.46)(70,-36.12)
  \put(73,-39){$t_1$}
 \end{picture}}
 \put(296,49){\begin{picture}(0,0)
  {\color{bleu1!6}\put(-86,-32){\rule{172pt}{64pt}}}%
  {\color{black!60}\linethickness{.4pt}
   \put(-92,0){\vector(1,0){184}}\put(0,-40){\vector(0,1){83}}}%
  \put(82,-17){$\operatorname{Re}\xi$}\put(5,40){$\operatorname{Im}\xi$}
  {\color{orange!32}
   \put(-32,2){\circle*{9}}\put(-22,-11){\circle*{8}}
   \put(-7,25){\circle*{7}}\put(11,4){\circle*{10}}
   \put(16,8){\circle*{8}}\put(32,-5){\circle*{8}}}%
  {\color{orange!58!black}\linethickness{.6pt}
   \put(-32,2){\circle{9}}\put(-22,-11){\circle{8}}
   \put(-7,25){\circle{7}}\put(11,4){\circle{10}}
   \put(16,8){\circle{8}}\put(32,-5){\circle{8}}}%
  {\color{bleu1}\linethickness{1pt}
   \put(68,0){\circle*{3.7}}\put(68,0){\line(0,1){18}}
   \put(68,18){\vector(-1,0){136}}
   \put(-68,23){\makebox(0,0)[bl]{$-c+iy$}}
   \put(68,23){\makebox(0,0)[br]{$c+iy$}}}%
  \put(-68,-8){\makebox(0,0){$-c$}}\put(68,-8){\makebox(0,0){$c$}}
 \end{picture}}
\end{picture}
\caption{On the left, the lower root of $t^2=\xi^2+\varepsilon^2$
tends to $-|\xi|$ as $\varepsilon\to0$. Its rank stays fixed as
the limiting slope changes sign. On the right, the path in the
$\xi$-plane avoids the disks in the proof of
Proposition~\ref{prop:translations}.}
\label{fig:roots}
\end{figure}
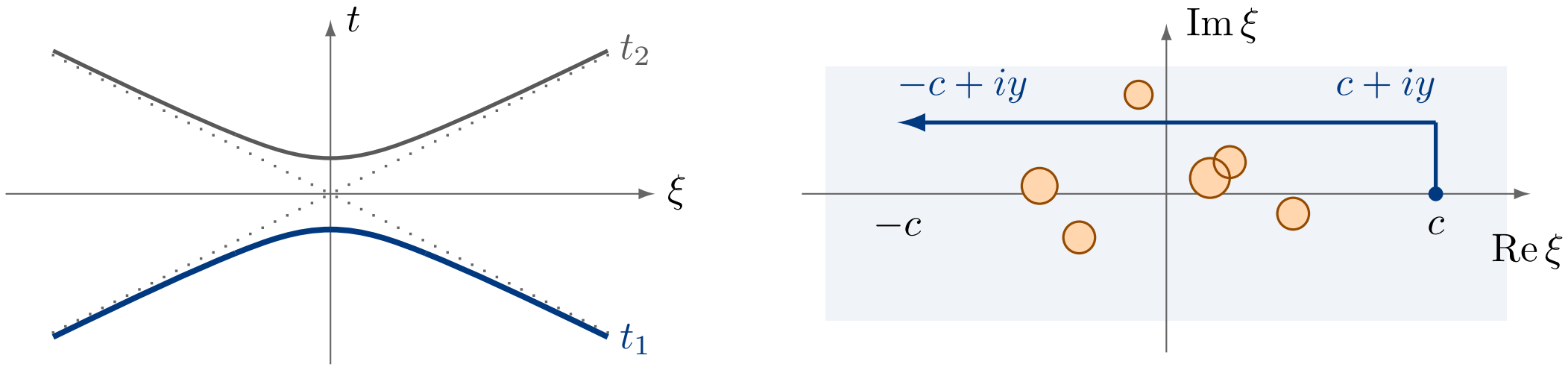

\begin{proposition}\label{prop:translations}
If $b_j=b_{j+1}$, there is a real $\zeta=o(1)$ such that
\begin{equation}\label{eq:translation}
 |t_j(\xi+\zeta)-t_{j+1}(\xi)|\le\eta,\qquad |\xi|\le c,\quad \xi\in\R .
\end{equation}
\end{proposition}

\begin{proof}
For $\xi,\xi+v$ in the strip of Lemma~\ref{lem:crossings}, put
\[
                 g_\xi(v)=t_j(\xi+v)-t_{j+1}(\xi).
\]
Since $b_j=b_{j+1}\ne0$, $g_c(v)=b_jv+o(1)$ uniformly for real $|v|\le c/2$.
Thus for some real $\zeta=o(1)$,
\[
                              g_c(\zeta)=0 .
\]
As $\xi$ moves from right to left, individual zeros may coalesce.
We keep track of their number in a fixed disk about $\zeta$.

\emph{The polynomial of differences.}
Triangularizing $K_F(t)$ gives, in any ordering of its eigenvalues,
\[
 H(t,v)=\det\big(vI-K_F(t)\otimes I+I\otimes K_F(t)\big)
       =\prod_{i,l\in F}(v-\kappa_i(t)+\kappa_l(t)).
\]
At $t=t_{j+1}(\xi)$ we have
\[
 g_\xi(v)=0\ \Longrightarrow\ \xi,\xi+v\in\sigma(K_F(t))
               \ \Longrightarrow\ H(t,v)=0.
\]

Freeze the factors with equal velocities at $t=1/2$,
\[
 Q(v)=\prod_{\substack{i,l\in F\\\nu_i=\nu_l}}
             (v-\kappa_i(1/2)+\kappa_l(1/2)).
\]
Divide $H$ by $Q$ in $v$,
\[
                H=QG+B,\qquad \deg_v B<\deg Q .
\]
Monic division is polynomial in the coefficients. Thus $G,B$ are
holomorphic in $t$ and bounded for $|t|,|v|\le2$.
Integrating \eqref{eq:real} on $I$ gives coefficientwise
\[
 H(t,v)=Q(v)\prod_{\substack{i,l\in F\\\nu_i\ne\nu_l}}
          (v-\kappa_i(t)+\kappa_l(t))+O(e^{-c_1q}).
\]
Taking remainders, even for multiple roots of $Q$, gives
\[
              |B(t,v)|\lesssim e^{-c_1q}\qquad(t\in I,\ |v|\le1).
\]
In the unit disk slit along $[3/5,2/3]\subset I$, the slit has
uniformly positive harmonic measure on $|t|\le1/2$.
By the two-constants theorem, for some $\gamma>0$,
\[
             |B(t,v)|\lesssim e^{-\gamma q}\qquad (|t|\le1/2,\ |v|\le1).
\]

\emph{The path in $\xi$.}
Since the velocities in $F$ have both signs,
\[
 0<p_F:=\deg_v G=\#\{(i,l)\in F^2:\nu_i\ne\nu_l\}\le4k^2.
\]
By Lemma~\ref{lem:second} we have coefficientwise
\[
 H(t,v)=\prod_{i,l\in F}(v+(\nu_l-\nu_i)t)+o(1),\qquad
 Q(v)=v^{\deg Q}+o(1).
\]
By monic division and $\zeta=o(1)$,
\[
 G(t,\zeta)=t^{p_F}\prod_{\substack{i,l\in F\\\nu_i\ne\nu_l}}
                  (\nu_l-\nu_i)+o(1)\qquad (|t|\le1/2).
\]
Rouch\'e's theorem on each fixed circle about zero of radius $\le1/2$
gives $p_F$ zeros $t_n^*=o(1)$, counted with multiplicity.
Dividing them out gives
\[
               |G(t,\zeta)|\gtrsim\prod_{n=1}^{p_F}|t-t_n^*|
                        \qquad(|t|\le1/2).
\]

To avoid $t_{j+1}(\xi)=t_n^*$ remove the closed disks of radius
$\rho=\eta^{2k+2}$ about the eigenvalues of $K_F(t_n^*)$.
Their centers are $o(1)$ and their total diameter is at most
\[
                           2|F|p_F\rho=o(\eta^{2k+1}).
\]
Thus for some $0<y<\eta^{2k+1}/2$ the path in Figure~\ref{fig:roots}
misses all the disks,
\[
                    c\longrightarrow c+iy\longrightarrow -c+iy .
\]
For $t=t_{j+1}(\xi)$ along this path, $|t|<1/3$ and
\[
 \rho^{|F|}\le |P_F(t_n^*,\xi)|
 =|P_F(t_n^*,\xi)-P_F(t,\xi)|\lesssim|t-t_n^*|.
\]
Multiplying over $n$ gives
\[
                           |G(t,\zeta)|\gtrsim\rho^{|F|p_F}.
\]

\emph{The circle in $v$.}
The $\deg Q$ distances from $\zeta$ to the roots of $Q$ leave a gap of length
$\ge h_0/(\deg Q+1)$ in $[h_0,2h_0]$, $h_0=\rho^{|F|p_F+1}$.
At its midpoint $h$, for $|v-\zeta|=h$,
\[
 |Q(v)|\gtrsim_k h^{\deg Q},\qquad
 |G(t,v)-G(t,\zeta)|\lesssim h=o(\rho^{|F|p_F}).
\]
Since $\eta=e^{-2C_*m}$ and $q=mR$, uniformly along the path,
\[
             |Q(v)G(t,v)|\ge e^{-Cm}\gg e^{-\gamma mR}\gtrsim |B(t,v)|.
\]
Thus $H(t,v)\ne0$ on the circle throughout the detour.

By Lemma~\ref{lem:crossings}, $g_\xi$ is holomorphic on $|v-\zeta|\le h$, since
\[
       |\Re(\xi+v)|\le c+|\zeta|+h<2c,\qquad
       |\Im(\xi+v)|\le y+h<\eta^{2k+1}.
\]
A boundary zero of $g_\xi$ would give one of $H(t,\cdot)$.
Thus the zero count, with multiplicity, stays positive along the path,
\[
 \frac1{2\pi i}\int_{|v-\zeta|=h}\frac{g_\xi'(v)}{g_\xi(v)}\dd v
 =\frac1{2\pi i}\int_{|v-\zeta|=h}\frac{g_c'(v)}{g_c(v)}\dd v\ge1 .
\]
For each $u\in[-c,c]$ choose $|v-\zeta|<h$ with $g_{u+iy}(v)=0$.
By Lemma~\ref{lem:crossings},
\[
 |t_j(u+\zeta)-t_{j+1}(u)|
 \le |t_j(u+\zeta)-t_j(u+\Re v)|+2\eta/3
 \le Ch+2\eta/3<\eta .\qedhere
\]
\end{proof}

\subsection{The size of the translations}

\begin{proof}[\proofname\ of Proposition~\ref{prop:diameter}]
\emph{The sign of $\zeta$.}
Suppose $b_j=b_{j+1}$. By \eqref{eq:translation} and Lemma~\ref{lem:crossings},
\[
        t_j(\xi+\zeta)\ge t_{j+1}(\xi)-\eta>t_j(\xi)\qquad(|\xi|\le c).
\]
Thus $\zeta\ne0$. Iterating with $L=\lfloor c/|\zeta|\rfloor$ gives
\[
                       t_j(-L\zeta)<t_j(0)<t_j(L\zeta).
\]
Since $L|\zeta|\to c$ and $t_j(0)=o(1)$, both limiting slopes
of the same rank $j$ have the sign of $\zeta$,
\[
                b_j\zeta>0,\qquad b_{|F|+1-j}\zeta>0 .
\]
By ordering, at least $\max\{j,|F|+1-j\}>|F|/2$ entries have
the sign of $\zeta$. Thus \emph{every repeated slope in $F$ has the majority sign}.

\emph{The opposite slope.}
For $i\in F$ invert the diagonal entries in \eqref{eq:diagonal},
\[
 \xi=D_i(t):=\beta_i+\frac{2\pi}{a}\big(\phi_i(w_0+at)-\phi_i(w_0)\big),
 \qquad t=f_i(\xi).
\]
Since $D_i(0)=O(1/R)$ and $D_i'=\nu_i+o(1)$, for $\xi\in[-2c,2c]$ we have
\[
      |f_i(\xi)|<1/3,\qquad f_i(\xi)=\xi/\nu_i+o(1),\qquad
      f_i'(\xi)=1/\nu_i+o(1).
\]
Order the $f_i(\xi)$ with multiplicity as $\mu_1(\xi)\le\cdots\le\mu_{|F|}(\xi)$.
These functions are uniformly Lipschitz.

Take $\epsilon_0=e^{-\delta R}$ with $\delta>0$ below the exponents in
\eqref{eq:diagonal} and \eqref{eq:G7}. Since $J_F(\diag D_i(t)-\xi I)$
increases in $t$, min--max as in Lemma~\ref{lem:crossings} gives
\[
       |\mu_l(\xi)-t_l(\xi)|\lesssim\epsilon_0\qquad(|\xi|\le2c).
\]
Since $\eta=o(\epsilon_0)$, \eqref{eq:translation} implies
\begin{equation}\label{eq:shiftmu}
 \mu_j(\xi+\zeta)=\mu_{j+1}(\xi)+O(\epsilon_0),\qquad |\xi|\le c .
\end{equation}

Choose $i_0\in F$ with $\nu_{i_0}\zeta<0$.
By \eqref{eq:shiftmu} and the Lipschitz bound,
$\mu_{j+1}-\mu_j=O(|\zeta|+\epsilon_0)=o(1)$ on $[-c,c]$.
Thus at $\xi=\pm c/2$,
\[
 \tfrac12(\mu_j(\xi)+\mu_{j+1}(\xi))=b_j^\pm\xi+o(1),\qquad
 f_{i_0}(\xi)=\xi/\nu_{i_0}+o(1).
\]
The slopes have opposite signs. Thus for some $|x|<c/2$,
\[
                f_{i_0}(x)=\tfrac12(\mu_j(x)+\mu_{j+1}(x)).
\]
No value lies strictly between consecutive ranks. Hence by \eqref{eq:shiftmu},
\[
                \mu_j(x)=\mu_{j+1}(x)=\mu_j(x+\zeta)+O(\epsilon_0).
\]

\emph{The size of $\zeta$.}
For $y$ between $x$ and $x+\zeta$, $|y-\zeta|<c$.
Choose $i,l$ realizing the two ranks in \eqref{eq:shiftmu},
\[
 f_i(y)=\mu_j(y),\qquad f_l(y-\zeta)=\mu_{j+1}(y-\zeta),\qquad
 |f_i(y)-f_l(y-\zeta)|\le C\epsilon_0 .
\]
If $i=l$ is possible anywhere, the mean value theorem gives
\[
              |\zeta|\lesssim|f_i(y)-f_i(y-\zeta)|\lesssim\epsilon_0 .
\]
Otherwise $i\ne l$ for every choice, including at ties.
For $\nu_i\ne\nu_l$ the derivative difference has fixed sign throughout,
\[
              |f_i'(y)-f_l'(y-\zeta)|=|1/\nu_i-1/\nu_l+o(1)|\gtrsim1 .
\]
Thus any two points realizing this pair are $O(\epsilon_0)$ apart by
the mean value theorem. Off these finitely many sets, $\nu_i=\nu_l$ is repeated,
hence has the sign of $\zeta$. Thus almost everywhere there,
\[
      \operatorname{sgn}(\zeta)\mu_j'(y)
       =\operatorname{sgn}(\zeta)f_i'(y)=1/|\nu_i|+o(1)\ge c_2>0 .
\]
Indeed, identical branches have the same derivative, and distinct
analytic branches meet only at isolated points.
By the Lipschitz bound on $\mu_j$,
\[
 O(\epsilon_0)=\mu_j(x+\zeta)-\mu_j(x)
 =\int_x^{x+\zeta}\mu_j'(y)\dd y\ge c_2|\zeta|-O(\epsilon_0).
\]
In either case $|\zeta|\lesssim\epsilon_0$. Thus whenever $b_j=b_{j+1}$,
\[
 \mu_{j+1}(c)-\mu_j(c)=\mu_j(c+\zeta)-\mu_j(c)+O(\epsilon_0)=O(\epsilon_0).
\]
Since $f_i(c)=c/\nu_i+o(1)$, each velocity occupies consecutive ranks.
Summing their gaps and using \eqref{eq:G7} gives, for $\nu_i=\nu_{i'}$,
\[
 \begin{aligned}
 |f_i(c)-f_{i'}(c)|&\lesssim\epsilon_0,\\
 \beta_i-\beta_{i'}&=2\pi\int_{f_i(c)}^{f_{i'}(c)}
                \phi_i'(w_0+as)\dd s+O(\epsilon_0)=O(\epsilon_0).
 \end{aligned}
 \qedhere
\]
\end{proof}

\section{Reducibility and localization}\label{sec:end}

\subsection{Convergence of the conjugacies}

\begin{proof}[\proofname\ of Theorems~\ref{thm:energy} and~\ref{thm:phase}]
\emph{The small divisors.}
Cover the exceptions to Lemma~\ref{lem:currents} and
Proposition~\ref{prop:deficit} in $\Sigma_k$ by a Borel set
$\mathcal E_k\subset\Sigma_k$ of dimension zero.

Fix $E\in\Sigma_k\setminus\mathcal E_k$. Keep all $2k$ labels in
\eqref{eq:P2}, choosing the same representative on each orbit,
\[
 (\theta_j,l_j(R))\mapsto(\theta_j+s_j\alpha,l_j(R)-s_j),\qquad s_j\in\Z .
\]
For $d_j=e^{2\pi i\theta_j}$, Lemma~\ref{lem:distinct}, Proposition~\ref{prop:same}
and the Diophantine condition give, for some $b>\tau$,
\[
 |d_i-e^{2\pi in\alpha}d_j|\gtrsim_E(1+|n|)^{-b}
 \quad\text{unless } n=0,\ d_i=d_j .
\]
Undo the shifts at each dyadic scale,
\[
 F_R(x)=B_R(x)\diag(e^{2\pi i l_j(R)x}),\qquad D_*=\diag(d_j).
\]
By Proposition~\ref{prop:real} and \eqref{eq:P2}, for some fixed $h>0$,
\[
 \|F_R^{\pm1}\|_h\le e^{CR},\qquad \|F_R^{\pm1}\|_0\le R^C,\qquad
 \|M_E F_R-F_{R,+}D_*\|_0\le e^{-cR}.
\]
Writing $F_{2R}=F_R U_R$ and subtracting on $\T$ gives
\[
 D_*U_R-U_{R,+}D_*=O(e^{-cR}),\quad
 (d_i-e^{2\pi in\alpha}d_j)\wh U_{R,ij}(n)=O(e^{-cR}).
\]

\emph{The limit on each orbit.}
Let $P_\lambda$ project onto $\{j:d_j=\lambda\}$.
The small divisor estimate misses only the constant modes within
each block of equal multipliers. To cancel them, normalize at $x=0$,
\[
                   V_R^\lambda(x)=F_R(x)P_\lambda F_R(0)^{-1}.
\]
These matrices are unchanged by a constant change of basis in each block.

In $U_R(x)P_\lambda-P_\lambda U_R(0)$ the terms from $\wh U_R(0)$
in the $\lambda$-block cancel. Sum the small divisor bounds for
$|n|\le C_1 R$ and use $\|U_R\|_h\le e^{CR}$ for the tail. For large $C_1$,
\[
 \|U_RP_\lambda-P_\lambda U_R(0)\|_0
 \lesssim R^{b+1}e^{-cR}+e^{(C-2\pi hC_1)R}\le e^{-c'R}.
\]
Since $F_{2R}=F_RU_R$, on $\T$ we obtain
\[
 V_{2R}^\lambda-V_R^\lambda
 =F_R\big(U_RP_\lambda-P_\lambda U_R(0)\big)F_{2R}(0)^{-1}=O(e^{-cR}).
\]
Since $\|V_R^\lambda\|_h\le e^{CR}$, the three-lines theorem gives for some $0<h'<h$
\[
 \|V_{2R}^\lambda-V_R^\lambda\|_{h'}\le e^{-c'R},\qquad
 V_R^\lambda\longrightarrow V^\lambda\quad\text{uniformly on }|\Im x|\le h'.
\]
On $\T$ we have
\[
 M_E V_R^\lambda-\lambda V_{R,+}^\lambda
 =(M_E F_R-F_{R,+}D_*)P_\lambda F_R(0)^{-1}=O(e^{-cR}).
\]
Since $\sum_\lambda V_R^\lambda(0)=I$, taking limits and using
analyticity gives
\[
 M_E V^\lambda=\lambda V^\lambda_+\quad (|\Im x|<h'),\qquad
 \sum_{\lambda\in\sigma(D_*)} V^\lambda(0)=I .
\]

\emph{Simplicity.}
By Section~\ref{sub:duality}, columns of $V^{d_j}$ independent at zero
give independent eigenfunctions at $\theta_j$.
At a fixed phase and energy any two eigenfunctions are proportional, since
\[
 u_{n+1}v_n-u_nv_{n+1}=\lim_{m\to\infty}(u_{m+1}v_m-u_mv_{m+1})=0 .
\]
Summing the ranks gives
\[
 2k=\rank I\le\sum_{\lambda\in\sigma(D_*)}\rank V^\lambda(0)
       \le\#\sigma(D_*)\le 2k .
\]
Thus the $2k$ orbits are distinct, each with an exponentially decaying eigenfunction.
This proves \eqref{eq:NR} and hence Lemma~\ref{lem:separation}.
By Lemma~\ref{lem:orbits} we have reducibility to $D_*$ and
\[
 \Theta(\{E\})=\bigsqcup_{j=1}^{2k}(\theta_j+\alpha\Z).
\]
Every corresponding generalized eigenfunction satisfies \eqref{eq:exact-rate}
by Proposition~\ref{prop:decay}.

\emph{Exceptional phases.}
For $\mathcal E=\bigcup_k\mathcal E_k$, Corollary~\ref{cor:transfer} gives
\[
 dN(\mathcal E)=0,\qquad \dimH\Theta_*=0,\qquad\Theta_*=\Theta(\mathcal E).
\]
For $\theta\notin\Theta_*$, \eqref{eq:exact-rate} makes every generalized
eigenfunction on $\Sigma_+$ square summable. By \cite[Theorem~2.11(b)]{Dam},
$H_\theta$ has pure point spectrum there.
\end{proof}

\subsection{The dimension of the phase set}\label{sec:refine}

\begin{corollary}\label{cor:dimensions}
If $\beta(\alpha)=0$ and $B\subset\Sigma_+$, then
$\dimH\Theta(B)=\dimH B$.
\end{corollary}

\begin{proof}
\emph{Existence of a phase.}
Fix $x\in\T$ and $E\in B$. By \cite[Theorem~2.11(c)]{Dam} there are
generalized eigenfunctions
\[
                 H_xw^{(l)}=E_lw^{(l)},\qquad E_l\to E .
\]
As in the proof of Theorem~3.3 in \cite{AJ2}, take
\[
 m_l\in\operatorname*{arg\,max}_{n\in\Z}|w_n^{(l)}|e^{-|n|/l},\qquad
 u_n^{(l)}=\frac{w_{n+m_l}^{(l)}}{w_{m_l}^{(l)}} .
\]
By translation and maximality,
\[
 H_{x+m_l\alpha}u^{(l)}=E_lu^{(l)},\qquad
 u_0^{(l)}=1,\qquad |u_n^{(l)}|\le e^{|n|/l}.
\]
A subsequence converges in phase and coordinatewise to
\[
 H_\theta u=Eu,\qquad u_0=\|u\|_\infty=1,\qquad \theta\in\Theta(\{E\}).
\]

\emph{Comparison of the projections.}
Let $X\subset B$ be the exceptional set of Lemma~\ref{lem:currents} in $B$.
By Theorem~\ref{thm:dimension}, $\dimH X=\dimH\Theta(X)=0$.

For each $E\in B\setminus X$ and $\theta\in\Theta(\{E\})$, take a generalized eigenfunction $u$.
With $N=2a+1$, $A=1$, $s=\lfloor a/(2C)\rfloor$, Lemma~\ref{lem:cuts} gives by polynomial growth
\[
 |a_\pm|\le Cs<a,\qquad
 \max_{|n-a_\pm|\le1}|u_n|\le e^{-2sL(E)+o(s)}\le e^{-cN}.
\]
Cut $u$ at $a_\pm$ and translate $[-a,a]$ to $[0,N-1]$ to obtain
\[
 \|w\|_2\ge\|(u_0,u_1)\|>0,\qquad
 \| (A_N(\theta-a\alpha)-E)w\|_2\le 4e^{-cN}.
\]
By the spectral theorem and the $O(e^{-cN^2})$ truncation error, some $m\in\mathbb N$ satisfies
\begin{equation}\label{eq:pair}
 \operatorname{dist}\big(E,\sigma(\wt A_N(\theta-a\alpha))\big)
       \le e^{-N/m}\qquad(N=2a+1\ge m).
\end{equation}

Group the pairs by $m$ in \eqref{eq:pair}. In each group we compare
the two projections at the same scale. For $0<h<e^{-1}$ take the
least odd $N\ge m\log(1/h)$.
For two pairs in the same group, $|\lambda_j'|\le C$ gives
\[
 \|\theta'-\theta\|_\T\le h\quad\Longrightarrow\quad
 \min_j|E'-\lambda_j(\theta-a\alpha)|\le e^{-N/m}+Ch\le(1+C)h.
\]
This gives $N$ intervals of length $2(1+C)h$.
Conversely, for fixed $E$ and small $h$,
\[
 |E'-E|\le h\quad\Longrightarrow\quad
 \operatorname{dist}(E,\sigma(\wt A_N(\theta'-a\alpha)))
 \le h+e^{-N/m}\le2h<N^{-b(E)} .
\]
By \eqref{eq:inversecover}, the phases lie in $2N^3$ arcs of length
$\le4hN^{2b(E)}$. Since $N=O_m(\log(1/h))$, the sum of the $s$-th
powers of the lengths in either cover is $O(h^{s-o(1)})$ for every $s>0$.
The Hausdorff--Cantelli argument in the proof of
Theorem~\ref{thm:dimension} thus applies in both directions with $\gamma=1$.
Taking the countable union gives
\[
 \dimH B=\dimH(B\setminus X)=\dimH\Theta(B\setminus X)=\dimH\Theta(B).\qedhere
\]
\end{proof}

\subsection{The Diophantine exponent}

\begin{corollary}\label{cor:exponent}
Let $\alpha$ be Diophantine and $b>\tau$. Then \eqref{eq:NR} holds
with $b_E=b$ outside a subset of $\Sigma_+$ of Hausdorff dimension
at most $1/b$. For $dN$-almost every $E\in\Sigma_+$ one can take
any $b>\tau$, with $c_E$ depending on $E$ and $b$.
\end{corollary}

\begin{proof}
\emph{The current of an eigenfunction.}
For $E\in\Sigma_+\setminus\mathcal E$ and a unit eigenfunction $u$ at $\theta_j$, put
\[
 u^{(R)}=\frac{\mathbf1_{[-R,R]}u}{\|\mathbf1_{[-R,R]}u\|_2},
 \qquad w=u_j(R)(\cdot-l_j(R)).
\]
By \eqref{eq:exact-rate}, \eqref{eq:P2} and Proposition~\ref{prop:real},
\[
 \|(H_{\theta_j}-E)u^{(R)}\|_2+\|(H_{\theta_j}-E)w\|_2\le e^{-cR}.
\]
On an interval of length $\asymp R$ strictly enclosing both supports,
\eqref{eq:current} and continuity of $v'$ give
\[
 \langle u^{(R)},H'_{\theta_j}u^{(R)}\rangle
 =\langle w,H'_{\theta_j}w\rangle+o(1)=2\pi h_j(R)+o(1).
\]
Passing to the limit by \eqref{eq:S1} and translating yields for every unit eigenfunction
\[
 \langle u,H'_\theta u\rangle=2\pi/\nu_j,\qquad
 \theta\in\theta_j+\alpha\Z .
\]

\emph{Phase differences.}
Let two such triples $(E,\theta,u),(E',\theta',u')$ tend in $\R\times\T\times\ell^2$
to a triple $(E^\circ,\theta^\circ,u^\circ)$ of velocity $\nu^\circ$.
Pairing the equations in local lifts and using norm continuity of $H'_\theta$ gives
\[
 (E'-E)\langle u,u'\rangle
 =\langle u,(H_{\theta'}-H_\theta)u'\rangle
 =(\theta'-\theta)(2\pi/\nu^\circ+o(1)).
\]
Since $\langle u,u'\rangle\to1$, subtracting the increments for two orbits gives
\[
 2\pi\big((\theta_i'-\theta_j')-(\theta_i-\theta_j)\big)
 =(E'-E)(\nu_i^\circ-\nu_j^\circ+o(1)).
\]
Near each $(E^\circ,\theta_i^\circ,u_i^\circ,\theta_j^\circ,u_j^\circ)$
with $\nu_i^\circ\ne\nu_j^\circ$, we thus have
\[
 |E'-E|\lesssim\|(\theta_i'-\theta_j')-(\theta_i-\theta_j)\|_\T .
\]
Thus locally $E$ is a Lipschitz function of $\theta_i-\theta_j$.
Second countability of $\R\times(\T\times\ell^2)^2$ gives a countable subcover.

By Proposition~\ref{prop:same} and distinctness of the orbits,
failure of \eqref{eq:NR} at $b$ forces, for some $\nu_i\ne\nu_j$,
\[
 \theta_i-\theta_j\in D_b:=\limsup_{|n|\to\infty}
 B_\T(n\alpha,(1+|n|)^{-b}).
\]
Outside $\mathcal E$ these energies lie in countably many Lipschitz images
of subsets of $D_b$. The first assertion follows from
\[
 \sum_{n\ge1} n^{-bs}<\infty\quad(s>1/b),\qquad \dimH D_b\le1/b.
\]
For $b_n\downarrow\tau$ cover the exceptions by Borel sets
$B_n\subset\Sigma_+$ with $\dimH B_n\le1/b_n<1$.
By Theorem~\ref{thm:ac} and monotonicity,
\[
 dN\Big(\bigcup_n B_n\Big)=0,\qquad
 E\in\Sigma_+\setminus\bigcup_n B_n\quad\Longrightarrow\quad
 \eqref{eq:NR}\ \text{for every } b>\tau .\qedhere
\]
\end{proof}

\section*{Acknowledgments and AI statement}
SJ's work was supported by NSF DMS-2052899, DMS-2155211, and Simons 896624.

\begingroup
\def\ALnr{\eqref{eq:NR}}
\def\ALitem#1#2{\par\smallskip\noindent\textit{#1. #2.}\enspace\ignorespaces}

The strategy of the proof of localization was developed by
the authors independently of AI. In fact, the basic plan
goes back at least to 2012, when SJ tried, unsuccessfully,
to enlist Artur Avila in this project. The idea was to
extend the argument of \cite{J} to arbitrary analytic $v$ by
finding, for a given phase at which $E\in\Sigma_k$ is a generalized
eigenvalue, $2k-1$ other such phases. We required that translates of
any one of these $2k$ phases by multiples of $\alpha$ not come
exponentially close to any of the others.

SJ is especially grateful to Qi Zhou, with whom she developed
some of the preliminary ideas underlying this strategy in
Irvine in 2015. In particular, they recognized the role of
mutual nonresonance of the $2k$ phases in establishing
localization at acceleration $k$, and obtained an unpublished
localization result for even potentials at acceleration one
(see also footnote~\ref{fn:even} and the presentation
in \cite{D}). 

In carrying out this strategy we made extensive use of
ChatGPT and Codex (OpenAI), including in overcoming some
of the mathematical difficulties that arose in the process.
We describe this in more detail below.
\ALitem{1}{Zero counting and factorization}
Building on the polynomial lemma for Dirichlet
determinants~\cite{D}, we developed, independently of AI,
the zero counting and factorization arguments for the trace
of the transfer matrix. We used AI to work out some of the
details of the zero count.

\ALitem{2}{From acceleration $k$ to $2k$ phases}
Our refined idea was to recover the $2k$ phases from the
$2k$-dimensional intrinsic center of the dual operator.
We also formulated the precise nonresonance condition~\ALnr\
by analogy with the standard small divisor conditions in
KAM theory. 

In implementing this idea, we used AI to help derive current
estimates for clusters of eigenvalues, construct an approximate
basis of the center and match the phases and currents at
successive scales.

We are grateful to Qi Zhou for insightful discussions
concerning both of the above ingredients.

\ALitem{3}{Separation of phases}
Using the monotonicity arguments of~\cite{LXZ,GJY}, we first
established~\ALnr, outside a set of energies of Hausdorff
dimension zero, for phases moving in opposite directions.

The main difficulty was how to separate phases moving in
\emph{the same} direction. It was here that AI made its most
significant mathematical contribution to this work.
The idea of using the angular velocities themselves for
parameter exclusion emerged in the course of extensive
discussions with ChatGPT. Indeed, comparison of currents
allows one to separate phases with distinct angular velocities
regardless of their signs.

What if the angular velocities coincide? Here we extended
the energy selection argument of~\cite[proof of Lemma~6.3,
Step~5]{GJY}. We vary the energy so as to bring one of the
two phases into resonance with a third one, moving in the
opposite direction, while keeping the difference of the
original two phases nearly constant. AI helped us develop
the reduction at a resonance, compare velocities by counting
pairs of zeros of the trace and control the translations of
ordered roots through a crossing.

\ALitem{4}{From phase separation to localization}
The small divisor argument was developed by the authors
independently of AI. The observation here is that bounds
on the nonzero small divisors alone suffice to pass to the
limit on each orbit without losing rank. Simplicity then
rules out coincident orbits, and interpolation yields the
exact Lyapunov decay rate. We used AI in working out the
details of these arguments.

\ALitem{5}{From exceptional energies to exceptional phases}
The point here is to be able to use the same interpolation
polynomial for an entire interval of nearby energies.
We worked out how to do this with the help of AI. The
resulting covering argument allows us to pass from an
exceptional set of energies of Hausdorff dimension zero
to an exceptional set of phases of Hausdorff dimension zero.

We also used AI in the proof of absolute continuity of the
integrated density of states by phase averaging, in the
preliminary estimates and the proofs of Corollaries~\ref{cor:dimensions}
and~\ref{cor:exponent}. We also used AI to check proofs, run computational
tests and draft and edit the manuscript.

We take full responsibility for the mathematics.
\par\endgroup
\linespread{1}\selectfont


\begin{thebibliography}{99}
\spaceskip=.33333em plus .22em minus .11111em

\bibitem{Av} A. Avila.
\href{https://doi.org/10.1007/s11511-015-0128-7}{Global theory of one-frequency
Schr\"odinger operators}.
\emph{Acta Math.} \textbf{215} (2015), 1--54.

\bibitem{AD} A. Avila and D. Damanik.
\href{https://doi.org/10.1007/s00222-007-0105-7}{Absolute continuity of the
integrated density of states for the almost Mathieu operator with non-critical
coupling}.
\emph{Invent. Math.} \textbf{172} (2008), 439--453.

\bibitem{AJ} A. Avila and S. Jitomirskaya.
\href{https://annals.math.princeton.edu/2009/170-1/p08}{The Ten Martini Problem}.
\emph{Ann. of Math. (2)} \textbf{170} (2009), 303--342.

\bibitem{AJ2} A. Avila and S. Jitomirskaya.
\href{https://doi.org/10.4171/JEMS/191}{Almost localization and almost
reducibility}.
\emph{J. Eur. Math. Soc.} \textbf{12} (2010), 93--131.

\bibitem{AJS} A. Avila, S. Jitomirskaya and C. Sadel.
\href{https://doi.org/10.4171/JEMS/479}{Complex one-frequency cocycles}.
\emph{J. Eur. Math. Soc.} \textbf{16} (2014), 1915--1935.
\href{https://arxiv.org/abs/1306.1605v2}{\mbox{arXiv:1306.1605v2}}.

\bibitem{as} J. Avron and B. Simon.
Almost periodic Schr\"odinger operators. II. The integrated density of states.
\emph{Duke Math. J.} \textbf{50} (1983), 369--391.

\bibitem{AS1} J.~Avron and B.~Simon.
\href{https://doi.org/10.1090/S0273-0979-1982-14971-0}{Singular continuous spectrum for a class of almost periodic Jacobi matrices}.
 Bull. Amer. Math. Soc. (N.S.) \textbf{6} (1982), no.~1, 81--85.

\bibitem{B} J. Bourgain.
\emph{Green's Function Estimates for Lattice Schr\"odinger Operators and
Applications}.
Annals of Mathematics Studies, vol.~158, Princeton University Press, Princeton,
NJ, 2005.

\bibitem{BJ} J.~Bourgain and S.~Jitomirskaya.
\href{https://doi.org/10.1023/A:1019751801035}{Continuity of the Lyapunov exponent for quasiperiodic operators with analytic potential}.
 J. Stat. Phys. \textbf{108} (2002), no.~5--6, 1203--1218.

\bibitem{BG} J. Bourgain and M. Goldstein.
\href{https://doi.org/10.2307/2661356}{On nonperturbative localization with
quasi-periodic potential}.
\emph{Ann. of Math. (2)} \textbf{152} (2000), 835--879.

\bibitem{CSZ} H. Cao, Y. Shi and Z. Zhang.
Anderson localization and H\"older continuity of the integrated density of states
for analytic quasiperiodic Schr\"odinger operators.
Preprint (2026),
\href{https://arxiv.org/abs/2603.07180v2}{\mbox{arXiv:2603.07180v2}}.
\bibitem{Dam} D. Damanik.
\href{https://doi.org/10.1017/etds.2015.120}{Schr\"odinger operators with
dynamically defined potentials}.
\emph{Ergodic Theory Dynam. Systems} \textbf{37} (2017), 1681--1764.
\bibitem{eli97} L. H. Eliasson.
\href{https://doi.org/10.1007/BF02392742}{Discrete one-dimensional quasi-periodic
Schr\"odinger operators with pure point spectrum}.
\emph{Acta Math.} \textbf{179} (1997), 153--196.

\bibitem{FSW} J. Fr\"ohlich, T. Spencer and P. Wittwer.
Localization for a class of one-dimensional quasi-periodic Schr\"odinger
operators.
\emph{Comm. Math. Phys.} \textbf{132} (1990), 5--25.

\bibitem{FLZ} D. Fan, X. Li and Q. Zhou.
Dynamical rigidity and sharp arithmetic phase transitions for Type I quasiperiodic
Schr\"odinger operators.
Preprint (2026).

\bibitem{GJ} L. Ge and S. Jitomirskaya.
Intrinsic symplectic structure and sharp arithmetic universality.
Preprint (2024, revised 2026),
\href{https://arxiv.org/abs/2407.08866v3}{\mbox{arXiv:2407.08866v3}}.

\bibitem{GJYR} L.~Ge, S.~Jitomirskaya and J.~You.
The Robust Ten Martini Problem.
Preprint (2026), \href{https://arxiv.org/abs/2609.15812v1}{\mbox{arXiv:2609.15812v1}}.

\bibitem{GJY} L. Ge, S. Jitomirskaya and J. You.
The supercritical Ten Martini problem.
\href{https://arxiv.org/abs/2611.13068v1}{\mbox{arXiv:2611.13068v1}} (2026).

\bibitem{GJYZ} L. Ge, S. Jitomirskaya, J. You and Q. Zhou.
\href{https://doi.org/10.1017/fmp.2025.10019}{Multiplicative Jensen's formula and
quantitative global theory of one-frequency Schr\"odinger operators}.
\emph{Forum Math. Pi} \textbf{14} (2026), e1, 1--47.

\bibitem{GJZ} L. Ge, S. Jitomirskaya and X. Zhao.
\href{https://arxiv.org/abs/2204.11000}{Stability of the non-critical spectral
properties I. Arithmetic absolute continuity of the integrated density of states}.
\emph{Comm. Math. Phys.} \textbf{402} (2023), 213--229.

\bibitem{GYZ} L. Ge, J. You and X. Zhao. \href{https://arxiv.org/abs/2009.08004}{H\"older
regularity of the integrated density of states for quasi-periodic long-range
operators on $\ell^2(\Z^d)$}.
\emph{Comm. Math. Phys.} \textbf{392} (2022), 347--376.

\bibitem{Gor} A.~Ya.~Gordon.
\href{https://www.mathnet.ru/eng/rm3813}{The point spectrum of the one-dimensional Schr\"odinger operator}.
 Usp. Mat. Nauk \textbf{31} (1976), no.~4(190), 257--258.

 \bibitem{Go13} A.~Y.~Gordon.
\href{https://doi.org/10.4171/JST/40}{A spectral alternative for continuous families of self-adjoint operators}.
 J. Spectr. Theory \textbf{3} (2013), no.~2, 129--145.

\bibitem{HS} R. Han and W. Schlag.
\href{https://doi.org/10.1002/cpa.70018}{Avila's acceleration via zeros of
determinants and applications to Schr\"odinger cocycles}.
\emph{Comm. Pure Appl. Math.} \textbf{79} (2026), 729--761.
\href{https://arxiv.org/abs/2212.05988v2}{\mbox{arXiv:2212.05988v2}}.

\bibitem{Hay} W. K. Hayman.
\href{https://doi.org/10.1017/CBO9780511526268}{\emph{Multivalent Functions}},
2nd ed., Cambridge Tracts in Mathematics, vol.~110, Cambridge University
Press, Cambridge, 1994.

\bibitem{J94} S. Ya. Jitomirskaya.
Anderson localization for the almost Mathieu equation: A nonperturbative proof.
\emph{Comm. Math. Phys.} \textbf{165} (1994), 49--57.

\bibitem{J} S. Ya. Jitomirskaya.
\href{https://doi.org/10.2307/121066}{Metal-insulator transition for the almost
Mathieu operator}.
\emph{Ann. of Math. (2)} \textbf{150} (1999), 1159--1175.

\bibitem{J02} S.~Jitomirskaya.
\href{https://arxiv.org/abs/math-ph/0304044}{Nonperturbative localization}.
 Proceedings of the ICM, Beijing 2002, vol.~3, 445--456.

\bibitem{JS} S.~Jitomirskaya and B.~Simon.
\href{https://doi.org/10.1007/BF02099743}{Operators with singular continuous spectrum: III. Almost periodic Schr\"odinger operators}.
 Commun. Math. Phys. \textbf{165} (1994), no.~1, 201--205.

\bibitem{D} S. Jitomirskaya.
On the degree of a Dirichlet determinant. Preprint.

\bibitem{KS} D. Kleinbock and N. de Saxc\'e.
\href{https://doi.org/10.4171/LEM/64-3/4-11}{Rational approximation on quadrics:
A simplex lemma and its consequences}.
\emph{Enseign. Math. (2)} \textbf{64} (2018), 459--476.
\bibitem{K} R. Krikorian.
\href{https://www.numdam.org/item/AST_1999__259__R1_0/}{R\'eductibilit\'e des
syst\`emes produits-crois\'es \`a valeurs dans des groupes compacts}.
\emph{Ast\'erisque} \textbf{259} (1999).

\bibitem{Li} X. Li.
Dry Ten Martini Problem in the subcritical Type I regime.
Preprint (2026), \href{https://arxiv.org/abs/2609.23467}{\mbox{arXiv:2609.23467}}.

\bibitem{LWWZ} X. Li, D. Wang, Z. Wang and Q. Zhou.
Acceleration and gap collapse: effective dispersion in quasiperiodic Schr\"odinger
operators.
Preprint (2026),
\href{https://arxiv.org/abs/2611.35528v1}{\mbox{arXiv:2611.35528v1}}.

\bibitem{LWYZ} X. Li, Z. Wang, J. You and Q. Zhou.
Transfer operators, canonical center dynamics, and spectral applications for
long-range operators.
Preprint (2026),
\href{https://arxiv.org/abs/2606.29154v1}{\mbox{arXiv:2606.29154v1}}.

\bibitem{LXZ} X. Li, D. Xu and Q. Zhou.
Monotonicity, global symplectification and the stability of Dry Ten Martini
Problem.
Preprint (2026), \href{https://arxiv.org/abs/2601.02222}{\mbox{arXiv:2601.02222}}.

\bibitem{N} S. P. Novikov. \href{https://arxiv.org/abs/math-ph/9903025}{Discrete Schr\"odinger
operators and topology}.
\emph{Asian J. Math.} \textbf{2} (1998), 921--934.

\bibitem{P} Y. Pan. \href{https://theses.fr/api/v1/document/2023CYUN1204}{Renormalization of
quasi-periodic symplectic cocycles}. Ph.D. thesis, CY Cergy Paris Universit\'e,
2023.

\bibitem{Puig} J. Puig.
\href{https://doi.org/10.1007/s00220-003-0977-3}{Cantor spectrum for the almost
Mathieu operator}.
\emph{Comm. Math. Phys.} \textbf{244} (2004), 297--309.

\bibitem{S1} B. Simon. Fifteen problems in mathematical physics.
In \emph{Perspectives in Mathematics, Anniversary of Oberwolfach 1984},
Birkh\"auser, Boston, 1984, pp.~423--454.

\bibitem{S2} B. Simon. Schr\"odinger operators in the twenty-first century.
In \emph{Mathematical Physics 2000}, Imperial College Press, London, 2000,
pp.~283--288.

\bibitem{Si} Ya. G. Sinai.
\href{https://doi.org/10.1007/BF01011146}{Anderson localization for
one-dimensional difference Schr\"odinger operator with quasiperiodic potential}.
\emph{J. Statist. Phys.} \textbf{46} (1987), 861--909.

\bibitem{Son} D. N. Son.
\href{https://ddd.uab.cat/pub/pubmat/02141493v50n2/02141493v50n2p447.pdf}{Remarks
on subharmonic envelopes}.
\emph{Publ. Mat.} \textbf{50} (2006), 447--456.

\bibitem{Sot} F. Sottile.
\href{https://doi.org/10.1007/978-3-662-04851-1_6}{From enumerative geometry
to solving systems of polynomial equations}.
In \emph{Computations in Algebraic Geometry with Macaulay~2},
Springer, Berlin, 2002, pp.~101--129.

\bibitem{WXYZ} J. Wang, X. Xu, J. You and Q. Zhou.
\href{https://doi.org/10.1007/s00220-025-05406-2}{Absolute continuity of the
integrated density of states in the localized regime}.
\emph{Comm. Math. Phys.} \textbf{406} (2025), no.~9, Paper No.~226.
\href{https://arxiv.org/abs/2305.00457v2}{\mbox{arXiv:2305.00457v2}}.

\bibitem{WWYZ} X. Wang, Z. Wang, J. You and Q. Zhou.
\href{https://doi.org/10.1093/imrn/rnae018}{Winding number, density of states, and
acceleration}.
\emph{Int. Math. Res. Not.} \textbf{2024}, no.~9, 7972--7997.

\bibitem{WXZ} Z. Wang, D. Xu and Q. Zhou.
Subordinacy theory for long-range operators: hyperbolic geodesic flow insights and
monotonicity theory.
Preprint (2025), \href{https://arxiv.org/abs/2506.23098}{\mbox{arXiv:2506.23098}}.

\bibitem{WYZ} Z. Wang, J. You and Q. Zhou.
Anderson localization of long-range quasi-periodic operators via dynamical
rigidity.
Preprint (2026), \href{https://arxiv.org/abs/2603.10649}{\mbox{arXiv:2603.10649}}.

\end{thebibliography}
\end{document}